\pdfoutput=1
\documentclass[
 10pt, aps, prx, reprint,
 amsfonts, amsmath, amssymb,
 superscriptaddress, nofootinbib,
 floatfix
]{revtex4-2}
\usepackage[dvips]{graphicx}
\usepackage{amsmath,amssymb,amsthm,mathrsfs,amsfonts,dsfont,mathtools}
\usepackage{epsfig}
\usepackage{braket}
\usepackage{hyperref}
\usepackage{bm}
\usepackage{enumerate}
\usepackage{color}
\usepackage{graphicx}
\usepackage{pgf}
\usepackage{pgfplots}
\pgfplotsset{compat=1.18}
\usepackage{tikz}
\usepackage{standalone}
\usepackage{enumitem}
\usepackage{thmtools,thm-restate}
\usepackage[capitalize]{cleveref}
\Crefname{equation}{Equation}{Equations}
\crefname{equation}{Eq.}{Eqs.}
\usepackage[normalem]{ulem}
\usepackage{physics}
\usetikzlibrary{quantikz2}
\usepackage[caption=false]{subfig}

\newcommand{\re}{\mathrm{Re}}

\usepackage{amsthm}

\newtheorem{definition}{Definition}

\newtheorem{theorem}{Theorem}
\newtheorem{lemma}{Lemma}
\newtheorem{corollary}{Corollary}

\crefname{theorem}{Theorem}{Theorems}
\newtheorem{algorithm}{Algorithm}
\newtheorem{proposition}{Proposition}

\crefname{conjecture}{Conjecture}{Conjectures}

\newtheoremstyle{colored}
  {3pt}
  {3pt}
  {\itshape}
  {}
  {\color{blue}\bfseries}
  {.}
  { }
  {}

\newcommand{\DIQP}{\mathcal D^{\mathrm{IQP}}}
\newcommand{\DfrIQP}{\mathcal D^{\mathrm{frIQP}}}
\newcommand{\DfrIQPstar}{\mathcal D^{\mathrm{frIQP*}}}
\newcommand{\quarterturns}{\tfrac\pi2\mathbb Z}

\usepackage{xcolor}

\begin{document}

\title{The power of fractional IQP circuits}

\author{Bence Bak\'o}
\affiliation{HUN-REN Wigner Research Centre for Physics, Budapest, Hungary}
\affiliation{E\"otv\"os Lor\'and University,  Budapest, Hungary}

\author{Zolt\'an Kolarovszki}
\affiliation{HUN-REN Wigner Research Centre for Physics, Budapest, Hungary}
\affiliation{E\"otv\"os Lor\'and University,  Budapest, Hungary}

\author{Zs\'ofia Kallus}
\affiliation{Ericsson Research, Budapest, Hungary}

\author{Zolt\'an Zimbor\'as}
\affiliation{University of Helsinki, Yliopistonkatu 4 00100 Helsinki, Finland}
\affiliation{HUN-REN Wigner Research Centre for Physics, Budapest, Hungary}
\affiliation{Algorithmiq Ltd, Kanavakatu 3C 00160 Helsinki, Finland}

\begin{abstract}
Instantaneous quantum polynomial-time (IQP) circuits are a well-understood family of non-universal quantum circuits built from commuting gates.
While sampling from them is believed to be hard, their expectation values can be estimated efficiently classically, which enables applications such as generative modeling and the validation of devices.
In this work, we study how a continuous generalization of the IQP circuit class affects its most important properties.
Namely, we replace the simple Hadamard transform by its fractional counterpart, whose orders interpolate between trivial and ordinary IQP circuits, opening up a natural resource-theoretic perspective.
We show that the hardness of computing output probabilities carries over to every fixed nonzero order, and that for circuits of $Z$ and $CZ$ gates, which are classically simulable at the IQP order, approximating output probabilities becomes $\#\mathsf P$-hard at every fixed intermediate order. Consequently, these circuits admit no efficient classical sampler with constant multiplicative error, unless the polynomial hierarchy collapses.
Fractional orders also make the circuits strictly more expressive, a separation that persists for one- and two-qubit gates with any number of hidden qubits.
This comes at a cost in classical estimation: at generic orders, the natural generalization of the IQP estimator for the Fourier coefficients of the output distribution requires a number of samples that grows exponentially with the support of the observable, and thus remains efficient only for observables of logarithmic support.
Marginal probabilities, however, can be estimated as efficiently as for ordinary IQP circuits at every order, which gives polynomial-time classical estimates of the squared maximum mean discrepancy with a Gaussian kernel, and thereby enables the classical training of the associated generative models and the validation of imperfect devices.
\end{abstract}

\maketitle

\section{Introduction}

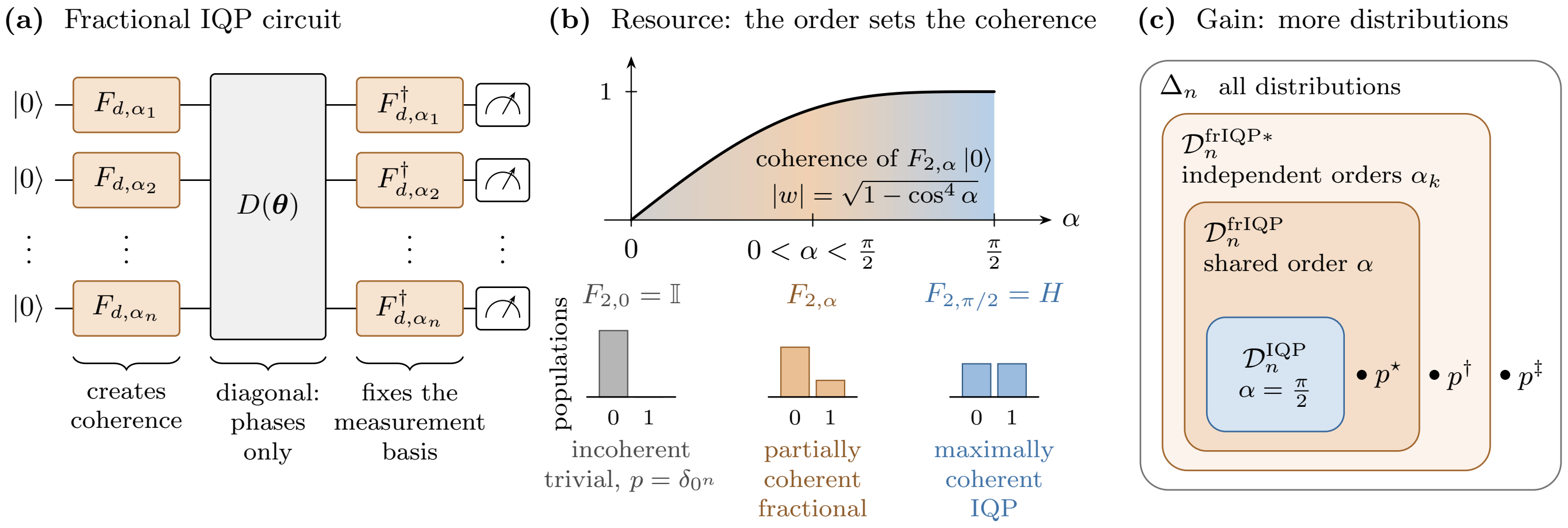
\begin{figure*}[t]
\centering
\usetikzlibrary{calc,arrows.meta,decorations.pathreplacing}
\definecolor{ordzero}{HTML}{7A7A7A}
\definecolor{ordfrac}{HTML}{D98A3D}
\definecolor{ordiqp}{HTML}{4A86C5}
\begin{tikzpicture}[
  x=1cm, y=1cm, font=\small, line cap=round,
  >={Stealth[length=4pt]},
  ptitle/.style={anchor=west, inner sep=0pt},
  wire/.style={line width=0.5pt},
  gate/.style={draw, rounded corners=1.5pt, minimum height=0.62cm, minimum width=1.2cm,
               inner sep=1pt, line width=0.5pt},
  frgate/.style={gate, fill=ordfrac!24, draw=ordfrac!75!black},
  dgate/.style={gate, fill=black!6},
  brace/.style={decorate, decoration={brace, amplitude=4pt}, line width=0.5pt},
  note/.style={font=\footnotesize, align=center},
  meter/.pic={
    \draw[fill=white, rounded corners=1.5pt, line width=0.5pt] (-0.3,-0.24) rectangle (0.3,0.24);
    \draw[line width=0.4pt] (-0.19,-0.1) arc[start angle=180, end angle=0, radius=0.19];
    \draw[line width=0.4pt, -{Stealth[length=2.5pt]}] (0,-0.1) -- (0.14,0.15);
  },
]

\begin{scope}
  \node[ptitle] at (0,5.0) {\textbf{(a)}\ \ Fractional IQP circuit};
  \foreach \y/\k in {4.05/1, 3.2/2, 1.75/n} {
    \draw[wire] (0.6,\y) -- (5.35,\y);
    \node[anchor=east] at (0.6,\y) {$\ket{0}$};
    \node[frgate] at (1.4,\y) {$F_{d,\alpha_{\k}}$};
    \node[frgate] at (4.6,\y) {$F_{d,\alpha_{\k}}^{\dagger}$};
    \pic at (5.65,\y) {meter};
  }
  \foreach \x in {0.3, 1.4, 4.6, 5.65} \node at (\x,2.52) {$\vdots$};
  \node[dgate, minimum width=1.3cm, minimum height=3.0cm] at (3.0,2.9) {$D(\bm\theta)$};
  \draw[brace] (2.0,1.2) -- (0.8,1.2) node[midway, below=5pt, note] {creates\\coherence};
  \draw[brace] (3.65,1.2) -- (2.35,1.2) node[midway, below=5pt, note] {diagonal:\\phases\\only};
  \draw[brace] (5.2,1.2) -- (4.0,1.2) node[midway, below=5pt, note] {fixes the\\measurement\\basis};
\end{scope}

\begin{scope}[shift={(6.15,0)}]
  \node[ptitle] at (0,5.0) {\textbf{(b)}\ \ Resource: the order sets the coherence};
  \shade[left color=ordzero!35, right color=ordiqp!40, middle color=ordfrac!40]
    (0.95,2.75) -- plot[domain=0:90, samples=91, variable=\t]
      ({0.95+4.1*\t/90},{2.75+1.45*sqrt(abs(1-cos(\t)^4))}) -- (5.05,2.75) -- cycle;
  \draw[line width=0.9pt] plot[domain=0:90, samples=91, variable=\t]
      ({0.95+4.1*\t/90},{2.75+1.45*sqrt(abs(1-cos(\t)^4))});
  \draw[->] (0.65,2.75) -- (5.7,2.75) node[right] {$\alpha$};
  \draw[->] (0.95,2.75) -- (0.95,4.6);
  \draw (1.01,4.2) -- (0.89,4.2) node[left=1pt, font=\footnotesize] {$1$};
  \node[note] at (3.7,3.22) {coherence of $F_{2,\alpha}\ket{0}$\\[1pt]
                             $|w|=\sqrt{1-\cos^4\alpha}$};
  \foreach \x/\lab in {0.95/{$0$}, 3.0/{$0<\alpha<\tfrac{\pi}{2}$}, 5.05/{$\tfrac{\pi}{2}$}} {
    \draw (\x,2.82) -- (\x,2.68);
    \node[below=1pt] at (\x,2.68) {\lab};
  }
  \node[text=ordzero!60!black] at (0.95,1.88) {$F_{2,0}=\mathbb{I}$};
  \node[text=ordfrac!65!black] at (3.0,1.88)  {$F_{2,\alpha}$};
  \node[text=ordiqp!85!black]  at (5.05,1.88) {$F_{2,\pi/2}=H$};
  \foreach \x/\pa/\pc/\col in {0.95/1/0/ordzero, 3.0/0.75/0.25/ordfrac, 5.05/0.5/0.5/ordiqp} {
    \draw[fill=\col!55, draw=\col!70!black, line width=0.4pt]
      (\x-0.36,0.75) rectangle (\x-0.04,{0.75+0.75*\pa});
    \draw[fill=\col!55, draw=\col!70!black, line width=0.4pt]
      (\x+0.04,0.75) rectangle (\x+0.36,{0.75+0.75*\pc});
    \draw[line width=0.5pt] (\x-0.5,0.75) -- (\x+0.5,0.75);
    \node[font=\scriptsize, below=1pt] at (\x-0.2,0.75) {$0$};
    \node[font=\scriptsize, below=1pt] at (\x+0.2,0.75) {$1$};
  }
  \node[font=\footnotesize, rotate=90] at (0.15,1.12) {populations};
  \node[note, anchor=north, text=ordzero!60!black] at (0.95,0.38)
    {incoherent\\trivial, $p=\delta_{0^n}$};
  \node[note, anchor=north, text=ordfrac!65!black] at (3.0,0.38)
    {partially\\coherent\\fractional};
  \node[note, anchor=north, text=ordiqp!85!black] at (5.05,0.38)
    {maximally\\coherent\\IQP};
\end{scope}
\begin{scope}[shift={(12.8,0)}]
  \node[ptitle] at (0,5.0) {\textbf{(c)}\ \ Gain: more distributions};
  \draw[rounded corners=9pt, draw=black!55, fill=white, line width=0.5pt]
    (0.05,-0.3) rectangle (4.8,4.55);
  \node[anchor=north west] at (0.15,4.5) {$\Delta_n$\ \ {\footnotesize all distributions}};
  \draw[rounded corners=8pt, fill=ordfrac!10, draw=ordfrac!75!black, line width=0.5pt]
    (0.3,-0.08) rectangle (4.0,3.95);
  \node[anchor=north west, align=left] at (0.4,3.9)
    {$\mathcal D_n^{\mathrm{frIQP*}}$\\[-1pt]{\footnotesize independent orders $\alpha_k$}};
  \draw[rounded corners=7pt, fill=ordfrac!28, draw=ordfrac!75!black, line width=0.5pt]
    (0.55,0.14) rectangle (3.2,2.95);
  \node[anchor=north west, align=left] at (0.65,2.9)
    {$\mathcal D_n^{\mathrm{frIQP}}$\\[-1pt]{\footnotesize shared order $\alpha$}};
  \draw[rounded corners=6pt, fill=ordiqp!22, draw=ordiqp!80!black, line width=0.5pt]
    (0.8,0.36) rectangle (2.35,1.65);
  \node[align=center] at (1.575,1.0) {$\mathcal D_n^{\mathrm{IQP}}$\\[-1pt]{\footnotesize$\alpha=\tfrac{\pi}{2}$}};
  \fill (2.55,1.0) circle (1.6pt) node[right=1pt] {$p^\star$};
  \fill (3.37,1.0) circle (1.6pt) node[right=1pt] {$p^\dagger$};
  \fill (4.17,1.0) circle (1.6pt) node[right=1pt] {$p^\ddagger$};
\end{scope}

\path (-0.03,2.5) (17.62,2.5);
\end{tikzpicture}
\caption{\textbf{Fractional IQP circuits.}
(a)~The Hadamard layers of an IQP circuit are replaced by the fractional Fourier transforms $F_{d,\alpha_k}$ of $d$-level qudits, with an order $\alpha_k$ on each qudit; for qubits, $F_{2,\alpha_k}=e^{i\alpha_k}e^{-i\alpha_kH}$, while the diagonal layer $D(\bm\theta)$ is unchanged. The first layer creates all the coherence, the diagonal layer only changes phases, and the last layer fixes the measurement basis.
(b)~The orders interpolate between the trivial circuit at $\alpha=0$, and an IQP circuit at $\alpha=\pi/2$. The curve is the $l_1$-norm of coherence $|w|=\sqrt{1-\cos^4\alpha}$ of the single-qubit state $F_{2,\alpha}\ket0$, and the bars are its populations at $\alpha=0$, $\pi/4$ and $\pi/2$.
(c)~Output distributions on $n\ge3$ qubits. A shared fractional order gives strictly more distributions than IQP circuits, independent orders give strictly more again, and even these do not reach all of $\Delta_n$; $p^\star$, $p^\dagger$ and $p^\ddagger$ are the witnesses of the three strict inclusions used in our proofs.}
\label{fig:overview}
\end{figure*}

Instantaneous quantum polynomial-time (IQP) circuits are among the best understood restricted models of quantum computation. Part of their appeal is that they are simultaneously weak enough to analyze and strong enough to resist efficient classical simulation.
They were introduced by Shepherd and Bremner as temporally unstructured quantum computations~\cite{shepherd2009temporally}, and shown to be hard to sample from exactly or up to multiplicative error under reasonable complexity-theoretic assumptions~\cite{bremner2011classical}.
Their output probabilities correspond to Ising partition functions at imaginary inverse temperature~\cite{fujii2017quantum}, or to gaps of degree-three polynomials over $\mathbb{F}_2$~\cite{montanaro2017quantum}; hence, computing them even to multiplicative error is $\#\mathsf P$-hard in the worst case.
Assuming that this hardness persists for a constant fraction of instances, approximate counting and the anticoncentration of the output probabilities extend this hardness to sampling up to constant total-variation error~\cite{bremner2016average}, including for sparse circuits~\cite{bremner2017achieving}.

Besides these hardness results, the initial proposal was followed by several lines of work, including noisy classical simulation, classical verification, and generative modeling.
Works on noisy classical simulation have shown that the hardness of sampling is fragile to noise associated with several noise models, including depolarizing and dephasing noise~\cite{fujii2016computational,bremner2017achieving,rajakumar2025polynomial}, setting effective limits on near-term implementations, and motivating the development of fault-tolerant approaches~\cite{bluvstein2024logical,hangleiter2025fault, paletta2024robust}.
A second line identifies what remains classically accessible despite the hardness of sampling.
Expectation values of Pauli-$Z$ strings, or Fourier coefficients of the output distribution, can be estimated efficiently classically~\cite{vandennest2011simulating}, as can marginal probabilities of the output distribution~\cite{pashayan2020estimation}.
The hardness therefore lies in sampling from the probability distribution, not in estimating individual Fourier coefficients or marginal probabilities.
This limits classical verification: tests that rest on a single secret Fourier coefficient have been broken~\cite{shepherd2009temporally,kahanamoku2023forging,gross2025secret}, whereas comparing many Fourier coefficients of the samples with their classical estimates remains an efficient validation of trusted devices.

Recent results on classically trainable quantum generative models~\cite{recio2025train,bako2025fermionic,kolarovszki2026gaussian,kurkin2026boson,herrero2025born,gottlieb2026efficient,tuysuz2026quantum,herrero2026classically,pérez2026efficient} rely on a similar idea: training restricted quantum circuits based on collections of efficiently computable Fourier coefficients.
Parametrized IQP circuits~\cite{kasture2023protocols,recio2025train,kurkin2025universality}, and their generalizations to qudits~\cite{huang2026spectral,banks2026qudit}, are among these classes, and they were among the first to be studied in this ``train on classical, deploy on quantum'' generative setting.
Their trainability and their limited expressivity both depend strongly on the Hadamard layers.
Hadamard conjugation maps a $Z$-string to an $X$-string, which only shifts basis strings, so the Fourier coefficients can be estimated classically~\cite{vandennest2011simulating}.
But the first Hadamard layer also gives every basis string the same amplitude, so the diagonal layer can shape the output only through interference, which restricts the distributions that IQP circuits produce already on two qubits~\cite{kurkin2025universality}.
This raises the question of whether the Hadamard layers can be relaxed in a controlled way, so that the circuits gain expressivity while remaining classically trainable, and potentially hard to sample from classically.

The fractional Fourier transform offers such a relaxation.
Namias introduced it under this name in a quantum mechanical setting as the evolution generated by the harmonic-oscillator Hamiltonian~\cite{namias1980}. In that picture the Fourier transform is a quarter-turn of phase space, and the transform of order $\alpha$ rotates it by the angle $\alpha$, interpolating continuously between a signal and its Fourier spectrum.
Its discrete counterpart is a family of unitary fractional powers of the discrete Fourier transform matrix, for which we use the standard construction from discrete analogs of the Hermite--Gauss functions~\cite{dickinson1982,pei1997,candan2000}.
Other fractional versions of the quantum Fourier transform have been defined as well~\cite{klappenecker2003engineering,zhao2023circuit,weimann2016implementation}, and a related variant, the quantum Hartley transform, has been used for generative modeling~\cite{wu2024multidimensional}.

In IQP circuits, the Fourier transform acts on each qubit or qudit separately, so only its single-qubit and single-qudit fractional versions are needed.
For a single qubit, where the Fourier transform is the Hadamard gate, the fractional transform of order $\alpha$ is simply the rotation $e^{-i\alpha H}$ (up to a global phase).
For a qudit with $d$ levels, where the Fourier transform is the qudit Hadamard gate $H_d$, the fractional transform of order $\alpha$ is likewise generated by a fixed Hermitian operator, $F_{d,\alpha}=e^{i\alpha N_d}$, where $N_d$ commutes with $H_d$ and has integer eigenvalues, like the number operator of a harmonic oscillator.

In this work, we investigate the relaxation of the Hadamard layers of IQP circuits into fractional Fourier transforms with a tunable order on every qubit, keeping the diagonal layer unchanged, and call the resulting circuits fractional IQP circuits (\cref{fig:overview}(a)).
The modification is minimal, as on a qubit the fractional Fourier transform is a single rotation about the Hadamard axis, yet it changes the layers on which both the trainability and the limited expressivity of IQP circuits depend.
The orders thus become dials on this trade-off, and we ask how much classical hardness, expressivity and trainability survive at each setting.
In these circuits, the fractional order interpolates between a trivial circuit at $\alpha=0$ and an IQP circuit at $\alpha=\pi/2$, and this interpolation is characterized by the coherence of the state that the diagonal layer receives (\cref{fig:overview}(b)).

We show that at every fixed nonzero order, computing output probabilities, even approximately, remains $\#\mathsf P$-hard in the worst case, as for IQP circuits.
Furthermore, while circuits with diagonal layers of $Z$ and $CZ$ gates are classically simulable at $\alpha=\pi/2$ (IQP order), at every fixed common order $0<\alpha<\pi/2$ approximating their output probabilities is $\#\mathsf P$-hard in the worst case, which we show by a direct reduction from the gaps of cubic polynomials. Sampling to within a constant multiplicative error is then hard unless the polynomial hierarchy collapses, consistent with the classification of conjugated $CZ+Z$ circuits~\cite{karamchedu2024criterion}.
At the same time, the partially coherent states prepared at intermediate orders strictly enlarge the set of output distributions, already with one- and two-qubit gates, for which the separation persists with any number of hidden qubits (\cref{fig:overview}(c)).

The gain in expressivity and sampling hardness comes at an increased cost of estimating Fourier coefficients. However, we show that the squared maximum mean discrepancy (MMD$^2$) with a Gaussian kernel can still be estimated classically in polynomial time through an alternative technique.
Fractional IQP circuits can therefore be trained classically and deployed on quantum hardware as generative models, and the same estimate validates trusted, but imperfect devices against the ideal circuit.

The rest of the paper is organized as follows: \cref{sec:iqp-qubit} reviews IQP circuits, the classical estimation of their expectation values, and its use in the validation of devices and in the classical training of generative models. \Cref{sec:fr-iqp} defines fractional IQP circuits, relates their orders to partial coherence and population bias, and generalizes them to qudits. \Cref{sec:hardness} contains the hardness results, for computing output probabilities and sampling. \Cref{sec:expressivity} establishes the expressivity separations, with and without hidden qubits. \Cref{sec:trainability} gives classical estimators of Fourier coefficients, marginal probabilities and the MMD$^2$, and applies them to validation and training. \Cref{sec:numerics} compares trained IQP and fractional IQP circuits numerically, and \cref{sec:discussion} concludes.

\section{Preliminaries}
\label{sec:iqp-qubit}
In this section, we review IQP circuits, the classical estimation of their Fourier coefficients (\cref{sec:iqp-estimation}), and its use in validation (\cref{sec:iqp-validation}) and in training the corresponding generative models (\cref{sec:iqp-training}).

\subsection{IQP circuits}
Here we summarize the properties of IQP circuits relevant in this work, and refer to Refs.~\cite{shepherd2009temporally,bremner2011classical} for more background.
An IQP circuit on $n$ qubits prepares the state
\begin{equation}
    \ket\psi=H^{\otimes n}D(\bm\theta)H^{\otimes n}\ket{0^n},
\end{equation}
where $D(\bm\theta)$ is a unitary diagonal in the $Z$ basis, parametrized as
\begin{equation}
D(\bm\theta)=\exp\Big(i\sum_{\bm j\in\mathcal G}\theta_{\bm j}Z_{\bm j}\Big).
\end{equation}
Here $Z_{\bm j}=\bigotimes_{k=1}^n Z^{j_k}$, and $\mathcal G\subseteq\{0,1\}^n$ specifies the gate set, each gate with a real angle $\theta_{\bm j}$. The gates commute, so their order is immaterial. The full gate set $\mathcal G=\{0,1\}^n$, with rotations generated by all $Z$-strings, realizes every diagonal unitary, but efficient circuits use a polynomial-size subset.

The role of the Hadamard layers is particularly transparent in the Fourier picture, where they implement the Fourier transform over $\mathbb Z_2^n$ as
\begin{equation}
H^{\otimes n}\ket{\bm x}
=\frac{1}{2^{n/2}}\sum_{\bm y\in\{0,1\}^n}(-1)^{\bm x\cdot\bm y}\ket{\bm y},
\end{equation}
with the inner product taken modulo two. The first layer gives every basis string the same amplitude, $D$ assigns it the phase $\Phi(\bm y)=\sum_{\bm j\in\mathcal G}\theta_{\bm j}(-1)^{\bm j\cdot\bm y}$, and the final layer converts these phases into interference.
In the language of coherence theory~\cite{baumgratz2014quantifying,streltsov2017colloquium}, the diagonal entries $\bra{\bm y}\rho\ket{\bm y}$ of a state $\rho$ in the computational basis are its \emph{populations}, and the off-diagonal entries are its \emph{coherences}.
The first layer thus prepares a maximally coherent state, and the diagonal layer changes only the phases of its coherences, not their moduli.

Computational-basis measurement samples from the distribution $p(\bm x)=|\!\braket{\bm x}{\psi}\!|^2$, with
\begin{equation}
\label{eq:ising-output}
p(\bm x)=4^{-n}\left|\sum_{\bm y\in\{0,1\}^n}(-1)^{\bm x\cdot\bm y}e^{i\Phi(\bm y)}\right|^2.
\end{equation}
Two descriptions of this sum connect IQP circuits to classical counting problems.
Setting $s_k=(-1)^{y_k}$ turns each $Z$-string eigenvalue into a product of spins.
For one- and two-qubit gates, this gives an Ising partition function with imaginary couplings and fields~\cite{fujii2017quantum}.
Alternatively, restricting the diagonal entries to $\pm1$ gives $D_f\ket{\bm y}=(-1)^{f(\bm y)}\ket{\bm y}$, where $f\in\mathbb F_2[y_1,\dots,y_n]$ is a Boolean polynomial, and
\begin{equation}
\label{eq:poly-amp}
\braket{\bm x}{\psi}=\frac{1}{2^n}\sum_{\bm y\in\{0,1\}^n}(-1)^{f(\bm y)+\bm x\cdot\bm y}.
\end{equation}
Here linear, quadratic, and cubic monomials of $f$ correspond to $Z$, $CZ$, and $CCZ$ gates~\cite{montanaro2017quantum}. Both descriptions underlie average-case hardness conjectures for approximate IQP sampling~\cite{bremner2016average}.

\subsection{Correlation-based validation}
\label{sec:iqp-estimation}

While sampling is believed to be intractable classically, IQP circuits allow the efficient classical estimation of Fourier coefficients (or $Z$-string expectation values) without sampling from the output distribution $p$~\cite{vandennest2011simulating,recio2025train}.
Hadamard conjugation turns $Z_{\bm a}$ into $X_{\bm a}$, which shifts a basis string by $\bm a$, giving
\begin{equation}
\label{eq:vdn-iqp}
    \expval{Z_{\bm a}}=\mathop{\mathbb E}_{\bm z\sim\mathrm{Unif}(\{0,1\}^n)}\!\left[\cos\big(\Phi(\bm z)-\Phi(\bm z\oplus\bm a)\big)\right],
\end{equation}
where $\oplus$ denotes bitwise addition modulo two. The integrand lies in $[-1,1]$ and costs $O(n|\mathcal G|)$ to evaluate. By Hoeffding's inequality, averaging $N\ge2\varepsilon^{-2}\ln(2/\delta)$ independent samples gives additive error $\varepsilon$ with probability at least $1-\delta$, independently of the weight of the string.
These expectation values are the Fourier coefficients $\hat p(\bm a)=\expval{Z_{\bm a}}=\sum_{\bm x}(-1)^{\bm a\cdot\bm x}p(\bm x)$ of $p$, which determine $p$.

This classical algorithm can then be used for the correlation-based validation we define below.

\begin{definition}[Correlation-based validation]\label{def:partial-verification}
    Let $p$ be the output distribution of a quantum circuit on $n$ qubits, and let $\bm x_1,\dots,\bm x_M\in\{0,1\}^n$ be a dataset with empirical correlators $\hat p_{\mathrm{data}}(\bm a)=M^{-1}\sum_{l=1}^M(-1)^{\bm a\cdot\bm x_l}$. Let $\mathcal E$ be a distance measure between real functions on $\{0,1\}^n$, nonnegative and vanishing when they are equal. A correlation-based validation of the dataset against the circuit with respect to $\mathcal E$ is a classical estimate of $\mathcal E(\hat p,\hat p_{\mathrm{data}})$.
\end{definition}
Examples for the distance measure are the largest deviation $\lvert\hat p(\bm a)-\hat p_{\mathrm{data}}(\bm a)\rvert$ over a set of masks $\bm a$, or the mean squared deviation over masks drawn from a distribution $w$ on $\{0,1\}^n$.
\citet{rudolph2024trainability} showed that the latter,
\begin{equation}
\label{eq:tcdq-mmd}
    \mathrm{MMD}^2(p,p_{\mathrm{data}})
    =\mathop{\mathbb E}_{\bm a\sim w}\Big[\big(\expval{Z_{\bm a}}-\hat p_{\mathrm{data}}(\bm a)\big)^2\Big],
\end{equation}
is the squared maximum mean discrepancy (MMD$^2$) for the kernel $K(\bm x,\bm y)=K(\bm x\oplus\bm y)$ with $K(\bm x)=\sum_{\bm a}w(\bm a)(-1)^{\bm a\cdot\bm x}$, which for two distributions $P$ and $Q$ on $\{0,1\}^n$ is
\begin{equation}\label{eq:mmd-kernel}
    \begin{split}
    \mathrm{MMD}^2(P,Q)={}&\mathop{\mathbb E}_{\bm x,\bm x'\sim P}K(\bm x,\bm x')+\mathop{\mathbb E}_{\bm y,\bm y'\sim Q}K(\bm y,\bm y')\\
    &-2\mathop{\mathbb E}_{\bm x\sim P,\,\bm y\sim Q}K(\bm x,\bm y).
    \end{split}
\end{equation}
We concentrate on this MMD$^2$-based validation, and throughout the manuscript on the Gaussian kernel $K(\bm x)=e^{-|\bm x|/2\sigma^2}$ of bandwidth $\sigma>0$, for which the bits of $\bm a$ are independent and equal to one with probability $\varrho=\tfrac12(1-e^{-1/2\sigma^2})$, so that the strings have weight $\varrho n$ on average.

The MMD$^2$ of \cref{eq:tcdq-mmd} is estimated by drawing masks $\bm a_1,\dots,\bm a_m\sim w$ independently of the dataset and averaging the squared differences between classical estimates of $\expval{Z_{\bm a_j}}$ and the empirical correlators $\hat p_{\mathrm{data}}(\bm a_j)$.
The average is unbiased if the square of each classical estimate is replaced by the product of two independent ones (see also Ref.~\cite{recio2025train}), for each of which a single sample of \cref{eq:vdn-iqp} suffices.
Its terms are then bounded, so that by Hoeffding's inequality $m=O(\varepsilon^{-2}\log(1/\delta))$ masks give the MMD$^2$ to additive error $\varepsilon$ with probability at least $1-\delta$.

\subsection{Applications}
\label{sec:iqp-applications}

\subsubsection{Validation of quantum devices}
\label{sec:iqp-validation}

Tests of a sampling device differ in what they guarantee and in whom they trust~\cite{gheorghiu2019verification,eisert2020quantum,kliesch2021theory,hangleiter2023computational}.
For IQP circuits, the original proposal came with a test in which the verifier hides a secret in the circuit~\cite{shepherd2009temporally}, but this secret can be extracted classically~\cite{kahanamoku2023forging}, as can that of a later variant~\cite{bremner2025iqp,gross2025secret}.
A recent scheme instead plants a structure in the cubic polynomial $f$ that speeds up classical simulation. Under two conjectures, the verifier then evaluates a cross-entropy test polynomially faster than a classical adversary can pass it, although both costs remain exponential~\cite{blaser2026verifiable}.
Other approaches give the verifier quantum resources: a verifier who manipulates single qubits can hide the secret information-theoretically~\cite{mills2018information}, and trusted single-qubit measurements certify the states prepared by IQP circuits directly~\cite{hangleiter2017direct,takeuchi2018verification}.

A classical verifier without a secret, who sees only the samples, cannot certify closeness to the ideal distribution in total variation efficiently, since this requires exponentially many samples for such sampling schemes~\cite{hangleiter2019sample}.
An efficient test of this kind must therefore compare the samples with the circuit in a weaker sense, and it then validates a trusted device rather than excluding an adversary.
A natural choice is to compare the Fourier coefficients: the samples determine them up to statistical error, and for IQP circuits they can also be computed classically, as recalled in \cref{sec:iqp-estimation}.

Let us now consider the correlation-based validation from \cref{def:partial-verification}, where the dataset consists of the shots of a quantum device intended to implement the circuit.
For an ideal device, $\mathrm{MMD}^2(p,p_{\mathrm{data}})$ has a mean of at most $1/M$, so that an estimate well above this value indicates a deviation from $p$.
For independent shots, a small estimate certifies closeness to $p$ in MMD$^2$ (though not in total variation).

Two known strategies are limits of the MMD$^2$-based validation.
The test of Shepherd and Bremner is the case in which $w$ is concentrated on a single secret string~\cite{shepherd2009temporally}, whereas here the masks are random and no hardness is claimed.
Cross-entropy benchmarking~\cite{boixo2018characterizing,arute2019quantum} is the opposite limit: its linear version estimates the overlap $\sum_{\bm x}p(\bm x)p_{\mathrm{data}}(\bm x)$, which is the cross term of \cref{eq:mmd-kernel} for $\sigma\to0$, where the Gaussian kernel becomes $\delta_{\bm x,\bm y}$, and it requires individual output probabilities. Tests of Boson Sampling likewise rely on classically computable statistics, such as two-mode correlators~\cite{walschaers2016statistical}, binned output distributions~\cite{seron2024efficient}, or linear cross-entropy reference values~\cite{kolarovszki2026general}.

\subsubsection{Classical training of quantum generative models}
\label{sec:iqp-training}
Quantum circuit Born machines (QCBMs)~\cite{benedetti2019generative,liu2018differentiable,coyle2020born} are parametrized quantum circuits whose output distribution is tuned to approximate a target distribution with respect to a suitable distance measure.
Training them on a quantum device faces several bottlenecks.
The model gives access only to samples and not to its output probabilities, so that losses defined through the probabilities, such as the Kullback--Leibler divergence, cannot be estimated efficiently, and their gradients vanish exponentially with the number of qubits~\cite{rudolph2024trainability}.
Losses that compare samples, such as the MMD$^2$, can avoid this, depending on the kernel.
Even then, every component of the gradient has to be estimated from shots of the device, for every parameter and at every step of the optimization, leading to impractical training times.

As a loss function, the MMD$^2$ of \cref{eq:mmd-kernel} is taken with the output distribution $p$ of the circuit and the empirical distribution $p_{\mathrm{data}}$ of samples $\bm x_1,\dots,\bm x_M$ of the target distribution.
Its form in \cref{eq:tcdq-mmd} underlies the ``train on classical, deploy on quantum'' paradigm~\cite{kasture2023protocols,recio2025train}, in which the expectation values are estimated classically during training and a quantum device is used only to sample from the trained model.
This removes the device from the training loop, at the price of restricting the model to circuits whose expectation values can be estimated classically, while sampling from them is still believed to be hard.
The loss is thus estimated by the correlation-based validation of \cref{sec:iqp-estimation}, which makes it possible to train the model classically. In contrast to \cref{sec:iqp-validation}, the dataset here comes from the target problem and not from a quantum device.

\section{Fractional IQP circuits}
\label{sec:fr-iqp}

In this section, we introduce our extended circuit class through the fractional discrete Fourier transform on a single qubit, a direct generalization of the Hadamard gate. While we focus on the original IQP circuits on qubits, in \cref{app:qudits} we introduce the more general construction based on qudit systems.

\subsection{Circuit construction}
The fractional Fourier transform extends the Fourier transform to a family indexed by a continuous order $\alpha$, which is the identity at $\alpha=0$ and the Fourier transform at $\alpha=\pi/2$, and whose orders add under composition~\cite{namias1980,ozaktas2001}.
The Fourier matrix $F$ of a $d$-level system satisfies $F^4=\mathbb I$, so its eigenvalues are powers $i^k$, and a discrete fractional transform $F_{d,\alpha}$ multiplies an eigenvector with eigenvalue $i^k$ by $e^{ik\alpha}$. Since the eigenvalues fix $k$ only modulo $4$ and are degenerate for $d\ge4$, this requires a choice of eigenvectors and of the integers $k$. For a more technical introduction to this general case, see \cref{app:dfrft}.

The case of a single qubit, relevant in our construction, is much simpler. The Fourier transform becomes the Hadamard gate $H$, which satisfies $H^2=\mathbb I$, so its eigenvalues are $\pm1$, with spectral projectors $\Pi_\pm=(\mathbb I\pm H)/2$. Consequently, the corresponding fractional Fourier transform interpolates between $\mathbb I$ and $H$ by giving the $-1$ eigenspace a continuously varying phase.

\begin{definition}[Qubit fractional Fourier transform]
\label{def:qubit-frft}
For $\alpha\in\mathbb R$, the fractional Fourier transform of order $\alpha$ on a qubit is
\begin{equation}
\label{eq:qubit-frft}
\begin{split}
F_{\alpha}&\coloneqq\Pi_++e^{2i\alpha}\Pi_-
\\&=e^{i\alpha}\big(\cos\alpha\,\mathbb I-i\sin\alpha\,H\big)
=e^{i\alpha}e^{-i\alpha H}.
\end{split}
\end{equation}
\end{definition}

It satisfies $F_{0}=\mathbb I$, $F_{\pi/2}=H$, $F_{\alpha}^\dagger=F_{-\alpha}$ and $F_{\alpha}F_{\beta}=F_{\alpha+\beta}$, and it is $\pi$-periodic in $\alpha$. Equivalently, $F_\alpha=H^{2\alpha/\pi}$ is a fractional power of the Hadamard gate, taken with the branch $(-1)^a=e^{i\pi a}$. Up to the global phase $e^{i\alpha}$, it is the rotation generated by the Hadamard gate itself, by the angle $2\alpha$. Therefore, it can be decomposed into $X$ and $Z$ rotations. We also remark that, while this transform is $\pi$-periodic, the period is $2\pi$ in the more general qudit case.

We construct our extended IQP circuit class by replacing each Hadamard gate by the fractional transform $F_{\alpha}$ of \cref{def:qubit-frft}. The diagonal gates are unchanged, while the orders become additional circuit parameters. Let us use the notation $F_{\bm \alpha} = \bigotimes_{k=1}^nF_{\alpha_k}$ for the fractional transform with arbitrary orders $\bm\alpha=(\alpha_1,\dots,\alpha_n)$ on the $n$ qubits.

\begin{definition}[Fractional IQP circuit]
\label{def:fr-iqp-qubit}
Fix orders $\bm\alpha\in\mathbb R^n$, a gate set $\mathcal G\subseteq\{0,1\}^n$ and parameters $\bm\theta\in\mathbb R^{|\mathcal G|}$. An $n$-qubit fractional IQP circuit initializes the qubits in $\ket{0^n}$, prepares
\begin{equation}
\label{eq:fr-iqp-state}
\begin{gathered}
\ket\psi= F_{\bm \alpha}^{\dagger}\,D(\bm\theta)\,
F_{\bm \alpha}\ket{0^n},
\\ D(\bm\theta)=\exp\Big(i\sum_{\bm j\in\mathcal G}\theta_{\bm j}Z_{\bm j}\Big),
\end{gathered}
\end{equation}
and measures in the computational basis. When all orders equal $\alpha$, we speak of a circuit of order $\alpha$. At $\alpha=\pi/2$ this is an ordinary IQP circuit, while at $\alpha=0$ the output is deterministically $0^n$.
\end{definition}

Note that the unphysical global phase of \cref{def:qubit-frft}, which we kept by convention, cancels between the two fractional layers and therefore does not need to be handled at all.

We write $p_{\bm\alpha,\bm\theta}(\bm x)=|\!\braket{\bm x}{\psi}\!|^2$ for the output distribution of the corresponding fractional IQP circuit.
In \cref{sec:hardness}, we express these probabilities as averages over basis strings and use their relation to Boolean polynomial gaps to establish hardness results for probability estimation and sampling.

\subsection{Partial coherence and population bias}
\label{sec:partial-coherence}
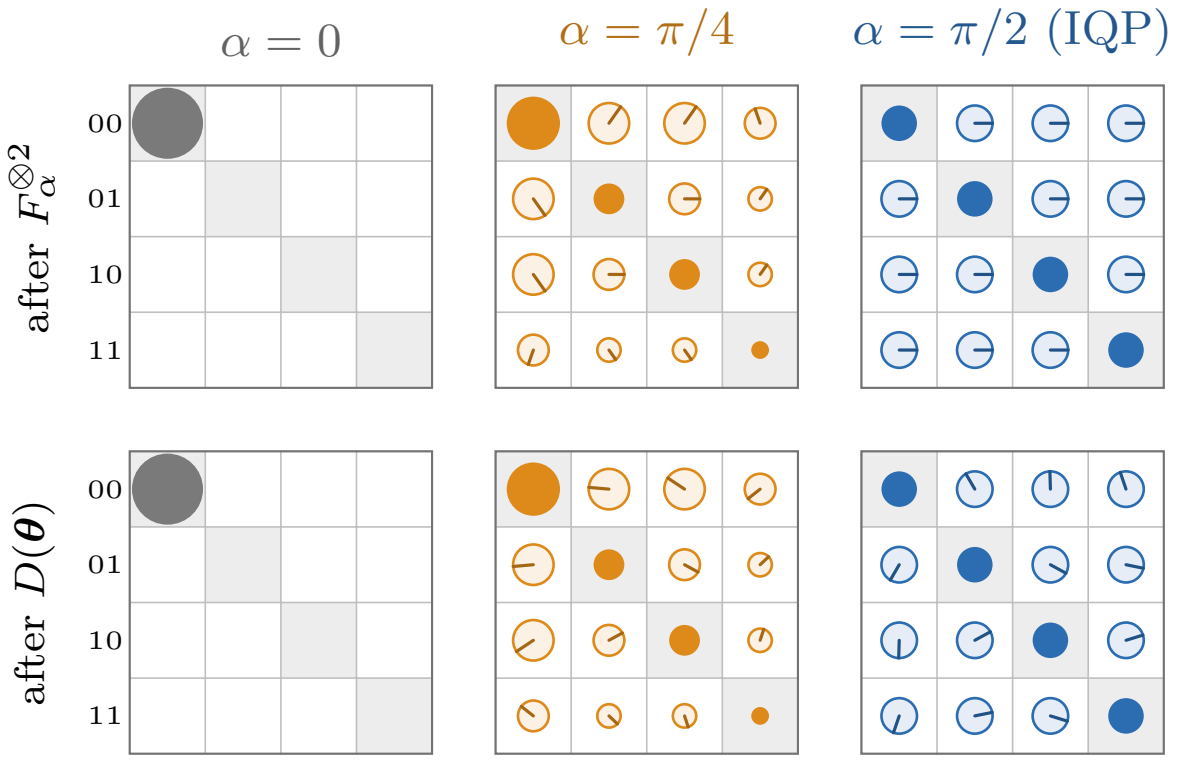
\begin{figure}[t]
\centering
\definecolor{ordzero}{HTML}{7A7A7A}
\definecolor{ordfrac}{HTML}{DD8A1A}
\definecolor{ordiqp}{HTML}{2C6DB2}
\begin{tikzpicture}[
  x=1cm, y=1cm, font=\small, line cap=round,
  declare function={
    pop(\z,\c) = (1 + (1 - 2*\z)*\c)/2;
    ph(\z,\a)  = (\z == 0)*atan2(-sin(\a)/sqrt(2), cos(\a)) + (\z == 1)*(-90);
    sgn(\z)    = 1 - 2*\z;
  },
]
  \def\cell{0.5}
  \def\rmax{0.235}
  \def\gap{0.42}
  \def\vgap{0.42}
  \def\thetaA{0.35}
  \def\thetaB{0.6}
  \def\thetaAB{0.45}
  \def\alphalist{0/0/ordzero/{$\alpha=0$}, 1/45/ordfrac/{$\alpha=\pi/4$}, 2/90/ordiqp/{$\alpha=\pi/2$ (IQP)}}
  \pgfmathsetmacro\side{4*\cell}

  \foreach \col/\alph/\clr/\head in \alphalist {
    \pgfmathsetmacro\xo{\col*(\side + \gap)}
    \pgfmathsetmacro\cc{cos(\alph)^2}
    \node[anchor=south, text=\clr!80!black] at (\xo + \side/2, 0.08) {\head};
    \foreach \row in {0, 1} {
      \pgfmathsetmacro\yo{-\row*(\side + \vgap)}
      \foreach \i in {0,...,3}
        \fill[black!7] (\xo + \i*\cell, \yo - \i*\cell - \cell) rectangle ++(\cell, \cell);
      \draw[black!25, line width=0.3pt, step=\cell, shift={(\xo, \yo - \side)}] (0,0) grid (\side, \side);
      \draw[black!55, line width=0.4pt] (\xo, \yo - \side) rectangle ++(\side, \side);
      \foreach \y in {0,...,3} {
        \foreach \yp in {0,...,3} {
          \pgfmathtruncatemacro\ya{int(\y/2)}
          \pgfmathtruncatemacro\yb{mod(\y,2)}
          \pgfmathtruncatemacro\ypa{int(\yp/2)}
          \pgfmathtruncatemacro\ypb{mod(\yp,2)}
          \pgfmathsetmacro\modulus{sqrt(pop(\ya,\cc)*pop(\yb,\cc)*pop(\ypa,\cc)*pop(\ypb,\cc))}
          \pgfmathsetmacro\phiy{\thetaA*sgn(\ya) + \thetaB*sgn(\yb) + \thetaAB*sgn(\ya)*sgn(\yb)}
          \pgfmathsetmacro\phiyp{\thetaA*sgn(\ypa) + \thetaB*sgn(\ypb) + \thetaAB*sgn(\ypa)*sgn(\ypb)}
          \pgfmathsetmacro\phase{ph(\ya,\alph) + ph(\yb,\alph) - ph(\ypa,\alph) - ph(\ypb,\alph)
                                 + \row*deg(\phiy - \phiyp)}
          \pgfmathsetmacro\rad{\rmax*sqrt(\modulus)}
          \pgfmathtruncatemacro\nonzero{\modulus > 0.001}
          \coordinate (c) at (\xo + \yp*\cell + \cell/2, \yo - \y*\cell - \cell/2);
          \ifnum\nonzero=1
            \ifnum\y=\yp
              \fill[\clr] (c) circle[radius=\rad];
            \else
              \draw[\clr, line width=0.5pt, fill=\clr!12] (c) circle[radius=\rad];
              \draw[\clr!75!black, line width=0.6pt] (c) -- ++(\phase:\rad);
            \fi
          \fi
        }
      }
    }
  }
  \foreach \row/\lab in {0/{after $F_\alpha^{\otimes2}$}, 1/{after $D(\bm{\theta})$}} {
    \pgfmathsetmacro\yo{-\row*(\side + \vgap)}
    \node[rotate=90, anchor=south, font=\footnotesize] at (-0.38, \yo - \side/2) {\lab};
    \foreach \y/\s in {0/00, 1/01, 2/10, 3/11}
      \node[anchor=east, font=\tiny, inner sep=1pt] at (0, \yo - \y*\cell - \cell/2) {$\s$};
  }
\end{tikzpicture}
\caption{\textbf{Populations and coherences of two qubits.} Each panel shows the density matrix in the computational basis, with rows and columns ordered $00,01,10,11$. The diagonal entries (shaded) are the populations, drawn as discs, and the off-diagonal entries are the coherences, drawn as circles with a line at their phase; the area is proportional to the modulus of the entry. Top: after the first layer $F_\alpha^{\otimes2}$ of \cref{def:qubit-frft}, at the orders $\alpha=0$, $\pi/4$ and $\pi/2$, where $F_{\pi/2}=H$. Bottom: after the diagonal layer $D$ with $(\theta_1,\theta_2,\theta_{12})=(0.35,0.6,0.45)$, which rotates the phases of the coherences and leaves all moduli unchanged.}
\label{fig:coherence}
\end{figure}

It is rather natural to connect (fractional) IQP circuits to the resource theory of coherence~\cite{baumgratz2014quantifying,streltsov2017colloquium}.
We formulate it in the framework of Ref.~\cite{diaz2025unified}, in which a resource theory is specified by a preferred algebraic structure: the free operations are those that preserve the structure under conjugation, and the free states are, as a rule, those with the smallest orbits under them.
For coherence, the structure is the algebra of operators diagonal in the computational basis, spanned by the strings $Z_{\bm j}$, which are exactly the generators of the diagonal layer of all IQP circuits.
The unitaries preserving it are the monomial ones, which map basis states to basis states up to phases, and the free states are the basis states $\ket{\bm x}$. The circuit starts from a free state, and its diagonal layer is a free operation that leaves every $Z_{\bm j}$, and hence every population, unchanged (a genuinely incoherent operation~\cite{devicente2017genuine}).
In the case of a fractional IQP circuit, only the fractional layers are not free: conjugation by $F_{\alpha_k}$ maps $Z$ to
\begin{equation}
\label{eq:bias-coherence}
F_{\alpha_k}ZF_{\alpha_k}^\dagger=c_kZ+w_k\ket0\!\bra1+\bar w_k\ket1\!\bra0,
\end{equation}
with $c_k=\cos^2\alpha_k$ and the off-diagonal weight $w_k=\sin^2\alpha_k+i\sqrt2\,\sin\alpha_k\cos\alpha_k$, for which $|w_k|=\sqrt{1-\cos^4\alpha_k}$.
Ref.~\cite{diaz2025unified} quantifies the resource of Lie-algebraic theories by a generalized notion of purity, the normalized sum of the squared expectation values of the preferred operators, which is one on pure free states and decreases as the resource grows. Its analog for qubit $k$ after the first fractional layer is $\expval{Z_k}^2=\cos^4\alpha_k=c_k^2$.
We call $c_k$ the \emph{population bias} of the qubit, whose populations are $(1\pm c_k)/2$. The remaining weight is its coherence, $|w_k|=\sqrt{1-c_k^2}$ being the $l_1$-norm of coherence~\cite{baumgratz2014quantifying}. As the order increases from $0$ to $\pi/2$, the bias decreases from $1$ to $0$ and the coherence increases from $0$ to $1$. A regular IQP circuit has maximal coherence and no bias (\cref{fig:coherence}), and is thus the most resourceful circuit of the family. A fractional order gives up part of this coherence for bias, and we call a qubit with an intermediate value partially coherent.

\begin{definition}[Partial coherence]
\label{def:partial-coherence}
A pure qubit state is \emph{partially coherent} if its population bias $\lvert\expval{Z}\rvert$ and its
coherence are both nonzero, that is, if $0<\lvert\expval{Z}\rvert<1$. Qubit $k$
of a fractional IQP circuit is partially coherent if $F_{\alpha_k}\ket0$ is, that is, if
$\alpha_k\notin\quarterturns$.
\end{definition}

Partial coherence is directly related to the expressivity of the circuit. Coherence is necessary, since the diagonal layer cannot change the populations. More coherence, however, does not simply mean more expressivity. An IQP circuit is maximally coherent, but all of its basis strings enter the diagonal layer with the same weight, and the output is shaped by the interference between them alone. This restricts the distributions that it can produce, already on two qubits~\cite{kurkin2025universality}. A nonzero population bias relaxes this restriction by giving the diagonal layer unequal weights to act on. However, a qubit gains bias only by giving up coherence, since $c_k^2+|w_k|^2=1$, and the diagonal layer cannot convert one into the other. The trivial order thus has the bias without the coherence and the IQP order the coherence without the bias, while a partially coherent qubit has both. The orders of a fractional IQP circuit set the balance between the two on every qubit, and as we show in \cref{sec:expressivity}, this additional freedom is what makes these circuits more expressive than IQP circuits.

\subsection{Generalization to qudits}
\label{sec:qudit-generalization}

Both layers of the circuit have counterparts for $n$ qudits of dimension $d$, with basis states $\ket x$, $x\in\mathbb Z_d$; the formal definitions are given in \cref{app:qudits}.
In a qudit IQP circuit, the Hadamard gate is replaced by the qudit Hadamard gate $H_d$, the quantum Fourier transform over $\mathbb Z_d$, whose matrix is the Fourier matrix $F$ with entries $d^{-1/2}\omega^{xy}$, where $\omega=e^{i2\pi/d}$.
The Pauli operators are replaced by the clock and shift operators, $Z\ket x=\omega^x\ket x$ and $X\ket x=\ket{x+1}$.
For $d>2$ the strings $Z_{\bm j}=\bigotimes_kZ^{j_k}$ with $\bm j\in\mathbb Z_d^n$ are unitary but not Hermitian, so, following Ref.~\cite{huang2026spectral}, the diagonal layer is generated by
\begin{equation}
\label{eq:generators-qudit}
\mathcal Q_{\bm j}=\bigotimes_{k=1}^{n}\Big[\frac{1+i}{2}Z^{j_k}+\frac{1-i}{2}Z^{-j_k}\Big],
\end{equation}
that is, $D(\bm\theta)=\exp(i\sum_{\bm j\in\mathcal G}\theta_{\bm j}\mathcal Q_{\bm j})$ for a gate set $\mathcal G\subseteq\mathbb Z_d^n$.
These generators are diagonal and Hermitian, reduce to $Z_{\bm j}$ for $d=2$, and form a basis of the diagonal Hermitian operators, so that together they realize every diagonal unitary.

The fractional version of $H_d$ requires the choice of eigenvectors and of the integers $k$ noted above, and we make the standard one~\cite{dickinson1982,pei1997,candan2000}.
The matrix $S=X+X^\dagger+Z+Z^\dagger$ is a discrete analog of the harmonic oscillator and commutes with $H_d$.
Its real eigenvectors $v_k$ of definite parity take the place of the Hermite--Gauss functions that diagonalize the continuous transform.
They satisfy $H_dv_k=i^kv_k$, and the transform of order $\alpha$ is
\begin{equation}
\label{eq:frft-qudit}
F_{d,\alpha}=\sum_{k\in\mathcal I_d}e^{ik\alpha}\,v_kv_k^{T},
\end{equation}
where $\mathcal I_d=\{0,\dots,d-1\}$ for odd $d$ and $\mathcal I_d=\{0,\dots,d-2,d\}$ for even $d$.
It satisfies $F_{d,0}=\mathbb I$, $F_{d,\pi/2}=H_d$ and $F_{d,\alpha}F_{d,\beta}=F_{d,\alpha+\beta}$, and it is $2\pi$-periodic in $\alpha$.
For $d=2$, the vectors $v_0$ and $v_2$ are the $\pm1$ eigenvectors of $H$, so that $F_{2,\alpha}$ is the transform $F_\alpha$ of \cref{def:qubit-frft} and $\pi$-periodic.

A fractional qudit IQP circuit prepares the state of \cref{eq:fr-iqp-state} with $F_{\bm\alpha}=\bigotimes_kF_{d,\alpha_k}$ and the diagonal layer above, and when all orders equal $\pi/2$ it is a qudit IQP circuit.

For example, considering qutrits (i.e., $d=3$), the eigenvalues $1$, $i$ and $-1$ of $H_3$ are nondegenerate, and hence $v_0$, $v_1$ and $v_2$ are unique eigenvectors: $v_1=(\ket1-\ket2)/\sqrt2$, while $v_0$ and $v_2$ are proportional to $\ket0+H_3\ket0$ and $\ket0-H_3\ket0$, with $H_3\ket0=(\ket0+\ket1+\ket2)/\sqrt3$.
Hence, the fractional Fourier transform can be written as $F_{3,\alpha}=v_0v_0^{T}+e^{i\alpha}v_1v_1^{T}+e^{2i\alpha}v_2v_2^{T}$, and the first layer prepares on each qutrit
\begin{equation}
\label{eq:qutrit-state}
F_{3,\alpha}\ket0=e^{i\alpha}\big(\cos\alpha\,\ket0-i\sin\alpha\,H_3\ket0\big),
\end{equation}
the same expression as for a qubit, with $H$ replaced by $H_3$.
Its populations are $1-\tfrac23\sin^2\alpha$ on $\ket0$ and $\tfrac13\sin^2\alpha$ on each of $\ket1$ and $\ket2$.
They are neither concentrated on one basis state nor uniform exactly for $\alpha\notin\quarterturns$, so that, as for qubits, a qutrit is partially coherent at every order that is not a quarter turn.

\section{Classical hardness of fractional IQP circuits}
\label{sec:hardness}
Next, we turn to hardness arguments.
We first relate individual output probabilities of fractional IQP circuits to those of ordinary ones.
We then show that, at a common intermediate order, approximating the output probabilities of circuits of $Z$ and $CZ$ gates, which are classically simulable at the IQP order, is $\#\mathsf P$-hard, by a direct reduction from the gaps of cubic polynomials.
Hardness of sampling with multiplicative error follows as a corollary.

\subsection{Ising models, polynomials, and hardness of computing probabilities}
\label{sec:ising-poly}
The hardness results for IQP circuits start from \cref{eq:ising-output}, and we first bring the output probabilities of fractional IQP circuits into the same form. In \cref{eq:ising-output}, $\bm x$ is the measured output string, and the sum runs over the basis strings $\bm y$ on which the diagonal layer acts.
The first Hadamard layer gives all of them the same weight, so the sum is a uniform average over $\bm y$. With a fractional layer, the sum keeps its form, but the average over $\bm y$ is taken under a biased product distribution, which depends on the output string $\bm x$.

With the phase function $\Phi$ defined in \cref{sec:iqp-qubit}, we can write the output probabilities of a fractional IQP circuit as
\begin{equation}
\label{eq:fr-polynomial-gap}
p_{\bm\alpha,\bm\theta}(\bm x) = \Big[\prod_{k:x_k=1}(1-\cos^4\alpha_k)\Big]
\Big|\mathop{\mathbb E}_{\bm y\sim\mu_{\bm x}}\big[e^{i\Phi(\bm y)}(-1)^{\bm x\cdot\bm y}\big]\Big|^2.
\end{equation}
Here $\mu_{\bm x}$ is a distribution over strings $\bm y$ with independent bits. A qubit measured as $x_k=1$ has a uniform bit $y_k$ and contributes only the known factor $1-\cos^4\alpha_k$. A qubit measured as $x_k=0$ has the bit biased toward $0$, with $\Pr(y_k=1)=\tfrac12\sin^2\alpha_k$.
At the IQP order all bits are uniform and the prefactor is one, which recovers \cref{eq:ising-output}.

The spin-model correspondence of IQP circuits extends to fractional orders by adding local fields, while the interactions determined by the diagonal layer remain unchanged. As opposed to the regular IQP circuit, which corresponds to a partition function with purely imaginary parameters, here the fractional orders introduce additional real coefficients.

\begin{restatable}[Spin-model representation]{proposition}{propIsing}
\label{prop:ising}
Consider an $n$-qubit fractional IQP circuit with orders $\alpha_k\notin\pi\mathbb{Z}$. For an outcome $\bm x$, let the field on spin $k$ be
\begin{equation}
h_k(x_k)=
\begin{cases}
\operatorname{artanh}(\cos^2\alpha_k), & x_k=0,\\
-i\pi/2, & x_k=1,
\end{cases}
\end{equation}
and define the partition function
\begin{equation}
\label{eq:partition}
\begin{split}
\mathcal Z_{\bm\alpha,\bm\theta}(\bm x)
\coloneqq\sum_{\bm s\in\{\pm1\}^n}
\exp\Big(i\sum_{\bm j\in\mathcal G}\theta_{\bm j}\prod_{k=1}^ns_k^{j_k}+\sum_{k=1}^nh_k(x_k)s_k\Big).
\end{split}
\end{equation}
Then, the output probabilities can be written as
\begin{equation}
\label{eq:fr-spin-probability}
p_{\bm\alpha,\bm\theta}(\bm x)
=4^{-n}\Big[\prod_{k=1}^n(1-\cos^4\alpha_k)\Big]
\big|\mathcal Z_{\bm\alpha,\bm\theta}(\bm x)\big|^2.
\end{equation}
\end{restatable}

For a proof, see \cref{app:proofs-fr}.
The couplings $\theta_{\bm j}$ of $D(\bm\theta)$, including the many-body ones, and the fields at $x_k=1$ are imaginary. The fields at $x_k=0$ are real, and are those in which a free spin has magnetization $\cos^2\alpha_k$, the population bias of \cref{sec:partial-coherence}.
For fixed $D$, the probabilities depend on the orders only through $\cos^2\alpha_k$, so replacing $\alpha_k$ by $\pi-\alpha_k$ leaves the distribution unchanged.
The Boolean polynomial description of \cref{sec:iqp-qubit} extends in the same way.
For the layer $D_f$ of \cref{eq:poly-amp}, the expectation in \cref{eq:fr-polynomial-gap} becomes $\mathbb E_{\bm y\sim\mu_{\bm x}}[(-1)^{f(\bm y)+\bm x\cdot\bm y}]$, with the uniform average replaced by the biased one.

As for IQP circuits, such descriptions are the starting point for hardness arguments. The order interpolates between a trivial circuit at $\alpha=0$ and an IQP circuit at $\alpha=\pi/2$. For a common order $\alpha$, \cref{prop:order-complexity} in \cref{app:proofs-fr} bounds the distance of the output distribution from the trivial one and relates the probability of $1^n$ to its IQP value.
At small orders, the output is close to the string $0^n$, whatever the diagonal layer. Every output bit equals one with probability at most $1-\cos^4\alpha\approx2\alpha^2$, so the trivial sampler that always outputs $0^n$ has total-variation error at most about $2n\alpha^2$, and circuits whose orders decrease faster than $n^{-1/2}$ admit a classical sampler with vanishing total-variation error.
At every fixed nonzero order, in contrast, the probability of $1^n$ is the probability of $1^n$ for the IQP circuit with the same diagonal layer, times the known factor $(1-\cos^4\alpha)^n$. It is therefore as hard to compute as the ordinary IQP probability.

For the polynomial layers $D_f$ of \cref{eq:poly-amp} with $f$ of degree at most three,
which consist of polynomially many $Z$, $CZ$ and $CCZ$ gates, the output distribution $p_{\alpha,f}$ at a
common order $\alpha$ satisfies, by \cref{eq:fr-polynomial-gap} at $\bm x=1^n$,
$p_{\alpha,f}(1^n)=(1-\cos^4\alpha)^n\,4^{-n}\operatorname{gap}(f+\sum_ky_k)^2$, where
$\operatorname{gap}(f)=\sum_{\bm y}(-1)^{f(\bm y)}$. Since adding $\sum_ky_k$ only relabels the polynomials, approximating this probability to any
constant relative error $\eta<1$ is therefore $\#\mathsf P$-hard in the worst case at every fixed order
$\alpha\in(0,\pi)$~\cite{bremner2016average,montanaro2017quantum}, where querying disjoint copies of the circuit
reduces an error close to one, as in \cref{app:proof-qe-multiplicative}. The average-case conjecture of Ref.~\cite{bremner2016average} carries over to
$p_{\alpha,f}(1^n)$ in the same way, with its original ensemble and approximation parameters.

This reduction needs a $CCZ$ gate for every cubic monomial. With $Z$ and $CZ$ gates alone, the IQP circuit is Clifford and its output probabilities can be computed exactly~\cite{aaronson2004improved}, so by the rescaling above $p_{\alpha,f}(1^n)$ remains easy at every order. Outputs that also contain zeros, however, bring in the biased bits of \cref{eq:fr-polynomial-gap}, and in the next subsection we use them to encode cubic gaps with $Z$ and $CZ$ gates alone.

\subsection{\texorpdfstring{Hardness with $Z$ and $CZ$ gates}{Hardness with Z and CZ gates}}
\label{sec:qe-multiplicative}
Consider a diagonal layer consisting only of $Z$ and $CZ$ gates. Writing $F_\alpha=D_1R_x(\vartheta)D_2$ with diagonal $D_1$ and $D_2$, the angle of the conjugating rotation satisfies $\cos\vartheta=\cos^2\alpha$, which is the population bias of \cref{sec:partial-coherence}. Since $D_1$ commutes with the diagonal layer and $D_2$ does not affect the output probabilities, these circuits belong to the family of conjugated $CZ+Z$ circuits~\cite{karamchedu2024criterion}, a subclass of conjugated Clifford circuits~\cite{bouland2018complexity}.

\begin{restatable}[Hardness of approximating output probabilities]{theorem}{thmQeApprox}
    \label{thm:qe-approx}
    Fix a common fractional order
    $\alpha\in[0,\pi)$, and consider
    the family of fractional IQP circuits
    \begin{equation}
        \label{eq:qe-multiplicative-family}
        U_{\alpha,f}
        =
        F_\alpha^{\dagger\otimes n}
        D_f
        F_\alpha^{\otimes n},
        \qquad
        \deg(f)\le2,
    \end{equation}
    with output distributions $p_{\alpha,f}$. If $\alpha\in\{0,\pi/2\}$, its output
    probabilities can be computed exactly in polynomial time. Otherwise, computing
    $p_{\alpha,f}(\bm x)$ to within any constant relative error $\eta<1$ is $\#\mathsf P$-hard in the worst case
    under polynomial-time Turing reductions.
\end{restatable}

For a proof, see \cref{app:proof-qe-multiplicative}.
The reduction uses eleven auxiliary qubits for each cubic monomial $b_1b_2b_3$. Selecting output $1$ on one auxiliary qubit and $0$ on the other ten gives one uniform bit and ten biased bits in \cref{eq:fr-polynomial-gap}. A quadratic phase on these bits and $b_1,b_2,b_3$, multiplied by the sign from the selected output and averaged over the auxiliary bits, gives
\begin{equation}
    B_c(-1)^{b_1b_2b_3},\qquad B_c=\frac{c^3-c^7}{2},
\end{equation}
where $c=\cos^2\alpha$ is the population bias, so that a biased bit $a$ has $\mathbb E[(-1)^a]=c$.

The factor $B_c$ vanishes at the two easy orders and is positive exactly when the qubits are partially coherent (\cref{def:partial-coherence}). Using a fresh block for each monomial reproduces the cubic sign inside the expectation. The selected output probability is then proportional to the squared normalized gap, and a reference circuit with the same number of blocks cancels the proportionality factor (\cref{app:proof-qe-multiplicative}).

\subsection{Consequences for classical sampling}
\label{sec:fr-sampling}
Suppose an efficient classical sampler reproduces each output probability within a factor $1+\varepsilon$. Stockmeyer's approximate counting algorithm~\cite{stockmeyer1985approximation} gives a randomized estimate, with an $\mathsf{NP}$ oracle, of the probability that the sampler returns a specified string. This also approximates the circuit probability within a constant factor. Combining this estimate with \cref{thm:qe-approx} gives the following corollary.

\begin{restatable}[Multiplicative-error sampling hardness]{corollary}{corQeMultiplicative}
    \label{cor:qe-multiplicative}
    Fix a common fractional order $\alpha\in[0,\pi)$ and a constant $\varepsilon\ge0$. Assuming
    that the polynomial hierarchy is infinite, the family of \cref{eq:qe-multiplicative-family}
    admits efficient classical sampling with worst-case multiplicative error $\varepsilon$ if and
    only if $\alpha\in\{0,\pi/2\}$.
\end{restatable}
The proof is given in \cref{app:proof-qe-multiplicative}.
For $\varepsilon<\sqrt2-1$, \cref{cor:qe-multiplicative} also follows from Theorem~5.14 of
Ref.~\cite{karamchedu2024criterion}, which is proved by postselection. \Cref{thm:qe-approx}, however, does not use postselection, and it reduces a $\#\mathsf P$-hard counting problem to a single output probability of an explicit circuit.
The easy orders are exactly those at which the qubits are not partially coherent
(\cref{def:partial-coherence}), i.e., the bias $\cos\vartheta=\cos^2\alpha$ is one at $\alpha=0$ and zero at the IQP order. For $Z$ and $CZ$ gates, partial coherence is therefore necessary and sufficient for this hardness, and it coincides with $F_\alpha$ not being a Clifford gate.

Of course, \cref{cor:qe-multiplicative} is weaker than hardness at constant total-variation error, since a sampler with multiplicative error $\varepsilon$ also has total-variation error at most $\varepsilon/2$.
Whether an efficient classical sampler can achieve small constant total-variation error at a fixed intermediate order remains open. Already for ordinary IQP circuits, hardness in this setting rests on an average-case conjecture: approximate counting~\cite{stockmeyer1985approximation} and anticoncentration reduce sampling to approximating most output probabilities, which is conjectured to be $\#\mathsf P$-hard~\cite{bremner2016average}. At intermediate orders, the output concentrates around a biased product distribution and its strings are no longer equivalent, so both anticoncentration and the conjecture would have to be adapted.

\section{Expressivity separations}
\label{sec:expressivity}

In this section, we show that fractional IQP circuits are strictly more expressive than their ordinary counterparts.
As we show later, none of these circuits is able to represent the full probability simplex $\Delta_{n}$ for $n\ge3$; however, there is a strict expressivity hierarchy between the relevant special cases of \cref{def:fr-iqp-qubit}.
To study these relationships, let us define the relevant classes of probability distributions using gate sets of bounded locality.

\begin{definition}[Distribution classes]
\label{def:iqp_classes}
Take the gate set $\mathcal G_k\coloneqq\{\bm j\in\{0,1\}^n:\ 1\le|\bm j|\le k\}$,
where $|\bm \cdot |$ is the Hamming weight, and let $D(\bm\theta)=\exp\big(i\sum_{\bm j\in\mathcal G_k}\theta_{\bm j} Z_{\bm j}\big)$ be the corresponding diagonal layer. For orders $\bm\alpha\in\mathbb R^n$ and angles $\bm\theta\in\mathbb R^{|{\mathcal G_k}|}$, let $p_{\bm\alpha,\bm\theta}(\bm x)$ denote the output distribution of the corresponding circuit of \cref{def:fr-iqp-qubit}. We consider the following subsets of $\Delta_{n}$, in which the angles are arbitrary and only the orders are constrained:
\begin{subequations}
\label{eq:classes}
\begin{align}
\label{eq:iqp-class}
\DIQP_{n,k}&\coloneqq\big\{p_{\bm\alpha,\bm\theta}\;:\;\bm\alpha=(\tfrac\pi2,\dots,\tfrac\pi2)\big\},\\
\label{eq:friqp-class}
\DfrIQP_{n,k}&\coloneqq\big\{p_{\bm\alpha,\bm\theta}\;:\;\bm\alpha=(\alpha,\dots,\alpha),\ \alpha\in[0,\pi)\big\},\\
\label{eq:friqp-extended-class}
\DfrIQPstar_{n,k}&\coloneqq\big\{p_{\bm\alpha,\bm\theta}\;:\;\bm\alpha\in[0,\pi)^n\big\}.
\end{align}
\end{subequations}
\end{definition}
Since $F_{\pi/2}=H$, the first class consists exactly of the output distributions of regular IQP circuits. The second uses the same free fractional order on all qubits, and the third an independent order $\alpha_k$ on each, so $\DIQP_{n,k}\subseteq\DfrIQP_{n,k}\subseteq\DfrIQPstar_{n,k}$ by construction. Restricting the orders to $[0,\pi)$ loses nothing since $F_{\alpha}$ is $\pi$-periodic. Furthermore, it is easy to see that allowing general single-qubit unitaries instead of the fractional Fourier gates brings no additional expressivity for the output probability distributions.

\subsection{Separation at every locality}
\label{sec:no-hidden}

Fractional orders show their expressive power already for $k=2$, that is, when the diagonal layers of both the IQP and the fractional circuits consist of the $n(n+1)/2$ one- and two-qubit $Z$ rotations. This is connected to the fact that IQP circuits on $2$ qubits are not universal (as shown in Ref.~\cite{kurkin2025universality}), but in our case, a single fractional order recovers this universality.
However, the separation is not specific to two-local gate sets: the following strict hierarchy holds for every locality $2\le k\le n$. The largest of these gate sets, $\mathcal G_n$, contains every $Z$ rotation and describes the general representational power of the circuits.

\begin{restatable}[Expressivity hierarchy for qubits]{theorem}{thmHierarchy}
\label{thm:hierarchy}
For every $n\ge3$ and every locality $2\le k\le n$, the distribution classes are connected by the strict inclusions
\begin{equation}
\label{eq:chain}
\DIQP_{n,k}\;\subsetneq\;\DfrIQP_{n,k}\;\subsetneq\;
\DfrIQPstar_{n,k}\;\subsetneq\;\Delta_n.
\end{equation}
At $n=2$, where $k=2$, the right-hand end of the chain collapses:
$\DIQP_{2,2}\subsetneq\DfrIQP_{2,2}=
\DfrIQPstar_{2,2}=\Delta_2$.
\end{restatable}

The proof is given in \cref{app:proofs-hierarchy}; here we sketch its main ideas. All three classes grow with the gate set, because a gate that is not needed may be given the angle zero. It therefore suffices to produce the witness of each strict inclusion in the larger class with one- and two-qubit gates, and to exclude it from the smaller class for the full gate set.
The exclusions rest on a membership criterion that removes the search over the angles. With the full gate set, the diagonal layer can imprint arbitrary phases on the state prepared by the first fractional layer, but it cannot change its computational-basis populations.
A state $\ket\eta$ is therefore an output state of a fractional IQP circuit with the orders $\bm\alpha$ if and only if $F_{\bm\alpha}\ket\eta$ has the same populations as $F_{\bm\alpha}\ket{0^n}$, and a distribution is produced if and only if it is the outcome distribution of such a state. The criterion has two consequences. First, for IQP circuits these populations are uniform, which no state with exactly three nonzero amplitudes achieves, so no IQP circuit has exactly three outcomes. Second, if an output bit takes the value $1$ with nonzero probability and no two outcomes differ in this bit alone, then the corresponding qubit must have the IQP order.

The witnesses follow from these two facts. For the first inclusion it is the two-qubit example of Ref.~\cite{kurkin2025universality}, the uniform distribution on $\{00,01,10\}$, padded by zeros when $n>2$. It has three nonzero entries, so no IQP circuit produces it. A fractional circuit with one- and two-qubit gates on these two qubits does: the amplitude on $11$ cancels at every order, while the string $00$ receives the weight $\cos^4\alpha$, which vanishes only at the IQP order. For the second inclusion a further qubit is fixed to $1$. This forces a shared order to be the IQP order, which excludes the distribution, whereas independent orders still produce it. For the third inclusion we take the uniform distribution on the three strings with a single zero among the first three bits. Here every order is forced to be the IQP order, and the distribution would again be an IQP output with three nonzero entries. At $n=2$ the chain collapses because the criterion can be met for every distribution (\cref{lemma:univ2}).
Finally, the witnesses need only single-qubit gates and the two-qubit gates $Z_1Z_2$ and $Z_2Z_3$, so the chain also holds for every gate set that contains these, such as nearest-neighbor gates on a line.

\subsection{Separation with hidden qubits}
\label{sec:hidden}
Having established that our generalized fractional IQP circuits are strictly more powerful than their ordinary counterparts, we now turn to the question of whether this separation is maintained when hidden qubits are used.
In Ref.~\cite{kurkin2025universality}, it was shown that regular IQP circuits on $n$ qubits can be made universal by adding $n+1$ hidden qubits that are traced out before measurement. However, this construction assumes the full gate set, which is not feasible, as it leads to exponential circuit depth. Here we first consider a more practical scenario: we allow any number of hidden qubits, but limit the maximal gate locality to $2$.
For $m$ hidden qubits and each class $\mathcal C\in\{\mathrm{IQP},\mathrm{frIQP},\mathrm{frIQP*}\}$, let $\mathcal D_{n,k}^{\mathcal C}[m]$ be the set of marginal distributions on the first $n$ qubits of the distributions in $\mathcal D_{n+m,k}^{\mathcal C}$. The first $n$ qubits are the visible ones and the last $m$ the hidden ones. With one- and two-qubit gates the separation is maintained for every number of hidden qubits.

\begin{restatable}[Hierarchy with one- and two-qubit gates and hidden qubits]{theorem}{thmLocalHiddenSep}
\label{thm:local-hidden-sep}
For every $n\ge3$ and every number $m\ge1$ of hidden qubits, the classes with one- and two-qubit gates are connected by the strict inclusions
\begin{equation}
\label{eq:local-hidden-sep}
\DIQP_{n,2}[m]\;\subsetneq\;\DfrIQP_{n,2}[m]\;\subsetneq\;
\DfrIQPstar_{n,2}[m]\;\subsetneq\;\Delta_n.
\end{equation}
\end{restatable}
The simple reason behind these strict inclusions is that a hidden qubit can shift the single-qubit angles of the visible qubits, by a random sign times a fixed angle, but it cannot change their two-qubit angles. For $n=2$, fractional circuits are universal already without hidden qubits (\cref{thm:hierarchy}), whereas IQP circuits with one- and two-qubit gates are not universal with any number of them. The separation is, however, one between architectures. The hidden qubits can be replaced by independent binary random variables in the single-qubit angles, uniform for IQP circuits, whereas a classical mixture of two IQP circuits with different two-qubit angles already produces the witness of the first inclusion. The replacement of hidden qubits by classical random variables is made precise in \cref{sec:hidden-classical}.

With the full gate set, hidden qubits are more powerful~\cite{kurkin2025universality}, so that with sufficiently many hidden qubits all three classes coincide. With few hidden qubits the separation persists. As long as the number $m$ of hidden qubits satisfies $m\leq(n-3)/2$, IQP circuits remain strictly less expressive than fractional circuits with independent orders, and the latter are not universal either, as we show in \cref{thm:hidden-sep} of \cref{app:proofs-full-hidden}.

\subsection{Hidden qubits as classical randomness}
\label{sec:hidden-classical}

What is important from an implementation perspective is that the hidden qubits can be replaced by classical random variables.
For IQP circuits this is known: tracing out the hidden qubits leaves a uniform mixture of $2^m$ states on the visible ones (Lemma~7 of Ref.~\cite{kurkin2025universality}), and such a mixture of IQP circuits can be deployed by drawing the component classically for every shot~\cite{slim2026calorimeter,lee2026mixed}.

The same holds for fractional circuits with any gate set: the hidden qubits only flip the signs of some angles at random, but the corresponding latent distribution changes.

\begin{restatable}[Hidden qubits as a latent variable]{proposition}{propLatent}
\label{prop:latent}
Take a fractional IQP circuit on $n+m$ qubits with the orders $\bm\alpha$ on the first $n$ (visible) qubits, the orders $\bm\alpha'$ on the last $m$ (hidden) ones and the gate set $\mathcal G$, and write each gate as $\bm j=(\bm j_v,\bm j_h)$, with its visible part $\bm j_v\in\{0,1\}^n$ and its hidden part $\bm j_h\in\{0,1\}^m$. The visible outcomes of the circuit have the same distribution as the outcomes of the following procedure.
\begin{enumerate}
\item Draw $\bm y\in\{0,1\}^m$ with independent bits, $\Pr(y_k=1)=\tfrac12\sin^2\alpha'_k$.
\item Run the $n$-qubit fractional IQP circuit with the orders $\bm\alpha$ and the diagonal layer
\begin{equation}
\label{eq:latent-layer}
D_{\bm y}=\exp\Big(i\sum_{\bm j\in\mathcal G}(-1)^{\bm j_h\cdot\bm y}\,\theta_{\bm j}Z_{\bm j_v}\Big).
\end{equation}
\item Measure its $n$ qubits in the computational basis.
\end{enumerate}
Moreover, the reduced state of the visible qubits is $\sum_{\bm y}\pi_{\bm y}\ket{\phi_{\bm y}}\!\bra{\phi_{\bm y}}$, where $\pi_{\bm y}$ is the probability of $\bm y$ in step~1 and $\ket{\phi_{\bm y}}$ is the output state of step~2.
\end{restatable}

The proof is given in \cref{app:proofs-latent}. A gate on visible and hidden qubits thus becomes a gate on its visible qubits whose angle has a random sign, and gates on hidden qubits alone drop out. No gate grows, and each shot needs a single draw of $\bm y$. For IQP circuits the bits of $\bm y$ are uniform, and here they follow a more complicated, but still product distribution.
The hidden qubits therefore act as a classical latent variable, whose distribution is set by the hidden orders.

\section{Classical estimation of expectation values}
\label{sec:trainability}

For IQP circuits, \cref{sec:iqp-estimation} gives a bounded classical estimator for every $Z$-string expectation value, on which MMD$^2$-based validation and classical training rest. It relies on Hadamard conjugation mapping a Pauli string to another Pauli string, which shifts basis strings deterministically up to a phase. The qudit analog replaces bit flips by cyclic shifts and applies to Weyl--Heisenberg strings~\cite{huang2026spectral}.

In this section, we give classical estimators for fractional IQP circuits on qubits, with an independent order $\alpha_k$ on every qubit.
A $Z$-string is no longer mapped to a single Pauli string by the last layer, but the input state and the observable remain products over the qubits and the middle layer is diagonal.
This suffices for a path-sum estimator of the Fourier coefficients $\expval{Z_{\bm a}}$, in which a sample costs as much as for an IQP circuit, while the number of samples grows by a factor of at most $25/16$ per qubit.
The same path sum estimates marginal probabilities at a cost independent of the orders, and through them the MMD$^2$ in polynomial time.
We close with two applications, the validation of devices and the classical training of generative models.

\subsection{Fourier coefficient estimation}
\label{sec:pathsum}

First, we show how to estimate the Fourier coefficient $\expval{Z_{\bm a}}$ of the output distribution for a string
$\bm a\in\{0,1\}^n$.
For an ordinary IQP circuit, moving the final Hadamard layer
onto the observable turns $Z_{\bm a}$ into $X_{\bm a}$, since $HZH=X$.
This pairs every basis string $\bm z$ with $\bm z\oplus\bm a$, and the estimator of \cref{eq:vdn-iqp} averages the cosine of the phase difference between the two strings over uniformly random $\bm z$~\cite{vandennest2011simulating}. We call this estimator the van den Nest estimator.
At a fractional order, however, the operator $F_{\alpha_k}ZF_{\alpha_k}^\dagger$ decomposes into a linear combination of $X$, $Y$ and $Z$ (\cref{eq:bias-coherence}).
As a result, in the adaptation of the van den Nest estimator to this case, a basis string $\bm z$ is then paired with the basis strings $\bm z\oplus\bm t$, where the shift $\bm t$ marks the flipped bits, and the kept bits, marked by $\bm a\oplus\bm t$, supply a sign.

In the following, let us denote the support of $Z_{\bm a}$ by $S$.
On a site $k \in S$, the operator $Z$ carries the weight $c_k=\cos^2\alpha_k$ and the operators $X,Y$ together carry the weight $1-c_k^2$; we denote their sum by $\kappa_k=1+c_k(1-c_k)$.
We therefore flip every bit in $S$ independently with probability $(1-c_k^2)/\kappa_k$ and keep the bits outside $S$.
Given the shift, the flipped bits of $\bm z$ are uniform, and every other bit follows the populations of
$F_{\alpha_k}\ket0$, so that it equals one with probability $(1-c_k)/2$. Denoting this joint distribution of $(\bm t,\bm z)$ by $\tau_{\bm a}$ and restoring the normalization
$K=\prod_{k\in S}\kappa_k$ gives us
\begin{equation}
\label{eq:pathsum}
    \expval{Z_{\bm a}}=K \mathop{\mathbb E}_{(\bm t,\bm z)\sim\tau_{\bm a}}\!\left[
    (-1)^{(\bm a\oplus\bm t)\cdot\bm z}\cos\Delta(\bm t,\bm z)\right],
\end{equation}
where $\Delta(\bm t,\bm z)=\Phi(\bm z)-\Phi(\bm z\oplus\bm t)$. We derive this formula in \cref{app:pathsum}, where we also bound the cost of its sample mean.

\begin{restatable}[Van den Nest estimation of Fourier coefficients]{theorem}{thmPathsum}
\label{thm:pathsum}
For an $n$-qubit fractional IQP circuit with gate set $\mathcal G$, a string $\bm a\in\{0,1\}^n$ and
$\varepsilon,\delta\in(0,1)$, the Fourier coefficient $\expval{Z_{\bm a}}$ can be estimated
classically to additive error $\varepsilon$ with probability at least $1-\delta$ in time
\begin{equation}
\label{eq:pathsum-runtime}
O\!\left(n(1+|\mathcal G|)K^2\varepsilon^{-2}\log(2/\delta)\right),
\end{equation}
where $K=\prod_{k\in S}\kappa_k\le(5/4)^{|\bm a|}$ and $|\cdot|$ is the Hamming weight, and $S$ is the support of $Z_{\bm a}$.
\end{restatable}

\begin{figure}[t]
    \centering
    \includegraphics[width=\columnwidth]{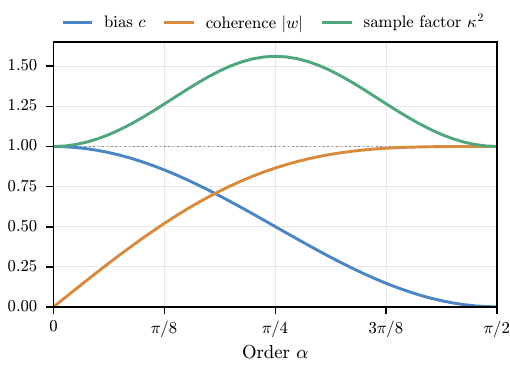}
    \caption{\textbf{Bias, coherence, and sampling overhead of a fractional qubit.} The bias $c=\cos^2\alpha$ and the coherence $|w|=\sqrt{1-c^2}$ of $F_\alpha\ket0$ as functions of the order $\alpha$, and the factor $\kappa^2=[1+c(1-c)]^2$ by which a qubit of order $\alpha$ in the support of $Z_{\bm a}$ multiplies the number of samples in \cref{thm:pathsum}. The dotted line marks the value $\kappa^2=1$ of ordinary IQP circuits~\cite{vandennest2011simulating}.}
    \label{fig:example}
\end{figure}

If all orders are $\pi/2$, every bit in $S$ is flipped, every bit of $\bm z$ is uniform and $K=1$, so that \cref{eq:pathsum} reduces to \cref{eq:vdn-iqp}.
In general, $\kappa_k=1+\tfrac14\sin^2(2\alpha_k)$, so the factor $K^2$ by which the number of samples grows is polynomial whenever
$\sum_{k\in S}\sin^2(2\alpha_k)=O(\log n)$.
\Cref{fig:example} shows the factor $\kappa_k^2$ of a single qubit together with the bias and the coherence of \cref{eq:bias-coherence}. It is largest, $25/16$, at $\alpha_k=\pi/4$, where $c_k=1/2$.

\subsection{Marginal probability estimation}
\label{sec:marginals}

Next, we derive an algorithm for efficiently estimating the marginal probabilities in a fractional IQP circuit.
For a subset $R\subseteq[n]$ of qubits and outcomes $\bm b\in\{0,1\}^{|R|}$ indexed by $k\in R$, let $p_R(\bm b)$ denote the probability that the output of a fractional IQP circuit equals $\bm b$ on $R$.
For IQP circuits, it is well-known that the marginal probabilities can be estimated classically to additive precision~\cite{pashayan2020estimation}.
Since $p_R(\bm b)$ is the average of $(-1)^{\bm a_R\cdot\bm b}\expval{Z_{\bm a}}$ over the strings $\bm a$ supported in $R$,
\cref{thm:pathsum} gives such estimates for fractional IQP circuits as well, but with samples bounded only by $\prod_{k\in R}\kappa_k$, which grows exponentially with $|R|$ in general.
Interestingly, a similar sum for the projector onto $\bm b$ avoids this factor:

\begin{restatable}[Marginal probabilities]{proposition}{propMarginals}
\label{prop:marginals}
    Consider an $n$-qubit fractional IQP circuit with gate set $\mathcal G$, a set $R\subseteq[n]$ of
    qubits and outcome $\bm b\in\{0,1\}^{|R|}$ on them. For $\varepsilon,\delta\in(0,1)$, the marginal
    probability $p_R(\bm b)$ that the output of the circuit equals $\bm b$ on $R$ can be estimated
    classically to additive error $\varepsilon$ with probability at least $1-\delta$ in time
    $O(n|\mathcal G|\varepsilon^{-2}\log(1/\delta))$.
\end{restatable}

For a proof, please refer to \cref{app:marginals}, where the estimate is the mean of independent samples of a random variable $A_{R,\bm b}$ with mean $p_R(\bm b)$ and absolute value at most one.
As for an ordinary IQP circuit, a sample costs $O(n|\mathcal G|)$, where $|\mathcal G|$ is the number of diagonal gates in the circuit, and since the samples are bounded by one, their number depends neither on $R$ nor on the orders, unlike in \cref{thm:pathsum}.

\subsection{Estimation of squared maximum mean discrepancy}
\label{sec:mmd-marginals}

Interestingly, the marginal probabilities give a route to the MMD$^2$ of \cref{sec:iqp-estimation}, whose cost can be much less than using $Z$-string expectation values.
For the Gaussian kernel $K(\bm x)=e^{-|\bm x|/2\sigma^2}$, let
$R\subseteq[n]$ contain every qubit independently with probability $\lambda_\sigma=1-e^{-1/2\sigma^2}$, and denote its distribution by $\nu_\sigma$.
Two strings $\bm x$ and $\bm y$ then agree on $R$ with probability $(1-\lambda_\sigma)^{|\bm x\oplus\bm y|}=K(\bm x\oplus\bm y)$, so the MMD$^2$ between the output distribution $p=p_{\bm\alpha,\bm\theta}$ and a distribution $q$ can be formulated as an average of distances between marginals, i.e.,
\begin{equation}
\label{eq:mmd-marginals}
    \mathrm{MMD}^2(p,q)=\mathop{\mathbb E}_{R\sim\nu_\sigma}\big[\|p_R-q_R\|_2^2\big].
\end{equation}
Given samples of $q$, the terms $\|q_R\|_2^2$ and cross-terms $\sum_{\bm b}p_R(\bm b)q_R(\bm b)$ are the means of the indicator that two samples of $q$ agree on $R$ and of $A_{R,\bm y_R}$ of \cref{prop:marginals} for a sample $\bm y$ of $q$.
The collision probability $\|p_R\|_2^2$ is dominated by the outcomes with large $p_R(\bm b)$, which a variant of the Kushilevitz--Mansour algorithm~\cite{kushilevitz1993learning} finds by a prefix search with additive estimates of marginals, as in Ref.~\cite{schwarz2013simulating}.
Finally, a multilevel Monte Carlo estimator~\cite{giles2008multilevel} then reduces the number of samples (\cref{sec:polynomial-mmd}).

\begin{restatable}[MMD$^2$ of fractional IQP circuits]{theorem}{thmMmdFr}
\label{thm:mmd-fr}
    Let $q$ be a distribution on $\{0,1\}^n$, let $\sigma>0$ be a Gaussian bandwidth, and let $\varepsilon,\delta\in(0,1)$.
    Given $O(\varepsilon^{-2}\log(2/\delta))$ independent samples of $q$, the MMD$^2$ between the output distribution $p_{\bm\alpha,\bm\theta}$ of an $n$-qubit fractional IQP circuit with gate set $\mathcal G$ and $q$ can be estimated classically to additive error $\varepsilon$ with probability at least $1-\delta$ in time
    \begin{equation}
        \label{eq:mmd-marginals-cost}
        O\Big(n^2|\mathcal G|\varepsilon^{-3}\log\frac{n+1}{\varepsilon}\log\frac2\delta\Big).
    \end{equation}
\end{restatable}

The proof is given in \cref{app:proof-mmd-fr}.
The runtime remains polynomial at all orders and for every Gaussian bandwidth, where large bandwidths require fewer samples, since $R$ contains only $n\lambda_\sigma$ qubits on average.
In contrast, through $Z$-string expectation values, the MMD$^2$ requires strings of average weight $\varrho n$, for which the bound of \cref{thm:pathsum} is polynomial at generic orders only if $\varrho n=O(\log n)$.
The estimators of \cref{prop:marginals,thm:mmd-fr} extend to the qudit circuits of \cref{sec:qudit-generalization}, with the Hamming distance on $\mathbb Z_d^n$ in the Gaussian kernel and $d$ instead of two extensions of every prefix in the search.

\subsection{Applications}
\cref{thm:pathsum} establishes that low-weight Fourier coefficients can be estimated efficiently classically, while
\cref{prop:marginals,thm:mmd-fr} show that the marginal probabilities and the MMD$^2$ of a fractional IQP circuit can be estimated in polynomial time.
Therefore these algorithms enable several alternative approaches for applications such as validating fractional IQP circuits on quantum hardware and classically training quantum generative models, as introduced in \cref{sec:iqp-applications}.

\subsubsection{Validation of fractional IQP circuits}
\label{sec:validation_application}

For fractional IQP circuits, \cref{thm:mmd-fr} provides the MMD$^2$-based validation of \cref{def:partial-verification},
where the dataset $\bm x_1,\dots,\bm x_M$ consists of the shots of a device with output distribution $q$.
For $M=O(\varepsilon^{-2}\log(2/\delta))$ independent shots and in the time of \cref{eq:mmd-marginals-cost}, the estimate is within $\varepsilon$ of $\mathrm{MMD}^2(p_{\bm\alpha,\bm\theta},q)$ with probability at least $1-\delta$, at all orders and for every bandwidth.
It is then at most $\varepsilon$ for an ideal device, so that a larger estimate indicates a deviation from the circuit, and it is larger whenever $\mathrm{MMD}^2(p_{\bm\alpha,\bm\theta},q)>2\varepsilon$.

\cref{thm:pathsum} provides the validation for other distance measures. Each $\expval{Z_{\bm a}}$ is estimated classically and compared with the empirical correlator $\hat p_{\mathrm{data}}(\bm a)$, and by a union bound $M=O(\varepsilon^{-2}\log(m/\delta))$ shots resolve all $m$ deviations to within $\varepsilon$.
This is efficient for masks with polynomial $K^2$, in particular for all masks of weight $O(\log n)$. Unlike the single value of the MMD$^2$, it identifies the correlators, and thereby the qubits, on which the device deviates.

As for IQP circuits, both tests validate a trusted device and make no claim against an adversarial one.
A classical sampler matches a circuit in MMD$^2$ whenever its low-order parities can be estimated classically, in a time that is polynomial in $n$ but with an exponent that grows quickly with the accuracy~\cite{crognaletti2026train,kurkin2026towards}, whereas the cost of \cref{thm:mmd-fr} is a fixed polynomial. Hence, unless a faster sampler exists, this leaves a polynomial gap between spoofing the validation classically and running it.
What classically computable quantities such as these can reveal about a quantum circuit is discussed more broadly in Ref.~\cite{dunjko2026benchmarking}.

\subsubsection{Generative modeling with classical training}
\label{sec:tcdq}
Fractional IQP circuits can be trained classically in the scheme of \cref{sec:iqp-training}. The model is the output distribution $p_{\bm\alpha,\bm\theta}$ of the circuit, with the angles $\bm\theta$ and the orders $\bm\alpha$ as trainable parameters, and the loss is its MMD$^2$ to the data.
With the data as the samples of $q$, \cref{thm:mmd-fr} estimates this loss in polynomial time at all orders and for every bandwidth, as for IQP circuits.
Through $Z$-string expectation values, in contrast, the estimate is efficient only for large bandwidths (\cref{sec:mmd-marginals}). This is also the regime in which the MMD$^2$ avoids exponential concentration, at the price of being less sensitive to high-order correlations~\cite{rudolph2024trainability}.

The gradient of the estimated loss with respect to all angles and orders can be obtained by automatic differentiation, as for IQP circuits~\cite{recio2025train,armengol2025iqpopt}, with two modifications.
First, the probabilities of the sampled bits depend on the orders, which must be taken into account by adding to the derivative of each sample its value times the derivative of the log-probability of its bits (the score-function term). Second, the outcomes retained by the Kushilevitz--Mansour search must be treated as constants.

\section{Numerical demonstrations}
\label{sec:numerics}
In this section, we demonstrate the expressivity separations of \cref{sec:expressivity} through numerical experiments. We first show that the separation is especially pronounced on problem-informed, sparse ans\"atze, and then we illustrate training dense circuits in the presence of hidden qubits.
These two experiments are defined over small-scale problems, up to $25$ qubits, so that the output distribution can be computed exactly and the total variation distance to the target can be evaluated. For these experiments, we compute the MMD$^2$ loss using the approach of \cref{thm:pathsum}. Finally, we train circuits on $256$ qubits using the stochastic estimators of \cref{sec:trainability}.

The target distribution construction relies on the Markov network formalism of Ref.~\cite{bako2026problem}, which allows one to generate random ensembles of distributions with a given correlation structure. With this method, we first fix a graph structure, then assign random factor tables to each clique (maximal clique or a subset thereof) and compute the target distribution by multiplying the factors and normalizing.

\subsection{Problem-informed ans\"atze}
\label{sec:numerics-mrf}
\begin{figure*}[t]
    \centering
    \includegraphics[width=\textwidth]{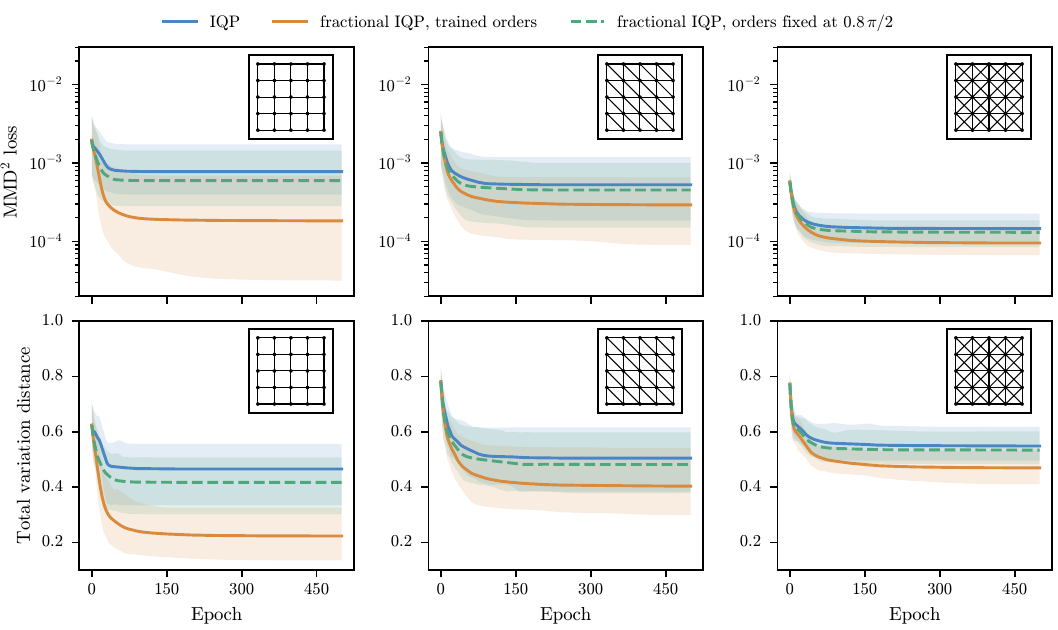}
    \caption{\textbf{Training on lattice Markov networks.} The MMD$^2$ loss (top) and the total variation distance between the model and the target (bottom) during the training on the exact MMD$^2$, for random Markov networks on the $5\times5$ lattice ($25$ qubits) with nearest-neighbor edges (left) and with one (middle) or both (right) diagonals of every plaquette added, as shown in the insets. The lines are means over ten targets, the bands extend from the smallest to the largest value.}
    \label{fig:mrf-numerics}
\end{figure*}
The separations of \cref{sec:expressivity} concern the distributions that the circuits can produce, not those that training finds. We therefore compare IQP and fractional IQP circuits as generative models on $25$ qubits, where the loss can still be computed exactly: the exact MMD$^2$ is obtained from the full output distribution and the full target distribution, without sampling, so that the differences between the models are not due to an estimator.

The targets are random Markov networks on the $5\times5$ square lattice, with one factor for every maximal clique $C$ of a graph and factor entries drawn uniformly from $(0,100)$. We use three graphs, the lattice with nearest-neighbor edges and the same with one or both diagonals of every plaquette added, whose maximal cliques are edges, triangles and plaquettes, respectively. These graphs are shown in the insets of \cref{fig:mrf-numerics}.
The gate set $\mathcal G$ follows the quantum circuit Markov random field ansatz of Ref.~\cite{bako2026problem}, with one generator $Z_{\bm j}$ for every nonempty subset of a maximal clique, which gives $65$, $113$ and $177$ gates.
With this gate set we train the IQP circuit, the fractional IQP circuit of \cref{def:fr-iqp-qubit} with the orders $\bm\alpha$ as additional parameters, and the circuit of the fixed order $\alpha=0.8\cdot\pi/2$. The loss is the MMD$^2$ with the Gaussian kernel of bandwidth $\sigma=0.85$. The three models start from the same random multi-qubit angles, with single-qubit angles chosen such that the single-bit marginals are those of the target, and the trained orders start at $0.8\cdot\pi/2$. The training consists of $500$ steps of the Adam optimizer.

\Cref{fig:mrf-numerics} shows the MMD$^2$ and the TV distance between these models and the targets, for ensembles of ten targets on each graph. The separation of \cref{sec:expressivity} is visible in both metrics, especially for sparse graphs.
The circuit with trained orders ends below the IQP circuit on all thirty targets, both in the MMD$^2$ and in the total variation distance.
The gain decreases as the graph becomes denser. The increase in TV distance for all models is likely due to the limitations of the MMD$^2$ with a single bandwidth, not necessarily the limitations of the models.
The circuit of fixed order lies between the two, with a lower MMD$^2$ than the IQP circuit on all thirty targets, so that part of the gain requires no additional parameters. The trained orders end at intermediate values, with a median bias $c_k$ of $0.38$, $0.28$ and $0.22$.
This comparison shows that, with the same gate set, start and optimizer, training also finds the better distributions. At larger sizes the loss has to be estimated as in \cref{sec:mmd-marginals}; we test the effect of the estimation error in \cref{sec:numerics-sampled}.

\subsection{All-to-all circuits and hidden qubits}
\label{sec:numerics-hidden}
\begin{figure}[htbp]
    \centering
    \includegraphics[width=\columnwidth]{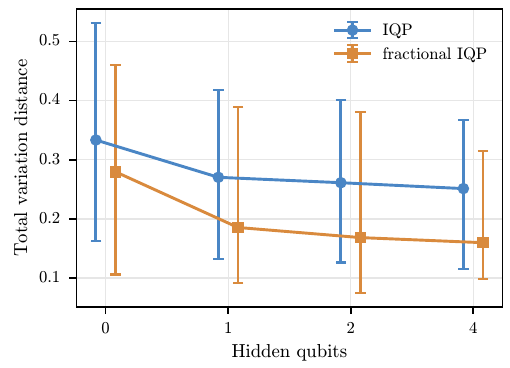}
    \caption{\textbf{Effect of hidden qubits.} Final total variation distance of the trained models to the targets, for IQP and fractional IQP circuits with one- and two-qubit gates on $16$ visible qubits, against the number $m$ of hidden qubits. The markers are means over five pairwise Markov networks on the complete graph, and the bars extend from the smallest to the largest value.}
    \label{fig:hidden-numerics}
\end{figure}
We now turn to dense circuits and to the hidden qubits of \cref{sec:hidden}. The targets are five random Markov networks on $16$ binary random variables with one factor for each pair, and factor entries drawn as in \cref{sec:numerics-mrf}. The circuits have $16$ visible and $m\in\{0,1,2,4\}$ hidden qubits, all relevant one- and two-qubit gates, that is, $136+16m$ gates. Gates on the hidden qubits alone do not change the output (\cref{prop:latent}) and are left out. We train the IQP circuit and the fractional IQP circuit, in which the orders of the visible and the hidden qubits are all trainable. Loss, start and optimizer are those of \cref{sec:numerics-mrf}, with $2000$ Adam steps; the couplings to the hidden qubits start at small random values.

\Cref{fig:hidden-numerics} shows the result as captured by the final TV distance. Without hidden qubits the fractional circuit ends below the IQP circuit on all five targets, with a mean total variation distance of $0.28$ against $0.33$, a smaller gain than with the sparse gate sets of \cref{sec:numerics-mrf}. Hidden qubits help both models, and they help the fractional circuit more: for $m=1,2,4$ the mean distance is $0.27$, $0.26$ and $0.25$ for the IQP circuit and $0.19$, $0.17$ and $0.16$ for the fractional circuit. This agrees with \cref{sec:hidden}, as a hidden qubit of an IQP circuit shifts the single-qubit angles by a uniformly random sign, whereas the order of a hidden qubit of the fractional circuit sets the weights of the mixture. The trained hidden orders are indeed intermediate, with biases spread between $0$ and $1$.

\subsection{Training with estimated losses}
\label{sec:numerics-sampled}
\begin{figure*}[t]
    \centering
    \includegraphics[width=\textwidth]{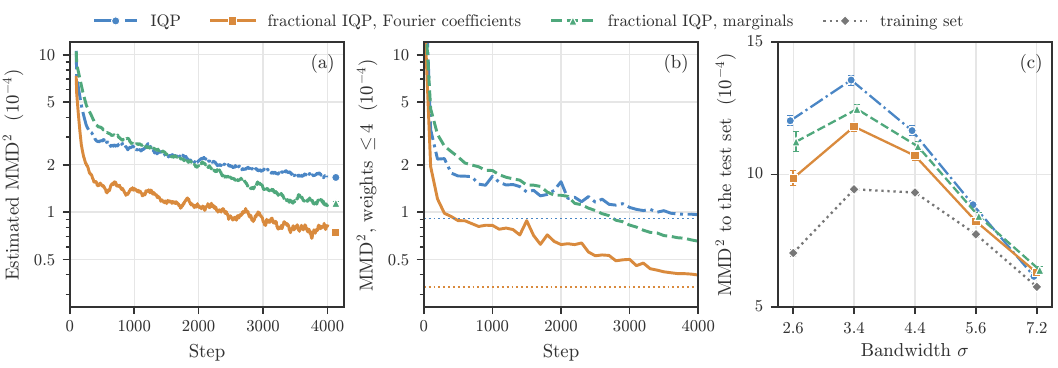}
    \caption{\textbf{Training with estimated losses on $256$ qubits.} (a) The loss estimated through Fourier coefficients for all models and training schemes (marginal training only collects these estimates), averaged over $100$ steps. The markers are independent estimates at the final parameters. (b) The exactly computed part of the MMD$^2$ to the training set from $Z$-strings of weight at most four during the training. The dotted lines mark the values reached by training on exact Fourier coefficients of this Hamming weight. (c) The MMD$^2$ to the test set against the bandwidth of the kernel, estimated through Fourier coefficients for all models, and that between the training set and the test set.}
    \label{fig:usps-numerics}
\end{figure*}

The experiments above use the exact loss. Taking a step towards more practical schemes, we now train with estimated losses only, at a size where the output distribution cannot be computed.
The dataset consists of $16\times16$ images of handwritten digits of the USPS dataset~\cite{hull1994database}, binarized to bitstrings of length $256$ and divided into $19999$ training and $1500$ test samples, similarly to Refs.~\cite{bako2026problem,kolarovszki2026gaussian}. The circuits have $n=256$ qubits and all one- and two-qubit gates and the loss is the mean of the MMD$^2$ to the training set over the bandwidths $\sigma\in\{3.97,5.63,7.98\}$, for which the $Z$-strings have weight four, two and one on average.

The IQP circuit is trained with the estimator of \cref{eq:vdn-iqp}, and the fractional circuit with the loss estimated in two ways. The first is through Fourier coefficients (\cref{thm:pathsum}), from strings of weight up to $16$ in every step and $1000$ samples of $\bm z$ shared by all strings.
In \cref{eq:pathsum} every sample uses one random shift $\bm t$ and has magnitude up to $K$. Instead, we draw only $\bm z$, with every bit from the populations of $F_{\alpha_k}\ket0$, and sum the contributions of all $2^{|\bm a|}$ shifts on the support for this $\bm z$. The mean is unchanged and the second moment of a sample is at most one, as for an IQP circuit, while a sample costs $2^{|\bm a|}$ phase differences instead of one. For strings of weight above six, we sum the shifts on six qubits of the support and sample the others as in \cref{eq:pathsum}.

The second is through marginals (\cref{thm:mlmc-gaussian-mmd}), from about $500$ sets $R$ of up to $24$ qubits in every step. The collision probability $\|p_R\|_2^2$ is restricted to the outcomes retained by a single prefix search and to the outcomes of the data that enter the cross term, without the multilevel estimator of \cref{sec:polynomial-mmd}.

We make a further practical observation, namely that the naive parametrization of the fractional IQP circuits enables no enhancement at this size. The reason is the population bias of the first fractional layer. After this layer $\expval{Z_l}=c_l$, so a gate $Z_kZ_l$ acts on qubit $k$ at first order like a single-qubit gate whose angle is scaled by $c_l$. Each qubit takes part in $n-1$ such gates, and their contributions add up. A small step in every two-qubit angle can therefore shift the effective single-qubit angles by an amount that grows with $n$. The quantum Fisher information matrix of the angles of $D$ quantifies this. It is four times the covariance matrix of the generators in the state $F_{\bm\alpha}\ket{0^n}$, and the generators $Z_k$ and $Z_kZ_l$ are correlated in this state. For equal biases the condition number of the matrix grows as $n^2$, and it is about $2\times10^4$ at $n=256$ and $c_k=0.5$. Therefore, we reparametrize the diagonal layer as
\begin{equation}
\label{eq:centered-layer}
    D=\exp\Big(i\sum_{k}\eta_kZ_k+i\sum_{k<l}J_{kl}(Z_k-c_k)(Z_l-c_l)\Big),
\end{equation}
which is the same gate set with the single-qubit angles $\eta_k-\sum_{l\neq k}c_lJ_{kl}$. The operators $Z_k-c_k$ have zero mean in the product state $F_{\bm\alpha}\ket{0^n}$, so the new generators are uncorrelated, and the quantum Fisher information matrix (see, e.g., Ref.~\cite{Liu_2019}) is then diagonal for every $n$, with the entries $4(1-c_k^2)$ and $4(1-c_k^2)(1-c_l^2)$. Of course, an IQP circuit has $c_k=0$ and hence already admits such properties.

All runs consist of $4000$ steps of the Adam optimizer, from single-qubit angles that reproduce the single-bit marginals of the data and small random two-qubit angles. The biases are initialized at $c_k=0.5$.

\Cref{fig:usps-numerics}(a) shows the estimated losses during the training. The fractional circuit ends below the IQP circuit with both estimators, and lowest with the estimator through Fourier coefficients. The estimates agree with the independent estimates at the final parameters. \Cref{fig:usps-numerics}(b) scores the same runs by the part of the MMD$^2$ that comes from $Z$-strings of weight at most four. It shows the same order of the three runs. With the estimator through Fourier coefficients both models end close to the values reached by training on exact Fourier coefficients (dotted lines), so little is lost to the estimation.
On the test set, both fractional circuits are closer to the data than the IQP circuit at the smaller bandwidths, again by a wider margin when trained through Fourier coefficients (\cref{fig:usps-numerics}(c)). This range includes bandwidths below those of the loss. At the larger bandwidths all models are close to the training set itself.

These are single runs on one dataset, so they show that the gain can survive the estimation of the loss at this size, not how often it does. The experiment is a first step, with one gate set, one set of initial orders and simplified versions of both estimators. It nevertheless shows that fractional IQP circuits can be trained at this size from estimated losses alone. Natural next steps are more seeds, datasets and sparser gate sets, the full marginal estimator of \cref{sec:polynomial-mmd}, and a better understanding of how to initialize the orders.

\section{Discussion}
\label{sec:discussion}

In this work, we introduced fractional IQP circuits, in which the Hadamard layers of an IQP circuit are replaced by fractional Fourier transforms. Their orders interpolate between a trivial circuit and an IQP circuit, and at intermediate orders the diagonal layer acts on partially coherent qubits with a population bias, not on a uniform superposition.

The freedom of choosing the fractional orders has two consequences. First, fractional IQP circuits produce strictly more distributions than IQP circuits with the same gates, at every locality. The separation persists with any number of hidden qubits for one- and two-qubit gates, and with the full gate set as long as the hidden qubits are fewer than about half the visible ones. Second, the worst-case hardness of the output probabilities of IQP circuits transfers to every nonzero order, and for circuits of $Z$ and $CZ$ gates, which are classically simulable at the IQP order, approximating output probabilities becomes $\#\mathsf P$-hard at every intermediate order. These circuits are then hard to sample with multiplicative error, unless the polynomial hierarchy collapses. Whether sampling is hard at constant total-variation error remains open, as it requires anticoncentration and an average-case conjecture for fractional orders.

The price is paid in classical estimation. The sample complexity of the extended Van den Nest estimator~\cite{vandennest2011simulating} grows with every partially coherent qubit in the support of the $Z$-string. Therefore, this estimator is efficient only for observables of logarithmic support.
Marginal probabilities, in contrast, are estimated at a cost that does not depend on the orders, and through them the MMD$^2$ with a Gaussian kernel is computable in polynomial time at all orders and bandwidths. Fractional IQP circuits can therefore be trained classically as generative models and deployed on a quantum device, like IQP circuits~\cite{kasture2023protocols,recio2025train}. In our experiments on up to $25$ qubits with the exact loss, they ended closer to the target than IQP circuits with the same gate set, with the largest gain for sparse, problem-informed ans\"atze, and they benefited more from hidden qubits. With estimated losses on $256$ qubits, they also ended closer to the data than the IQP circuit, in single runs on one dataset. A systematic study at this size and the analysis of the accuracy of the estimated gradients are left for future work.
How fractional orders affect the trainability of parametrized IQP circuits~\cite{shen2026characterizing,lerch2026iqp}, its tension with the hardness of sampling~\cite{herbst2025limits}, and the classical spoofing of the trained models~\cite{crognaletti2026train,kurkin2026towards,dunjko2026benchmarking} are also left for future work.

We chose the same orders for both fractional layers because this form contains the trivial circuit and the IQP circuit as its two ends, and because it is a conjugated circuit, to which the hardness results above apply. For generative modeling, a fractional layer on one side only, with Hadamard gates on the other, might be more practical, and worth separate treatment. That such circuits are also more expressive than IQP circuits is suggested by results in other settings: making the magic of the input state trainable significantly increases the expressivity of fermionic Born machines~\cite{bako2025fermionic}, and measuring in a rotated local basis instead of the computational one provably increases the expressive power of generative models~\cite{gao2022enhancing,coyle2020born,bako2026problem}. More broadly, we hope that fractional orders find further applications, and that this work motivates the search for other circuit families that can be trained classically and are still potentially hard to sample.

\section{Acknowledgments}
The authors gratefully acknowledge the support of the Hungarian National Research, Development and Innovation Office (NKFIH) through the KDP-2023 funding scheme and the Quantum Information National Laboratory of Hungary.
ZZ was partially supported by the Horizon Europe programme HORIZON-CL4-2022-QUANTUM-01-SGA via the project 101113946 OpenSuperQPlus100 and the QuantERA II project HQCC-101017733.
ZZ also acknowledges funding from the Research Council of Finland through the Finnish Quantum Flagship project 358878.
The authors also acknowledge the computational resources provided by the Wigner Scientific Computational Laboratory (WSCLAB).

\section{AI disclosure}
The authors acknowledge the use of generative AI tools (Claude Opus~5.5, Fable~5.2 and ChatGPT Astra~6.2).
They were used in building understanding, improving and extending the theoretical results, writing scientific code, iterating on early variants of the manuscript, and proofreading. All AI-assisted content was reviewed, verified, and revised by the authors, who take full responsibility for the content of this work.

\appendix
\crefalias{section}{appendix}\crefalias{subsection}{subappendix}%
\renewcommand{\theHequation}{\theequation}%

\section{Generalization to qudits}
\label{app:qudits}

\subsection{Qudit IQP circuits}
\label{app:qudit-iqp}
Quantum computation is not restricted to qubits: the same circuit model works with qudits, $d$-level systems, and IQP circuits generalize accordingly~\cite{banks2026qudit}. We work with $n$ qudits of dimension $d$, each with computational basis $\{\ket{x}\}_{x\in\mathbb{Z}_d}$, and first introduce the required single-qudit unitaries. The first is the qudit Hadamard gate $H_d$, the QFT over the cyclic group $\mathbb{Z}_d$,
\begin{equation}
    H_d \ket{x} = \frac{1}{\sqrt{d}}\sum_{y=0}^{d-1} \omega^{xy}\ket{y},
\end{equation}
where $\omega = e^{i2\pi/d}$ is a primitive $d$-th root of unity. The other two are the clock and shift operators, i.e.,
\begin{equation}
    Z\ket{x} = \omega^{x}\ket{x},\qquad X\ket{x}=\ket{x+1 \bmod d}.
\end{equation}
They satisfy $ZX=\omega XZ$ and generate the Weyl--Heisenberg group, the qudit analog of the Pauli group. Its diagonal elements are the qudit $Z$-strings, defined as
\begin{equation}
    Z_{\bm{j}} = Z^{j_1} \otimes Z^{j_2}\otimes \dots \otimes Z^{j_n},
\end{equation}
where $\bm{j} = (j_1, j_2, \dots, j_n) \in \mathbb{Z}_d^n$. For $d=2$, these are the Pauli $Z$-strings that generate the diagonal gates in the model. For $d>2$, however, these operators are unitary but not generally Hermitian, and hence, following Ref.~\cite{huang2026spectral}, we build Hermitian generators site by site with a fixed complex weight as
\begin{equation}
    \label{eq:qudit-iqp-generator}
    \mathcal{Q}_{\bm{j}} \coloneqq \bigotimes_{k=1}^{n}\left[\frac{1+i}{2} Z^{j_k} + \frac{1-i}{2} Z^{-j_k}\right],
\end{equation}
and these act on the computational basis states as
\begin{equation}
    \mathcal{Q}_{\bm{j}} \ket{\bm{x}} = \prod_{k=1}^{n}\sqrt{2}\cos\left(\frac{2\pi}{d} j_k x_k + \frac{\pi}{4}\right) \ket{\bm{x}}.
\end{equation}
Hence, a gate generated by $\mathcal{Q}_{\bm{j}}$ acts as
\begin{equation}
\begin{split}
    &\exp(i\theta_{\bm{j}} \mathcal{Q}_{\bm{j}})\ket{\bm{x}}
    \\&\quad= \exp\left(i \theta_{\bm{j}} \prod_{k=1}^{n}\sqrt{2}\cos\left(\frac{2\pi}{d} j_k x_k + \frac{\pi}{4} \right)\right) \ket{\bm{x}},
\end{split}
\end{equation}
where $\theta_{\bm{j}} \in \mathbb{R}$.

The weight $(1+i)/2$ in \cref{eq:qudit-iqp-generator} is fixed, up to complex conjugation, by two requirements. Its real part $1/2$ gives $\mathcal{Q}_{\bm{j}}=Z_{\bm{j}}$ at $d=2$, where $Z^{-1}=Z$, so that the qubit IQP generators are recovered. Its square $i/2$ is purely imaginary, so that $\tr(\mathcal{Q}_{\bm{j}}\mathcal{Q}_{\bm{j}'})=d^n\delta_{\bm{j}\bm{j}'}$ for every $d$. The $d^n$ operators $\mathcal{Q}_{\bm{j}}$ therefore form a basis of the diagonal Hermitian operators, and the gates realize every diagonal unitary, as for qubits.
These are all the ingredients of the qudit IQP circuit family.
\begin{definition}[Qudit IQP circuit]
    A parametrized $d$-level IQP circuit on $n$ qudits consists of the following steps:
    \begin{enumerate}
        \item initialize each qudit in the state $\ket{0}$;
        \item apply the Quantum Fourier Transform (QFT) over $\mathbb{Z}_d^n$, i.e., a Hadamard gate on each qudit;
        \item apply the diagonal layer $D(\bm\theta)=\exp\big(i\sum_{\bm j\in\mathcal G}\theta_{\bm j}\mathcal Q_{\bm j}\big)$;
        \item apply the inverse QFT;
        \item measure in the computational basis.
    \end{enumerate}
    \label{def:qudit-iqp}
\end{definition}
Since $Z_{\bm y}\ket{\bm x}=\omega^{\bm x\cdot\bm y}\ket{\bm x}$, the expectation values of the $Z$-strings in the output state $\ket{\psi}=H_d^{\dagger\otimes n}D(\bm\theta)H_d^{\otimes n}\ket{0^n}$ are the Fourier coefficients of its output distribution $p(\bm{x})=|\!\braket{\bm{x}}{\psi}\!|^2$ on $\mathbb{Z}_d^n$, and they determine it:
\begin{equation}
\label{eq:fourier-exp-qudit}
\begin{gathered}
    p(\bm{x}) = \frac{1}{d^n} \sum_{\bm{y} \in \mathbb{Z}_d^n} \hat{p}(\bm{y})\, \omega^{- \bm{x} \cdot \bm{y}},
    \\
    \hat{p}(\bm{y})=\sum_{\bm{x}}p(\bm{x})\,\omega^{\bm{x}\cdot\bm{y}}=\expval{Z_{\bm{y}}}.
\end{gathered}
\end{equation}

\subsection{Fractional discrete Fourier transforms}
\label{app:dfrft}

Fix $d\ge2$ and consider a single $d$-level system. The shift and clock operators $X$ and $Z$ play the roles of momentum and position, so that the Weyl--Heisenberg group they generate spans a discrete phase space $\mathbb{Z}_d\times\mathbb{Z}_d$. In this language the $d\times d$ Fourier matrix $F_{jk}=d^{-1/2}\omega^{jk}$, which is precisely the single-qudit Hadamard gate, is the quarter-turn of that phase space,
\begin{equation}
    F X F^{\dagger}=Z,\qquad F Z F^{\dagger}=X^{\dagger},
\end{equation}
whence $F^4=\mathbb I$, i.e., four quarter-turns bring every phase-space axis back to itself. The fractional transform extends this picture to arbitrary angles. We seek a one-parameter family $F_\alpha$ that rotates the phase space by the angle $\alpha$, reduces to $\mathbb I$ at $\alpha=0$ and to $F$ at $\alpha=\pi/2$, and composes as $F_\alpha F_\beta=F_{\alpha+\beta}$.

Following Refs.~\cite{dickinson1982,pei1997,candan2000}, such a family is built from a discrete analog of the harmonic oscillator, whose eigenvectors take the place of the Hermite--Gauss functions that diagonalize the continuous fractional transform~\cite{namias1980,ozaktas2001}. Let $S$ be the discrete harmonic-oscillator matrix
\begin{equation}
    S=X+X^{\dagger}+Z+Z^{\dagger},
\end{equation}
whose entries are
\begin{equation}
    S_{jk}=\delta_{j,k+1}+\delta_{j,k-1}+2\cos\!\Big(\frac{2\pi j}{d}\Big)\delta_{jk},
\end{equation}
with indices taken modulo $d$. It commutes with $F$ and with the index reversal $F^2\colon\ket j\mapsto\ket{-j}$, and its spectrum on the even and on the odd subspace is simple. The \emph{discrete Hermite--Gauss vectors} are the real normalized eigenvectors of $S$ of definite parity, labeled so that $v_{2m}$ is the even and $v_{2m+1}$ the odd one with the $m$-th largest eigenvalue in its sector, $m=0,1,\dots$. Their indices form the set
\begin{equation}
\mathcal I_d \;\coloneqq\;
\begin{cases}
\{0,1,\dots,d-1\}, & d \text{ odd},\\[2pt]
\{0,1,\dots,d-2,d\}, & d \text{ even},
\end{cases}
\end{equation}
and they satisfy $Fv_k=i^{k}v_k$.

\begin{definition}[Discrete fractional Fourier transform]
\label{def:dfrft}
For $\alpha\in\mathbb R$, the discrete fractional Fourier transform (DFrFT) of order $\alpha$ is the $d\times d$ unitary matrix
\begin{equation}
F_\alpha \;\coloneqq\; \sum_{k\in\mathcal I_d} e^{ik\alpha}\, v_k v_k^{T}.
\end{equation}
It satisfies
\begin{equation}
\begin{gathered}
F_0=\mathbb I,\quad F_{\pi/2}=F,\quad F_\pi = \text{index reversal},\\ F_\alpha^{\dagger}=F_{-\alpha},\quad F_{\alpha+2\pi}=F_\alpha,\quad F_\alpha F_\beta = F_{\alpha+\beta}.
\end{gathered}
\end{equation}
When the dimension is to be specified, we write $F_{d,\alpha}$.
\end{definition}
The rotation picture is exact only at the quarter-turns. The unitaries that normalize the Weyl--Heisenberg group form the qudit Clifford group, which is finite up to global phases.

\subsection{Fractional IQP circuits on qudits}
\label{sec:fr-qudits}

The fractional IQP construction extends to $d$-level systems by replacing $F_{2,\alpha_k}$ with
$F_{d,\alpha_k}$ and the Pauli strings $Z_{\bm j}$ with the diagonal Hermitian generators
$\mathcal Q_{\bm j}$ of \cref{eq:qudit-iqp-generator}. The resulting circuit has the same three-layer
structure.

\begin{definition}[Fractional qudit IQP circuit]
    Fix orders $\alpha_1,\dots,\alpha_n\in\mathbb R$ and let $F_{d,\alpha}$ denote the single-qudit
    fractional Fourier gate of \cref{def:dfrft}, so that $F_{d,\pi/2}=F$ is the ordinary qudit QFT.
    A parametrized fractional $d$-level IQP circuit on $n$ qudits consists of the following steps:
    \begin{enumerate}
        \item initialize each qudit in the state $\ket{0}$;
        \item apply $\bigotimes_{k=1}^{n} F_{d,\alpha_k}$, i.e., the fractional Fourier gate of order $\alpha_k$ on the $k$-th qudit;
        \item apply the diagonal layer $D(\bm\theta)=\exp\big(i\sum_{\bm j\in\mathcal G}\theta_{\bm j}\mathcal Q_{\bm j}\big)$;
        \item apply $\bigotimes_{k=1}^{n} F_{d,\alpha_k}^{\dagger} = \bigotimes_{k=1}^{n} F_{d,-\alpha_k}$;
        \item measure in the computational basis.
    \end{enumerate}
    \label{def:fr-iqp}
\end{definition}
Setting all orders to $\pi/2$ recovers the qudit IQP circuit of \cref{def:qudit-iqp}.

The coherence picture of \cref{sec:partial-coherence} carries over to qudits. The first layer prepares $\ket\varphi=\bigotimes_kF_{d,\alpha_k}\ket0$, the diagonal layer changes only the phases of its coherences, and the final layer followed by the measurement amounts to measuring in the basis $\{\bigotimes_kF_{d,\alpha_k}\ket{\bm x}\}_{\bm x\in\mathbb{Z}_d^n}$.
As for qubits, qudit $k$ is partially coherent if the populations of $F_{d,\alpha_k}\ket0$ are neither concentrated on one basis state nor uniform, that is, if its $l_1$-norm of coherence lies strictly between $0$ and $d-1$.
The quarter-turn orders $\alpha_k\in\quarterturns$ give the two extremes, since $F_{d,\alpha_k}\ket0$ is then either the incoherent state $\ket0$ or the maximally coherent state $H_d\ket0$.

\section{Hardness proofs for fractional IQP circuits}
\label{app:proofs-hardness}
\subsection{Computing probabilities}
\label{app:proofs-fr}
This appendix proves the results of \cref{sec:ising-poly}.
They all rest on one expansion of the output amplitudes, which we derive first and which also gives the biased-measure form of \cref{eq:fr-polynomial-gap}. The diagonal layer multiplies a basis string by a phase, $D(\bm\theta)\ket{\bm y}=e^{i\Phi(\bm y)}\ket{\bm y}$, with the phase function $\Phi$. Inserting the basis strings therefore gives
\begin{equation}
\label{eq:fr-phase-sum}
\braket{\bm x}{\psi}
=\sum_{\bm y\in\{0,1\}^n}e^{i\Phi(\bm y)}\bra{\bm x}F_{\bm\alpha}^\dagger\ket{\bm y}\!\bra{\bm y}F_{\bm\alpha}\ket{0^n}.
\end{equation}
Since $F_{\bm\alpha}=\bigotimes_kF_{\alpha_k}$, the weight of $\bm y$ is a product of the \emph{local weights} $\bra{x_k}F_{\alpha_k}^\dagger\ket{y_k}\!\bra{y_k}F_{\alpha_k}\ket0$, which are
\begin{equation}
\label{eq:fr-local-weights}
\begin{split}
&\bra{x}F_{\alpha_k}^\dagger\ket{y}\!\bra{y}F_{\alpha_k}\ket0\\
&\quad=\tfrac12\big[\braket{x}{0}+(-1)^y\bra{x}F_{\alpha_k}^\dagger ZF_{\alpha_k}\ket0\big]\\
&\quad=\begin{cases}
\tfrac12\big[1+(-1)^yc_k\big], & x=0,\\[2pt]
\tfrac12(-1)^yw_k, & x=1.
\end{cases}
\end{split}
\end{equation}

For an output bit $x_k=0$, the local weights are the populations ${(1\pm c_k)/2}$ of the qubit after the first layer. For $x_k=1$, they are $w_k$ times their IQP values $\pm 1/2$, that is, the probabilities of a uniform bit times $(-1)^{y_k}w_k$. The signs of these qubits multiply to $(-1)^{\bm x\cdot\bm y}$, so that \cref{eq:fr-phase-sum} becomes
\begin{equation}
\label{eq:fr-amplitude-average}
    \braket{\bm x}{\psi}=\Big[\prod_{k:\,x_k=1}w_k\Big]\,
\mathop{\mathbb E}_{\bm y\sim\mu_{\bm x}}\big[e^{i\Phi(\bm y)}(-1)^{\bm x\cdot\bm y}\big].
\end{equation}
The spin-model representation follows from this expansion.

\propIsing*
\begin{proof}
We write the sum in \cref{eq:fr-phase-sum} in terms of the spins $s_k=(-1)^{y_k}$, as in \cref{sec:iqp-qubit}. The phase becomes $\Phi(\bm y)=\sum_{\bm j\in\mathcal G}\theta_{\bm j}\prod_ks_k^{j_k}$, the coupling term of \cref{eq:partition}, so it remains to write every local weight of \cref{eq:fr-local-weights} as a constant times the exponential of a field multiplying $s_k$. Since $e^{hs}=\cosh h+s\sinh h$ and $e^{-i\pi s/2}=-is$ for $s=\pm1$, they are
\begin{equation}
\begin{aligned}
x_k=0:&\quad\tfrac12(1+s_kc_k)=\tfrac12|w_k|\,e^{h_k(0)s_k},\\
x_k=1:&\quad\tfrac12s_kw_k=\tfrac i2w_k\,e^{h_k(1)s_k},
\end{aligned}
\end{equation}
where the first line uses $\tanh h_k(0)=c_k$ and $\cosh h_k(0)=1/\sqrt{1-c_k^2}=1/|w_k|$. The field $h_k(0)$ is finite because $c_k<1$ for $\alpha_k\notin\pi\mathbb Z$. Inserting these weights in \cref{eq:fr-phase-sum} gives
\begin{equation}
\braket{\bm x}{\psi}=2^{-n}\Big[\prod_{k:\,x_k=0}|w_k|\prod_{k:\,x_k=1}iw_k\Big]
\mathcal Z_{\bm\alpha,\bm\theta}(\bm x).
\end{equation}
The squared modulus of the prefactor is $4^{-n}\prod_k|w_k|^2=4^{-n}\prod_k(1-\cos^4\alpha_k)$ for every $\bm x$, which gives \cref{eq:fr-spin-probability}.
\end{proof}

The amplitude expansion of \cref{eq:fr-amplitude-average} also relates the output probabilities at a common order to those at the IQP order.

\begin{proposition}[Order dependence of output probabilities]
\label{prop:order-complexity}
Let $p_{\alpha,\bm\theta}$ be the output distribution of an $n$-qubit fractional IQP circuit with
diagonal layer $D(\bm\theta)$ and common order $\alpha\in[0,\pi)$, so that $p_{\pi/2,\bm\theta}$ is the
output distribution of the IQP circuit with the same diagonal layer. Then
\begin{align}
d_{\mathrm{TV}}\big(p_{\alpha,\bm\theta},\delta_{0^n}\big)
&=1-p_{\alpha,\bm\theta}(0^n)\notag\\
\label{eq:small-order-tv}
&\le\min\{1,\,n(1-\cos^4\alpha)\},\\
\label{eq:all-ones-iqp}
p_{\alpha,\bm\theta}(1^n)&=(1-\cos^4\alpha)^n\,p_{\pi/2,\bm\theta}(1^n),
\end{align}
where $d_{\mathrm{TV}}(p,q)=\tfrac12\sum_{\bm x}|p(\bm x)-q(\bm x)|$
and $\delta_{0^n}$ is the point mass at $0^n$.
\end{proposition}

\begin{proof}
The distributions $p_{\alpha,\bm\theta}$ and $\delta_{0^n}$ differ by $1-p_{\alpha,\bm\theta}(0^n)$ at $0^n$ and by the same amount in total on the other strings, which gives the equality.
Since the diagonal layer does not change the populations ${(1\pm c_k)/2}$ that qubit $k$ has after the first layer, the probability that the corresponding output bit is $1$ can be upper bounded by the squared coherence
\begin{equation}
\label{eq:fr-bit-bound}
\Pr(x_k=1)\le|w_k|^2=1-\cos^4\alpha_k,
\end{equation}
which, assuming equal orders, gives the upper bound on the total variation distance.

For $\bm x=1^n$, every bit $y_k$ in \cref{eq:fr-amplitude-average} is uniform, whatever the order, so the expectation is the same as for the IQP circuit with the same diagonal layer. Only the prefactor depends on the order, and its squared modulus is $(1-\cos^4\alpha)^n$ at the common order $\alpha$ and one at $\alpha=\pi/2$, which gives \cref{eq:all-ones-iqp}.
\end{proof}

\subsection{Proof of hardness with Z and CZ gates}
\label{app:proof-qe-multiplicative}

Let us start by fixing a common order $\alpha\in[0,\pi)$ and writing $c=\cos^2\alpha$. With $Z$ and $CZ$ gates, the polynomial $f$ of the layer $D_f$ has degree at most two, whereas the proof below needs the sign $(-1)^{b_1b_2b_3}$ of a cubic monomial inside the expectation of \cref{eq:fr-polynomial-gap}. We obtain this sign by coupling the bits $b_1,b_2,b_3$ to $11$ auxiliary qubits through a quadratic polynomial $q$ and taking the average over the auxiliary bits. An auxiliary qubit with output $1$ contributes a uniform bit $t$ and the sign $(-1)^t$ to the expectation, and one with output $0$ contributes a biased bit $a$ with $\mathbb E[(-1)^a]=c$. One qubit of the first kind and ten of the second suffice:

\begin{lemma}[Cubic sign from a quadratic phase]
\label{lem:quadratic-cubic-sign}
Let $b_1,b_2,b_3$ be fixed bits, and let $\beta_c$ be the distribution of a bit that equals one with probability $(1-c)/2$. There is a Boolean polynomial $q$ of degree at most two in $b_1,b_2,b_3$, a bit $t$ and ten bits $\bm a=(a_1,\ldots,a_{10})$ such that
\begin{equation}
    \mathop{\mathbb E}_{\substack{t\sim\mathrm{Unif}(\{0,1\})\\\bm a\sim\beta_c^{\otimes10}}}
    \big[(-1)^{t+q(b_1,b_2,b_3,t,\bm a)}\big]
    = B_c\,(-1)^{b_1b_2b_3},
\end{equation}
where $B_c=(c^3-c^7)/2$.
\end{lemma}
\begin{proof}
Take the ten affine forms
\begin{equation*}
\begin{aligned}
(L_1,\ldots,L_{10})={}&(b_1,b_2,b_3,b_1\oplus b_2\oplus b_3,1\oplus b_1\oplus b_2,\\
 &1\oplus b_1\oplus b_3,1\oplus b_2\oplus b_3,0,0,0).
\end{aligned}
\end{equation*}
Their integer sum $|\bm L|=\sum_iL_i$ equals $3+4b_1b_2b_3$, as follows by expanding each parity using $u\oplus v=u+v-2uv$. Set $q=\sum_{i=1}^{10}a_i(t\oplus L_i)$ over $\mathbb F_2$. Since $\mathbb E[(-1)^{a_i}]=c$, independence gives $\mathbb E_{\bm a\sim\beta_c^{\otimes10}}[(-1)^q]=c^{|\bm L|}$ at $t=0$ and $c^{10-|\bm L|}$ at $t=1$. Including the sign $(-1)^t$ and averaging over $t$ gives $(c^{|\bm L|}-c^{10-|\bm L|})/2$. The exponents are $3,7$ if $b_1b_2b_3=0$ and $7,3$ if $b_1b_2b_3=1$.
\end{proof}

\thmQeApprox*
\begin{proof}
At $\alpha=0$ the output is $0^n$, and at $\alpha=\pi/2$ the circuit is Clifford, so its output probabilities and samples can be obtained exactly in polynomial time~\cite{aaronson2004improved}. At every other order in $[0,\pi)$, we have $0<c<1$ and $B_c>0$.

Let $g$ be a Boolean polynomial of degree at most three on $n$ bits $\bm y$, with $m$ cubic monomials and lower-degree part $g_{\leq2}$. For each cubic monomial, introduce a fresh block of eleven qubits and apply the polynomial $q$ from \cref{lem:quadratic-cubic-sign} to its three input bits and that block. Denote the resulting polynomial for block $r$ by $q_r$. Use the diagonal layer $D_f$ with
\begin{equation*}
    f=g_{\leq2}+\sum_{k=1}^n y_k+\sum_{r=1}^m q_r
    \quad\text{over }\mathbb F_2.
\end{equation*}
Every term in $f$ is at most quadratic, so this layer uses only $Z$ and $CZ$ gates up to a global phase. Now, select output $1$ on the $n$ original qubits and on the $m$ qubits for the bits $t$, and output $0$ on the $10m$ qubits for the bits $a_i$. In \cref{eq:fr-polynomial-gap}, the linear term $\sum_k y_k$ cancels the output sign on the original bits. Conditional on $\bm y$, the blocks are independent, and each supplies $B_c$ times its cubic sign. Averaging over the uniform $\bm y$ and including the prefactor for the $n+m$ selected ones gives the output probability
\begin{equation}
\label{eq:quadratic-gap-reduction}
    P_g=(1-c^2)^{n+m} B_c^{2m}\,\operatorname{ngap}(g)^2,
\end{equation}
where $\operatorname{ngap}(g)\coloneqq 2^{-n}\operatorname{gap}(g)=2^{-n}\sum_{\bm y}(-1)^{g(\bm y)}$ is the normalized gap of $g$~\cite{bremner2016average}, with the gap function of \cref{sec:ising-poly}.

For a reference circuit, keep the same qubits, selected output and linear term $\sum_k y_k$, omit $g_{\leq2}$, and set the three input arguments of every $q_r$ to zero in its definition. Each block then supplies $B_c$, so the reference probability $P_{\rm ref}=(1-c^2)^{n+m}B_c^{2m}$ is positive. The ratio $P_g/P_{\rm ref}$ gives $\operatorname{ngap}(g)^2$ without evaluating an order-dependent constant.

Suppose an oracle approximates output probabilities with relative error $\eta<1$. On $\ell$ disjoint copies of each circuit, with the selected output repeated $\ell$ times, the exact probabilities are $P_g^\ell$ and $P_{\rm ref}^\ell$, and the oracle returns estimates of these. If $P_g=0$, the numerator estimate is zero. Otherwise, taking the $2\ell$-th root of the ratio of the estimates gives $|\operatorname{ngap}(g)|$ within a multiplicative factor
\begin{equation*}
    \left(\frac{1+\eta}{1-\eta}\right)^{1/(2\ell)}.
\end{equation*}
For fixed $\eta$, choose a constant $\ell$ making this factor at most $5/4$. The root can be rounded in polynomial time while keeping relative error below $1/2$, since a nonzero $|\operatorname{ngap}(g)|$ is at least $2^{-n}$. Approximating the absolute normalized gap of a cubic Boolean polynomial to this accuracy is $\#\mathsf P$-hard under polynomial-time Turing reductions~\cite{bremner2016average}. Both queried circuits have $\ell(n+11m)$ qubits and polynomial size, which proves the claim.
\end{proof}

\corQeMultiplicative*
\begin{proof}
At $\alpha\in\{0,\pi/2\}$, the family can be sampled exactly, by the proof of \cref{thm:qe-approx}.
Now let $\alpha\notin\{0,\pi/2\}$, and suppose that an efficient classical sampler reproduces every
output probability of the family within the factor $1+\varepsilon$. For every output string,
Stockmeyer's approximate counting~\cite{stockmeyer1985approximation} estimates its probability under
the sampler within the factor $2$, by a randomized polynomial-time algorithm with an $\mathsf{NP}$
oracle, and hence the output probability of the circuit within the factor
$\Lambda=2(1+\varepsilon)$. Dividing this estimate by $\Lambda$ approximates the output probability
within relative error $1-\Lambda^{-2}<1$. By \cref{thm:qe-approx},
$\mathsf P^{\#\mathsf P}\subseteq\mathsf{BPP}^{\mathsf{NP}}\subseteq\Sigma_3^{\mathsf P}$, and since
$\mathsf{PH}\subseteq\mathsf P^{\#\mathsf P}$ by Toda's theorem~\cite{toda1991pp}, the polynomial hierarchy collapses
to its third level.
\end{proof}

\section{Proofs for expressivity separations}
\label{app:proofs-expressivity}
This appendix proves the results of \cref{sec:expressivity}. The theorems and the proposition of the main text are restated before their proofs. The structure deviates from that of the main text: \cref{prop:latent} is proved before the theorems on hidden qubits, which rest on it.

\subsection{Hierarchy for every locality}
\label{app:proofs-hierarchy}
\Cref{thm:hierarchy} concerns circuits without hidden qubits and every locality $2\le k\le n$. The gate sets are nested, $\mathcal G_k\subseteq\mathcal G_{k'}$ for $k\le k'$, and a gate that is not needed may be given the angle zero, so each of the three classes $\mathcal C\in\{\mathrm{IQP},\mathrm{frIQP},\mathrm{frIQP*}\}$ grows with $k$,
\begin{equation}
\label{eq:class-monotone}
\mathcal D_{n,2}^{\mathcal C}\subseteq\mathcal D_{n,k}^{\mathcal C}\subseteq\mathcal D_{n,n}^{\mathcal C}=\mathcal D_n^{\mathcal C},\qquad2\le k\le n.
\end{equation}
A distribution that is produced with one- and two-qubit gates therefore lies in the class for every $k\ge2$, and a distribution that is excluded for the full gate set is excluded for every $k$. The exclusions for the full gate set rest on several tools that we prove first, before moving on to the main results.

We use the notation of \cref{sec:partial-coherence}, with the population bias $c_k=\cos^2\alpha_k$ and the off-diagonal weight $w_k$ of qubit $k$, and write $\Phi$ for the phase function of the diagonal layer, $D(\bm\theta)\ket{\bm z}=e^{i\Phi(\bm z)}\ket{\bm z}$, as in \cref{sec:iqp-qubit}. The first fractional layer prepares the product state $\ket\varphi\coloneqq F_{\bm\alpha}\ket{0^n}$, in which qubit $k$ has the populations $(1\pm c_k)/2$, so that $\bra\varphi Z_{\bm t}\ket\varphi=\prod_{k\in\bm t}c_k$ for every $\bm t\in\{0,1\}^n$, where $k\in\bm t$ means $t_k=1$. The state after the diagonal layer is $\ket g\coloneqq D(\bm\theta)\ket\varphi$, and the output state is $\ket\psi=F_{\bm\alpha}^\dagger\ket g$. Moving the last layer onto $Z$ gives the operator
\begin{equation}
\label{eq:criterion-N}
N_{\alpha_k}\coloneqq F_{\alpha_k}^\dagger ZF_{\alpha_k}=c_kZ+\bar w_k\ket0\!\bra1+w_k\ket1\!\bra0,
\end{equation}
which is \cref{eq:bias-coherence} at the order $-\alpha_k$, with $\lvert w_k\rvert^2=1-c_k^2$.

Our result concerning the expressive power hierarchy of the distribution classes in \cref{def:iqp_classes} relies on a  membership criterion for a fixed choice of orders, which replaces the search over the parameters $\bm\theta$ by a condition on the output amplitudes alone.
We first formalize this observation and its consequences, generalizing Lemma~11 of Ref.~\cite{kurkin2025universality}.

\begin{lemma}[Membership criterion]
\label{lemma:criterion}
Fix orders $\bm\alpha\in[0,\pi)^n$ and take the full gate set. A distribution $p$ on $\{0,1\}^n$ is produced with orders $\bm\alpha$ if and only if there is a state $\ket\eta$ with $\lvert\langle\bm x|\eta\rangle\rvert^2=p(\bm x)$ and
\begin{equation}
\label{eq:criterion}
\bra{\eta}\bigotimes_{k\in\bm t}N_{\alpha_k}\ket{\eta}=\prod_{k\in\bm t}c_k
\end{equation}
for all $\bm t\neq\bm 0$, with $N_{\alpha_k}$ of \cref{eq:criterion-N}.
\end{lemma}

\begin{proof}
The diagonal layer multiplies the amplitudes of $\ket\varphi$ by the phases $e^{i\Phi(\bm z)}$, where $\Phi(\bm z)=\sum_{\bm j\in\mathcal G}\theta_{\bm j}(-1)^{\bm j\cdot\bm z}$. The characters $(-1)^{\bm j\cdot\bm z}$ form a basis of the real functions on $\{0,1\}^n$, so $\Phi$ is an arbitrary real function. As $\bm\theta$ varies, $\ket g$ therefore runs over all vectors with $\lvert\langle\bm z|g\rangle\rvert=\lvert\langle\bm z|\varphi\rangle\rvert$ for every $\bm z$. For a regular IQP circuit all these moduli equal $2^{-n/2}$ and only the phases are free, whereas the fractional layer supplies nonuniform moduli on which the phases then act.

The output state $\ket\psi=F_{\bm\alpha}^\dagger\ket g$ therefore runs over exactly the states $\ket\eta$ for which $F_{\bm\alpha}\ket\eta$ has the populations of $\ket\varphi$, and $p$ is produced if and only if one of these states has $\lvert\langle\bm x|\eta\rangle\rvert^2=p(\bm x)$. It remains to write the condition on the populations as \cref{eq:criterion}. The populations of a state are determined by their Fourier coefficients, which are the expectation values of the strings $Z_{\bm t}$ in that state. In $F_{\bm\alpha}\ket\eta$ the expectation value of $Z_{\bm t}$ is $\bra\eta F_{\bm\alpha}^\dagger Z_{\bm t}F_{\bm\alpha}\ket\eta=\bra\eta\bigotimes_{k\in\bm t}N_{\alpha_k}\ket\eta$ by \cref{eq:criterion-N}, and in $\ket\varphi$ it is $\prod_{k\in\bm t}c_k$. The two agree at $\bm t=\bm 0$ by normalization, so the populations coincide exactly when they agree for all $\bm t\neq\bm 0$.
\end{proof}

\begin{corollary}[Sparse IQP distributions]
\label{cor:iqp}
Let $p$ be a distribution on $\{0,1\}^n$ in whose support distinct pairs $\{\bm x,\bm x'\}$ of strings have distinct sums $\bm x\oplus\bm x'$. Then $p\in\DIQP_n$ if and only if its support has at most two elements. In particular, every distribution with at most two nonzero entries lies in $\DIQP_n$, and no distribution with exactly three nonzero entries does.
\end{corollary}

\begin{proof}
By \cref{def:iqp_classes}, $\DIQP_n$ is the case $\alpha_k=\pi/2$ of \cref{lemma:criterion}, where $c_k=0$ and $N_{\pi/2}=X$. Hence $p\in\DIQP_n$ if and only if there is a state $\ket\eta$ with amplitudes $\eta_{\bm y}=\langle\bm y|\eta\rangle$, $\lvert\eta_{\bm y}\rvert^2=p(\bm y)$, such that
\begin{equation}
\label{eq:iqp-crit}
\bra\eta X_{\bm t}\ket\eta=\sum_{\bm y}\bar\eta_{\bm y}\eta_{\bm y\oplus\bm t}=0
\end{equation}
for all $\bm t\neq\bm 0$, where $X_{\bm t}=\bigotimes_{k\in\bm t}X_k$.

Let now distinct pairs of support strings have distinct sums. The term of $\bm y$ in \cref{eq:iqp-crit} is nonzero only if $\bm y$ and $\bm y\oplus\bm t$ both lie in the support of $p$, so the condition holds trivially unless $\bm t$ is the sum of two support strings. For $\bm t=\bm x\oplus\bm x'$ this pair is unique by assumption, the only terms are those of $\bm y=\bm x$ and $\bm y=\bm x'$, and the condition reads $2\re(\bar\eta_{\bm x}\eta_{\bm x'})=0$. Hence $p\in\DIQP_n$ if and only if the phases of the amplitudes can be chosen such that $\bar\eta_{\bm x}\eta_{\bm x'}$ is purely imaginary for every pair of support strings. A single support string imposes no condition, and for two the choice $\eta_{\bm x}=\sqrt{p(\bm x)}$, $\eta_{\bm x'}=i\sqrt{p(\bm x')}$ meets it. For three support strings $\bm x,\bm x',\bm x''$ it cannot be met: the product $(\bar\eta_{\bm x}\eta_{\bm x'})(\bar\eta_{\bm x'}\eta_{\bm x''})(\bar\eta_{\bm x''}\eta_{\bm x})=p(\bm x)\,p(\bm x')\,p(\bm x'')$ is positive, whereas a product of three purely imaginary numbers is purely imaginary. The support therefore has at most two elements.

Finally, the assumption on pairs holds for every support of at most three strings: there is at most one pair if the support has one or two elements, and the pairwise sums of three distinct strings are distinct, since $\bm x\oplus\bm x'=\bm x\oplus\bm x''$ would give $\bm x'=\bm x''$. This gives the last claim.
\end{proof}

The second consequence of \cref{lemma:criterion} concerns a single qubit. For a distribution $p$ on bitstrings, we write $P^{(k)}_\zeta\coloneqq\Pr_{\bm x\sim p}(x_k=\zeta)$ for the probability that bit $k$ takes the value $\zeta\in\{0,1\}$, and $\bm e_k$ for the string whose only nonzero bit is bit $k$, so that $\bm x$ and $\bm x\oplus\bm e_k$ differ in bit $k$ alone.

\begin{corollary}[Necessity of the IQP order]
\label{cor:forcing}
Consider a fractional IQP circuit with orders $\bm\alpha\in[0,\pi)^n$ and an arbitrary gate set. Let $p$ be its output distribution, or the marginal of its output distribution on a subset of the qubits, and let $k$ be one of the qubits on which $p$ is defined. Suppose that
\begin{enumerate}
\item bit $k$ takes the value $1$ with nonzero probability, $P^{(k)}_1>0$, and
\item no two strings in the support of $p$ differ in bit $k$ alone, that is, $p(\bm x)\,p(\bm x\oplus\bm e_k)=0$ for every string $\bm x$.
\end{enumerate}
Then qubit $k$ has the IQP order, $\alpha_k=\pi/2$.
\end{corollary}
\begin{proof}
A marginal satisfies the two assumptions only if the output distribution itself does, since two strings that differ in bit $k$ alone still do so after the other bits are restricted, and a smaller gate set is the full gate set with the remaining angles set to zero. We may therefore take $p$ to be the output distribution for the full gate set. Let $\ket\eta$ be the state of \cref{lemma:criterion}, and take $\bm t=\bm e_k$ in \cref{eq:criterion}, which gives $\bra\eta N_{\alpha_k}\ket\eta=c_k$. The off-diagonal part of $N_{\alpha_k}$ in \cref{eq:criterion-N} couples only strings that differ in bit $k$ alone, so by the second assumption it does not contribute, and the left-hand side is $c_k\bra\eta Z_k\ket\eta=c_k\big(1-2P^{(k)}_1\big)$. Hence $c_kP^{(k)}_1=0$, and the first assumption gives $c_k=0$, that is, $\alpha_k=\pi/2$.
\end{proof}
Equivalently, a qubit whose order is not the IQP order can give the outcome $1$ only if the support of the distribution contains two strings that differ in the bit of this qubit alone.

Some of the witnesses we use in the main results have only $3$ nonzero entries. For ease of reference, we prove the following lemma on a special family of three-point distributions of two-qubit circuits.

\begin{lemma}[Three-point distributions]
\label{lemma:three-point}
For $\alpha\in[0,\pi/2]$ and $\vartheta\in\mathbb R$, the two-qubit fractional IQP circuit of order $\alpha$ with $(\theta_1,\theta_2,\theta_{12})=(\tfrac\pi2,0,\vartheta)$ has the output distribution
\begin{equation}
\label{eq:three-point}
\big(c^2,\;(1-c^2)\sin^2\vartheta,\;(1-c^2)\cos^2\vartheta,\;0\big),
\end{equation}
where $c=\cos^2\alpha$ and the entries are $p(00)$, $p(01)$, $p(10)$ and $p(11)$. Every distribution on $\{0,1\}^2$ with $p(11)=0$ is of this form.
\end{lemma}

\begin{proof}
The diagonal layer has the phases $e^{i\Phi}\propto(1,v,-v,-1)$ on the strings $00,01,10,11$, with $v=e^{-2i\vartheta}$, and a bit $y_k$ of \cref{eq:fr-polynomial-gap} that belongs to an output bit $x_k=0$ equals one with the probability $s=\tfrac12\sin^2\alpha=\tfrac12(1-c)$. For $\bm x=00$ the expectation in \cref{eq:fr-polynomial-gap} is $(1-s)^2-s^2=c$, the two terms with $v$ cancelling. For $\bm x=11$ both bits are uniform and it is $\tfrac14(1-v+v-1)=0$. For $\bm x=01$ and $\bm x=10$ one bit is uniform, the expectation is $\tfrac12(1-v)$ and $\tfrac12(1+v)$, respectively, and the prefactor is $1-c^2$. With $\lvert1\mp v\rvert^2=2\mp2\cos2\vartheta$ this gives \cref{eq:three-point}. Given $p$ with $p(11)=0$, choose $\cos^4\alpha=p(00)$ and, if $p(00)<1$, $\sin^2\vartheta=p(01)/(1-p(00))$.
\end{proof}

With these tools, we can now formalize the main result of this section, which is the strict hierarchy of the distribution classes in \cref{def:iqp_classes}.

\thmHierarchy*

\begin{proof}
First, proving the inclusions is trivial. Taking $\alpha=\pi/2$ in \cref{eq:friqp-class} gives $\DIQP_{n,k}\subseteq\DfrIQP_{n,k}$, since $F_{\pi/2}=H$ by \cref{def:qubit-frft}, and taking $\bm\alpha=(\alpha,\dots,\alpha)$ in \cref{eq:friqp-extended-class} gives $\DfrIQP_{n,k}\subseteq\DfrIQPstar_{n,k}$.

The strictness of the inclusions can be proven using simple witnesses and \cref{cor:iqp,cor:forcing}. By \cref{eq:class-monotone}, it suffices to produce each witness with one- and two-qubit gates, and to exclude it from the smaller class for the full gate set.

For the first strict inclusion, we use the $2$-qubit example from Ref.~\cite{kurkin2025universality} to show that $\DIQP_{n,k}\subsetneq\DfrIQP_{n,k}$ for every $n\ge2$. Let $p^{\star}=(\tfrac13,\tfrac13,\tfrac13,0)$ on $\{0,1\}^2$ and let $p^{\star}_n$ be its padding by zeros, $p^{\star}_n(\bm x,0^{n-2})=p^{\star}(\bm x)$.
It has three nonzero entries, so $p^{\star}_n\notin\DIQP_n$ by \cref{cor:iqp}; see also Lemma~11 of Ref.~\cite{kurkin2025universality}. It is nevertheless produced with one- and two-qubit gates: by \cref{lemma:three-point}, the two-qubit circuit of order $\alpha=\arccos(3^{-1/4})$, for which $c^2=\cos^4\alpha=\tfrac13$, with $(\theta_1,\theta_2,\theta_{12})=(\tfrac\pi2,0,\tfrac\pi4)$ has the output distribution $p^{\star}$. In \cref{eq:three-point} the entry $p(11)$ vanishes at \emph{every} order, by interference alone, and the fractional order is used only to make $p(00)=\cos^4\alpha$ nonzero.
For $n>2$ pad the circuit with $n-2$ idle qubits: no diagonal gate acts on them and their two fractional layers cancel, so they stay in $\ket0$ and the output is $p^{\star}_n$. Hence $p^{\star}_n\in\DfrIQP_{n,2}\subseteq\DfrIQP_{n,k}$, while $p^{\star}_n\notin\DIQP_{n,k}$, the latter class being contained in $\DIQP_n$.

Next, we show by a similar example that $\DfrIQP_{n,k}\subsetneq\DfrIQPstar_{n,k}$ for $n\ge3$.
Let $p^{\dagger}_n$ be the uniform distribution on $\{100,101,110\}\times\{0^{n-3}\}$.
Its support lies inside $x_1=1$, so no two of its strings differ in bit $1$ alone, and $P^{(1)}_1=1$; hence \cref{cor:forcing} forces $\alpha_1=\pi/2$. In $\DfrIQP_n$ all orders coincide, hence all equal $\pi/2$, so $p^{\dagger}_n$ would be an IQP output, which its three nonzero entries exclude. Hence $p^{\dagger}_n\notin\DfrIQP_{n,k}$.
The extended class does reach it, with gates on at most two qubits: take $\alpha_1=\pi/2$, $\alpha_2=\alpha_3=\arccos(3^{-1/4})$ and $\alpha_4=\dots=\alpha_n=0$, and let $\bm\theta$ vanish except for $\theta_{100}=\theta_{010}=\tfrac\pi2$ and $\theta_{011}=\tfrac\pi4$, the subscripts naming
strings supported on the first three qubits.
The circuit then factorizes across the cut $\{1\}\mid\{2,3\}\mid\{4,\dots,n\}$: on the first qubit it is $H\exp(i\tfrac\pi2Z)H\ket0=iX\ket0=i\ket1$, which gives the outcome $1$ with certainty; on the second and third it is the two-qubit circuit above, whose output is $p^{\star}$; and the remaining qubits carry $F_{0}=\mathbb I$ and no gate, so they stay in $\ket0$. Hence $p^{\dagger}_n\in\DfrIQPstar_{n,2}\subseteq\DfrIQPstar_{n,k}$.

Finally, we show that $\DfrIQPstar_n\subsetneq\Delta_n$ for $n\ge3$, which gives the last inclusion for every $k$ by \cref{eq:class-monotone}. Let $p^{\ddagger}_n$ be
the uniform distribution on $\{1^n\oplus\bm e_1,1^n\oplus\bm e_2,1^n\oplus\bm e_3\}$, which at $n=3$
is the uniform distribution on the three weight-two strings. Its points are pairwise at Hamming
distance two, so no two support strings differ in a single coordinate, and every coordinate is $1$ in at least two
of them, so every output bit is $1$ with probability at least $\tfrac23$. By \cref{cor:forcing} every order is pinned to $\pi/2$, even
in the extended class, so $p^{\ddagger}_n$ would again be an IQP output with three nonzero entries,
which is impossible. Hence $p^{\ddagger}_n\notin\DfrIQPstar_n$.

At $n=2$ the example $p^{\star}$ gives $\DIQP_2\subsetneq\DfrIQP_2$, and in \cref{lemma:univ2} of the next subsection we show that $\DfrIQP_2=\Delta_2$, so that $\DfrIQPstar_2=\Delta_2$ by the inclusions.
\end{proof}

\subsection{Universality on two qubits}
\label{app:proofs-univ2}

The collapse of the chain at $n=2$ in \cref{thm:hierarchy} is a further application of \cref{lemma:criterion}: fractional IQP circuits with a shared order parameter $\alpha$ are universal on $2$ qubits, in contrast to ordinary IQP circuits, which are not universal on $2$ qubits~\cite{kurkin2025universality}.

\begin{lemma}[Two-qubit universality]
\label{lemma:univ2}
$\DfrIQP_{2} = \Delta_2$.
\end{lemma}

\begin{proof}
Take $n=2$ and $\alpha_1=\alpha_2=\alpha$ in \cref{lemma:criterion}, so that $c_k=c$ and $w_k=w$ on both qubits. A distribution $p\in\Delta_2$ is then produced at order $\alpha$ if and only if there is a state $\ket\eta$ with $\lvert\eta_{\bm x}\rvert^2=p(\bm x)$ and
\begin{equation}
\label{eq:crit2}
\begin{gathered}
\bra\eta N_\alpha\otimes\mathbb I\ket\eta=\bra\eta\mathbb I\otimes N_\alpha\ket\eta=c,\\
\bra\eta N_\alpha\otimes N_\alpha\ket\eta=c^2.
\end{gathered}
\end{equation}

If $p$ has at most two nonzero entries, it lies in $\DIQP_2$ by \cref{cor:iqp}, and so is produced at the order $\pi/2$.

Let $p$ therefore have at least three nonzero entries, write $r_{\bm x}\coloneqq\sqrt{p(\bm x)}$ and $\ket r\coloneqq\sum_{\bm x}r_{\bm x}\ket{\bm x}$, and let $c<1$. Then $\lvert w\rvert=\sqrt{1-c^2}>0$, so $w=\lvert w\rvert\,e^{i\gamma}$ for some $\gamma\in\mathbb R$, and with $R_\beta\coloneqq\operatorname{diag}(1,e^{i\beta})$ the off-diagonal entries of $R_{\gamma+\beta}^{\dagger}N_\alpha R_{\gamma+\beta}$ are $\bar we^{i(\gamma+\beta)}=\lvert w\rvert e^{i\beta}$ and its complex conjugate, that is,
\[
R_{\gamma+\beta}^{\dagger}\,N_\alpha\,R_{\gamma+\beta}=cZ+\lvert w\rvert\,(\cos\beta\,X-\sin\beta\,Y).
\]
We look for a solution of \cref{eq:crit2} that is a nonnegative real vector up to local phases,
\begin{equation}
\label{eq:ansatz2}
\begin{gathered}
\ket\eta=\big(R_{\gamma+\beta_1}\otimes R_{\gamma+\beta_2}\big)\ket r,\qquad\text{that is}\\
\eta_{x_1x_2}=r_{x_1x_2}\,e^{i[x_1(\gamma+\beta_1)+x_2(\gamma+\beta_2)]}.
\end{gathered}
\end{equation}
Then $\bra\eta N_\alpha\otimes\mathbb I\ket\eta=\bra r\big(cZ_1+\lvert w\rvert\cos\beta_1X_1-\lvert w\rvert\sin\beta_1Y_1\big)\ket r$, and similarly for the other two conditions. Since $r$ is real, every Pauli string containing exactly one factor $Y$ has vanishing expectation value in $\ket r$, its matrix being purely imaginary and Hermitian, hence antisymmetric. The remaining ones are the Fourier coefficients $\bra rZ_{\bm t}\ket r=\hat p(\bm t)=\sum_{\bm x}(-1)^{\bm t\cdot\bm x}p(\bm x)$ of $p$, with $\hat p(10)=1-2P^{(1)}_1$ and $\hat p(01)=1-2P^{(2)}_1$ in the notation of \cref{cor:forcing}, together with $\bra rX_1\ket r=2(r_{00}r_{10}+r_{01}r_{11})$, $\bra rZ_1X_2\ket r=2(r_{00}r_{01}-r_{10}r_{11})$, $\bra rX_1X_2\ket r=2(r_{00}r_{11}+r_{01}r_{10})$, $\bra rY_1Y_2\ket r=2(r_{01}r_{10}-r_{00}r_{11})$ and their images under the exchange of the two qubits. The three conditions of \cref{eq:crit2} therefore read
\begin{gather*}
\lvert w\rvert\cos\beta_1\,(r_{00}r_{10}+r_{01}r_{11})=c\,P^{(1)}_1,\\
\lvert w\rvert\cos\beta_2\,(r_{00}r_{01}+r_{10}r_{11})=c\,P^{(2)}_1,\\
\begin{aligned}
c^2\big(1-\hat p(11)\big)&=2c\lvert w\rvert\big[\cos\beta_2\,(r_{00}r_{01}-r_{10}r_{11})\\
&\qquad+\cos\beta_1\,(r_{00}r_{10}-r_{01}r_{11})\big]\\
&\quad+2\lvert w\rvert^2\big[\cos\beta_1\cos\beta_2\,(r_{00}r_{11}+r_{01}r_{10})\\
&\qquad+\sin\beta_1\sin\beta_2\,(r_{01}r_{10}-r_{00}r_{11})\big].
\end{aligned}
\end{gather*}
The two sums in the first two lines are positive, because each vanishes only if two entries of $p$ do, and $P^{(1)}_1,P^{(2)}_1>0$ for the same reason. The first two equations are therefore solved by $\cos\beta_k=c\lambda_k/\lvert w\rvert$, $k=1,2$, with
\[
\begin{gathered}
\lambda_1\coloneqq\frac{P^{(1)}_1}{r_{00}r_{10}+r_{01}r_{11}}>0,\\
\lambda_2\coloneqq\frac{P^{(2)}_1}{r_{00}r_{01}+r_{10}r_{11}}>0,
\end{gathered}
\]
provided $c\lambda_k\le\lvert w\rvert$ for both $k$, which, as $\lvert w\rvert^2=1-c^2$, holds exactly for $c\in[0,c_{\max}]$ with $c_{\max}\coloneqq\big(1+\max(\lambda_1,\lambda_2)^2\big)^{-1/2}\in(0,1)$. Substituting them into the third equation, with $\sin\beta_1\sin\beta_2=\varepsilon\lvert w\rvert^{-2}\sqrt{\lvert w\rvert^2-c^2\lambda_1^2}\sqrt{\lvert w\rvert^2-c^2\lambda_2^2}$ for a free sign $\varepsilon=\pm1$, leaves a single equation in $c$,
\begin{equation}
\label{eq:onevar}
\begin{gathered}
c^2L=2\varepsilon\Gamma\,\sqrt{1-c^2(1+\lambda_1^2)}\,\sqrt{1-c^2(1+\lambda_2^2)},
\\ \Gamma\coloneqq r_{01}r_{10}-r_{00}r_{11},
\end{gathered}
\end{equation}
where $L\coloneqq1-\hat p(11)-2\lambda_2(r_{00}r_{01}-r_{10}r_{11})-2\lambda_1(r_{00}r_{10}-r_{01}r_{11})-2\lambda_1\lambda_2(r_{00}r_{11}+r_{01}r_{10})$ depends on $p$ alone. Let $f(c)$ be the left-hand side of \cref{eq:onevar} minus its right-hand side, a continuous function on $[0,c_{\max}]$ with $f(0)=-2\varepsilon\Gamma$ and $f(c_{\max})=c_{\max}^2L$, one of the two square roots vanishing at $c_{\max}$. If $\Gamma=0$, which is to say that $p(00)p(11)=p(01)p(10)$ and $p$ is a product distribution, $c=0$ is a root; if $L=0$, $c=c_{\max}$ is one; otherwise $\varepsilon\coloneqq\operatorname{sign}(L\Gamma)$ gives $f(0)$ and $f(c_{\max})$ opposite signs, and the intermediate value theorem provides a root in $(0,c_{\max})$. In every case the root $c_0$ lies in $[0,c_{\max}]\subset[0,1)$, and the order $\alpha=\arccos\sqrt{c_0}\in(0,\pi/2]$ together with $\beta_1=\arccos\big(c_0\lambda_1/\sqrt{1-c_0^2}\big)$ and $\beta_2=\varepsilon\arccos\big(c_0\lambda_2/\sqrt{1-c_0^2}\big)$ makes \cref{eq:ansatz2} a solution of \cref{eq:crit2}. Hence $p\in\DfrIQP_2$.

For $p^{\star}=(\tfrac13,\tfrac13,\tfrac13,0)$ one has $\lambda_1=\lambda_2=1$, $L=-\tfrac23$ and $\Gamma=\tfrac13$, so \cref{eq:onevar} with $\varepsilon=-1$ reads $c^2=1-2c^2$ and returns $\cos^4\alpha=\tfrac13$, the order of the witness in \cref{thm:hierarchy}.
\end{proof}

\subsection{Hidden qubits as classical randomness}
\label{app:proofs-latent}
With hidden qubits, the first $n$ qubits are the visible ones, with the orders $\bm\alpha$, and the last $m$ the hidden ones, with the orders $\bm\alpha'$. All results on hidden qubits rest on \cref{prop:latent}, which holds for every gate set.

\propLatent*

\begin{proof}
The reduced state of the visible qubits does not depend on what happens to the hidden qubits after the diagonal layer, so we may replace the last fractional layer of the hidden qubits by a measurement in the computational basis. This measurement commutes with the diagonal layer and with the fractional layers of the visible qubits, so it can be carried out directly after the first layer. At that point hidden qubit $k$ has the populations $(1\pm c'_k)/2$ with $c'_k=\cos^2\alpha'_k$, as in \cref{sec:partial-coherence}, and the outcome $\bm y$ has independent bits with $\Pr(y_k=1)=(1-c'_k)/2=\tfrac12\sin^2\alpha'_k$, as in step~1. Given $\bm y$, the hidden qubits are in the state $\ket{\bm y}$, on which every $Z_{\bm j}$ acts as the sign $(-1)^{\bm j_h\cdot\bm y}$ and leaves $Z_{\bm j_v}$ on the visible qubits. The diagonal layer thus acts on the visible qubits as $D_{\bm y}$ of \cref{eq:latent-layer}, and they end in the output state $\ket{\phi_{\bm y}}=F_{\bm\alpha}^\dagger D_{\bm y}F_{\bm\alpha}\ket{0^n}$ of step~2. Their reduced state is therefore the stated mixture, and measuring it gives the outcomes of the procedure.
\end{proof}

Below we write $q_{\bm y}(\bm x)=\lvert\langle\bm x|\phi_{\bm y}\rangle\rvert^2$ for the output distribution of the circuit of step~2, so that the visible marginal is the mixture
\begin{equation}
\label{eq:hiddenmix}
p=\sum_{\bm y\in\{0,1\}^m}\pi_{\bm y}\,q_{\bm y}
\end{equation}
with the weights $\pi_{\bm y}$ of \cref{prop:latent}. These are uniform, $\pi_{\bm y}=2^{-m}$, when the hidden qubits have the IQP order.

\subsection{One- and two-qubit gates with hidden qubits}
\label{app:proofs-local-hidden}

Here the gates are taken from the set $\mathcal G_2$ on all $n+m$ qubits, and we write $\theta_k$ and $\theta_{kl}$ for the angles of $Z_k$ and $Z_kZ_l$. The gates $Z_kZ_{n+j}$ between a visible and a hidden qubit become $(-1)^{y_j}Z_k$, a gate within the hidden register contributes only a phase, and the gates on visible qubits are unchanged.
Therefore the single-qubit parameters of the classical mixture become
\begin{equation}
\label{eq:local-fields}
\theta_k(\bm y)=\theta_k+\sum_{j=1}^m(-1)^{y_j}\theta_{k,n+j}.
\end{equation}

A hidden qubit can thus shift the single-qubit angles of the visible qubits, but it cannot change their two-qubit angles.
The following lemma relies on this observation, and we use its conclusion in proving the strict separations.

\begin{lemma}[IQP circuits with two visible qubits]
\label{lemma:local-pair}
Let $q$ be the output distribution of an IQP circuit with $2$ visible and $m$ hidden qubits using gates from $\mathcal G_2$. If $q(11)=0$ and the other three entries of $q$ are positive, then $q(01)\le\tfrac12$ and $q(10)\le\tfrac12$.
\end{lemma}

\begin{proof}
By \cref{eq:hiddenmix,eq:local-fields}, $q=2^{-m}\sum_{\bm y}q_{\bm y}$, where $q_{\bm y}$ is the output distribution of the two-qubit IQP circuit with the angles $\theta_1(\bm y)$, $\theta_2(\bm y)$ and $\theta_{12}$. By the assumptions, every component of the mixture vanishes at $11$, while some component does not vanish at $00$, since $q(00)>0$.

For a 2-qubit IQP circuit with angles $\theta_1$, $\theta_2$ and $\theta_{12}$, the amplitudes of $00$ and $11$ are
\begin{equation}
\label{eq:local-amplitudes}
\tfrac12\big[e^{i\theta_{12}}\cos(\theta_1+\theta_2)\pm e^{-i\theta_{12}}\cos(\theta_1-\theta_2)\big].
\end{equation}
If $2\theta_{12}\notin\pi\mathbb Z$, the two phases are not real multiples of each other, so the amplitude on $11$ vanishes only if both cosines do, and then the amplitude on $00$ vanishes as well.
Every component would then vanish at 00, contrary to the above.
Hence $2\theta_{12}\in\pi\mathbb Z$. The gate $e^{i\theta_{12}Z_1Z_2}$ is then proportional to $e^{i\theta_{12}Z_1}e^{i\theta_{12}Z_2}$, so the two bits are independent in every component, and $x_k=1$ has the probability $\sin^2\big(\theta_k(\bm y)+\theta_{12}\big)$.

Let $\mathcal Y_k$ be the set of strings $\bm y$ for which this probability is nonzero, that is, for which $\theta_k(\bm y)+\theta_{12}\notin\pi\mathbb Z$. The sets $\mathcal Y_1$ and $\mathcal Y_2$ are disjoint, because no component reaches $11$, and nonempty, because $q(10)$ and $q(01)$ are positive. Hence $\theta_1(\bm y)$ is not constant modulo $\pi$, and by \cref{eq:local-fields} there is a hidden bit $y_j$ whose flip changes it by $\pm2\theta_{1,2+j}\notin\pi\mathbb Z$. Of any two strings that differ in this bit alone, at least one lies in $\mathcal Y_1$, so $\mathcal Y_1$ contains at least half of the strings and $\mathcal Y_2$ at most half. Therefore $q(01)=2^{-m}\sum_{\bm y\in\mathcal Y_2}q_{\bm y}(01)\le\tfrac12$, and $q(10)\le\tfrac12$ follows by exchanging the two qubits.
\end{proof}

For the last inclusion we need a similar statement in which the hidden qubits have arbitrary orders.

\begin{lemma}[Hidden qubits and supports of odd size]
\label{lemma:local-odd}
Let $q$ be the output distribution of a fractional IQP circuit with $n$ visible and $m$ hidden qubits using gates from $\mathcal G_2$, in which the visible qubits have the IQP order. If all strings in the support of $q$ have the same parity and their number is odd, then $q$ is the output distribution of an IQP circuit without hidden qubits.
\end{lemma}

\begin{proof}
By \cref{eq:hiddenmix}, $q$ is a mixture of visible IQP distributions $q_{\bm y}$. Its support $S$ is the union of the supports of the positive-weight components, so each of these components has the same definite parity.

Fix one such component. Conjugating its diagonal gates by the visible Hadamards turns $Z_k$ into $X_k$. Since the gates commute, we can apply the single-qubit rotations first, preparing the product state
\begin{equation}
    \bigotimes_{k=1}^n \bigl(\cos\theta_k(\bm y)\ket0+i\sin\theta_k(\bm y)\ket1\bigr).
\end{equation}
The remaining rotations are generated by $X_kX_l$ and preserve parity, so this product state must already have definite parity. If any factor had both amplitudes nonzero, the product would contain two basis strings differing in that bit alone, hence of opposite parity. Thus every $\theta_k(\bm y)$ is a multiple of $\pi/2$.

Now fix a hidden bit $y_j$ that can take both values. By independence (\cref{prop:latent}), both values occur for every allowed choice of the other hidden bits. Changing $y_j$ from $0$ to $1$ subtracts $2\theta_{k,n+j}$ from $\theta_k(\bm y)$ by \cref{eq:local-fields}. The old and new angles are multiples of $\pi/2$, so the extra rotation on qubit $k$ is either the identity or $X_k$, up to phase. The choice depends only on the coupling $\theta_{k,n+j}$. These flips commute with the two-qubit rotations, so toggling $y_j$ flips the same set of output bits in every component.

If that set were nonempty, every string in $S$ would have a distinct partner in $S$, obtained by flipping those bits. Flipping them twice returns the original string, so $S$ would split into pairs. Since $|S|$ is odd, toggling $y_j$ leaves the output distribution unchanged. This holds for every hidden bit that can vary, so all positive-weight components coincide. Any one of their $n$-qubit IQP circuits therefore produces $q$.
\end{proof}

With these two lemmas, we can now prove the strict separations of the classes with hidden qubits using one- and two-qubit gates:

\thmLocalHiddenSep*

\begin{proof}
The inclusions follow by choosing the order $\pi/2$ or equal orders, so it remains to show that each of them is strict.

For the first inclusion, let $p^\diamond\coloneqq(\tfrac14,\tfrac9{16},\tfrac3{16},0)$, which is \cref{eq:three-point} at $\alpha=\pi/4$ and $\vartheta=\pi/3$, and let $p^\diamond_n$ be its padding by zeros, $p^\diamond_n(\bm x,0^{n-2})=p^\diamond(\bm x)$. This distribution lies in $\DfrIQP_{n,2}[m]$, since it is produced with one- and two-qubit gates without hidden qubits by \cref{lemma:three-point}.
It does not lie in $\DIQP_{n,2}[m]$, and neither does any distribution $p$ on $n\ge2$ bits whose marginal on two of them is $p^\diamond$. To see this, take an IQP circuit with the visible marginal $p$ and regard all qubits other than these two as hidden. Then $p^\diamond$ is the output distribution of an IQP circuit with $2$ visible and $n+m-2$ hidden qubits, and \cref{lemma:local-pair} gives $p^\diamond(01)\le\tfrac12$, whereas $p^\diamond(01)=\tfrac9{16}$.

For the second inclusion, take the distribution $\delta_1\otimes p^\diamond_{n-1}$, in which the first bit is $1$ with certainty. It is produced with independent orders and without hidden qubits: the first qubit has the order $\pi/2$ and the gate $\exp(i\tfrac\pi2Z)=iZ$, so that it ends in $HZH\ket0=\ket1$, the next two run the circuit of \cref{lemma:three-point}, and all other qubits have order zero.
It is not produced with a shared order $\alpha$. Since no two strings in its support differ in the first bit alone, \cref{cor:forcing} gives $\alpha=\pi/2$. The circuit would then be an IQP circuit whose marginal on the second and third bits is $p^\diamond$, which we have just excluded.

For the third inclusion, let $p^{\ddagger}_n$ be the uniform distribution on the three strings $1^n\oplus\bm e_k$, $k=1,2,3$, which is the witness of the last inclusion of \cref{thm:hierarchy}. Suppose that it is the visible marginal of a circuit on $n+m$ qubits with gates from $\mathcal G_2$ and independent orders. As in the proof of \cref{thm:hierarchy}, \cref{cor:forcing} gives every visible qubit the order $\pi/2$. The support of $p^{\ddagger}_n$ consists of three strings with $n-1$ ones each, so by \cref{lemma:local-odd} $p^{\ddagger}_n$ is the output distribution of an IQP circuit without hidden qubits, which contradicts \cref{cor:iqp}.
\end{proof}

\subsection{Hidden qubits and the full gate set}
\label{app:proofs-full-hidden}

With the full gate set on $n+m$ qubits, the phase function of the diagonal layer is an arbitrary real function on $\{0,1\}^{n+m}$, as in the proof of \cref{lemma:criterion}. The $2^m$ layers $D_{\bm y}$ of \cref{prop:latent} can therefore be prescribed independently, each as an arbitrary diagonal layer on $n$ qubits. This extends Lemma~7 of Ref.~\cite{kurkin2025universality} from IQP circuits to fractional orders.

The separation with hidden qubits is a counting argument. We say that a set of strings has \emph{distinct pairwise sums} if distinct pairs of its strings have distinct sums, that is, if $\bm x\oplus\bm y=\bm u\oplus\bm v$ with $\bm x\neq\bm y$ holds in the set only for $\{\bm x,\bm y\}=\{\bm u,\bm v\}$. An IQP circuit without hidden qubits reaches at most two strings of such a set (\cref{cor:iqp}), and $m$ hidden qubits raise this only to $2^{m+1}$, as we show below. The next lemma provides such sets on few bits.

\begin{lemma}[Many strings with distinct pairwise sums]
\label{lemma:distinct-sums}
For every $m\ge0$ there is a set $\mathcal T\subset\{0,1\}^{2m+2}$ of $2^{m+1}$ strings with distinct pairwise sums, one of which is $0^{2m+2}$.
\end{lemma}

\begin{proof}
Let $\mathbb F$ be the field with $2^{m+1}$ elements. With a basis of $\mathbb F$ over the two-element field, its elements are the strings in $\{0,1\}^{m+1}$ and its addition is their bitwise sum, so that
\begin{equation}
\mathcal T\coloneqq\{(x,x^3):x\in\mathbb F\}
\end{equation}
is a set of $2^{m+1}$ strings in $\{0,1\}^{2m+2}$ that contains $0^{2m+2}$. Let $\{x,y\}$ and $\{u,v\}$ be pairs with the same sum, that is, $x+y=u+v$ and $x^3+y^3=u^3+v^3$, and write $a\neq0$ for $x+y$. Since $1+1=0$ in $\mathbb F$, we have $x^3+(x+a)^3=ax^2+a^2x+a^3$, and likewise for $u$, so the second equation becomes $a(x+u)(x+u+a)=0$. Hence $u=x$ or $u=x+a=y$, and the two pairs coincide.
\end{proof}

\begin{theorem}[Hierarchy with hidden qubits]
\label{thm:hidden-sep}
For every number $m$ of hidden qubits with $0\leq m \leq (n-3)/2$,
\begin{equation}
\label{eq:hidden-sep}
\DIQP_{n,n+m}[m]\;\subsetneq\;\DfrIQPstar_{n,n+m}[m]\;\subsetneq\;\Delta_n.
\end{equation}
\end{theorem}

\begin{proof}
Let $M=2^m$. If every visible qubit has the IQP order, the visible marginal is a mixture of at most $M$ ordinary IQP distributions, whatever the hidden orders (\cref{prop:latent}). Suppose its support has distinct pairwise sums. Each positive-weight component is supported inside that same set, so it has at most two outcomes by \cref{cor:iqp}. The mixture therefore has at most $2M$ outcomes.

We use a set $\mathcal S$ of $2M+1$ strings for both separations. Take the $2M$ strings from \cref{lemma:distinct-sums}, prepend a zero to each, and pad with trailing zeros to length $n$. This is possible since $n\ge 2m+3$. Add $\bm e_1$ to obtain $\mathcal S$. Its pairwise sums are still distinct. Sums involving $\bm e_1$ start with $1$ and identify the other string. All other sums start with $0$ and are distinct by the lemma.

For the first inclusion, ordinary IQP circuits are obtained by setting every order to $\pi/2$. To show that the inclusion is strict, that is, to go beyond their $2M$ bound on $\mathcal S$, we use one fractional component to cover three strings and assign one pair to each of the remaining $M-1$ components. Give the first visible qubit order $\pi/4$ and all other qubits, including the hidden ones, order $\pi/2$. The hidden strings are then uniform. With the full gate set we can choose the diagonal layer independently for each hidden string, so it suffices to construct the $M$ visible circuits with these same visible orders.

Choose any $\bm s\in\mathcal S\setminus\{0^n,\bm e_1\}$. For the three-string component take the diagonal layer
\[
    \exp\!\bigl(i\tfrac\pi2Z_{\bm e_1}+i\tfrac\pi4 Z_{\bm e_1\oplus\bm s}\bigr)
      =\tfrac{i}{\sqrt2}\bigl(Z_{\bm e_1}+iZ_{\bm s}\bigr).
\]
After conjugation by the fractional layers, the $Z_{\bm e_1}$ term sends $\ket{0^n}$ to a superposition of $\ket{0^n}$ and $\ket{\bm e_1}$ with both amplitudes nonzero (\cref{eq:criterion-N}). The $Z_{\bm s}$ term acts only on qubits with Hadamard layers, so it sends $\ket{0^n}$ to $\ket{\bm s}$ after conjugation. Thus the component has exactly the three desired outcomes.

Partition the remaining $2M-2$ strings into pairs. They all start with $0$, so for each pair we can leave the first qubit idle and produce a distribution supported on both strings with an IQP circuit on the other qubits (\cref{cor:iqp}). The uniform mixture of these $M$ components has support $\mathcal S$. Its $2M+1$ outcomes exclude it from $\DIQP_{n,n+m}[m]$ by the bound above.

For the second inclusion, we put $\mathcal S$ in coordinates in which no two of its strings differ in just one bit. Two strings differ in a single coordinate precisely when their sum is a coordinate vector, so we choose a basis outside the set of pairwise sums. There are only
\[
    \binom{2M+1}{2}=M(2M+1)<4M^2\le 2^{n-1}
\]
such sums. Their complement contains more than half of $\{0,1\}^n$ and hence spans it, since a proper binary subspace has at most $2^{n-1}$ elements.

Write $\mathcal S$ in this basis, then flip every bit of every string. The resulting set still has $2M+1$ strings with distinct pairwise sums, since an invertible change of basis preserves distinctness and the bit flips cancel in every sum. It contains $1^n$ because $\mathcal S$ contained $0^n$. Thus every bit takes the value $1$ somewhere, and no two strings differ in that bit alone. By \cref{cor:forcing}, any circuit producing the uniform distribution on this set would have the IQP order on every visible qubit. The same $2M$ bound then rules out such a circuit with $m$ hidden qubits, proving $\DfrIQPstar_{n,n+m}[m]\subsetneq\Delta_n$.
\end{proof}

\section{Classical estimators for expectation values}
\label{app:estimator}

Both estimators in this appendix work with the state $\ket g=D(\bm\theta)F_{\bm\alpha}\ket{0^n}$
before the final layer, so that $\ket\psi=F_{\bm\alpha}^\dagger\ket g$. The first layer prepares the
product of the single-qubit states $\ket{\varphi_k}=F_{\alpha_k}\ket0$. Since $\bra zH\ket0=1/\sqrt2$
for either bit, \cref{eq:qubit-frft} gives their amplitudes
\begin{equation}
\label{eq:pathsum-amplitude}
\varphi_k(z)=\braket{z}{\varphi_k}
=e^{i\alpha_k}\left(\delta_{z,0}\cos\alpha_k-\frac{i\sin\alpha_k}{\sqrt2}\right),
\end{equation}
with the populations $p_k(z)=|\varphi_k(z)|^2=[1+(-1)^zc_k]/2$. The diagonal layer then multiplies
every basis string by a phase, so that
\begin{equation}
\label{eq:estimator-state-amplitude}
\braket{\bm z}{g}=e^{i\Phi(\bm z)}\prod_{k=1}^n\varphi_k(z_k).
\end{equation}

\subsection{Fourier coefficients}
\label{app:pathsum}

In this section, we provide a proof for \cref{thm:pathsum}. We start by moving the final layer onto the observable, which gives
\begin{equation}
\label{eq:pathsum-observable}
\expval{Z_{\bm a}}=\bra g\bigotimes_{k=1}^n B_k^{a_k}\ket g,
\qquad B_k=F_{\alpha_k}ZF_{\alpha_k}^\dagger ,
\end{equation}
and since $Z=2\ket0\!\bra0-\mathbb I$, each local operator is
\begin{equation}
\label{eq:pathsum-B}
B_k =2\ket{\varphi_k}\!\bra{\varphi_k}-\mathbb I
    =c_k Z+w_k\ket0\!\bra1+\overline{w_k}\ket1\!\bra0 ,
\end{equation}
with $c_k=\cos^2\alpha_k$ and $w_k=2\varphi_k(0)\overline{\varphi_k(1)}$ as in
\cref{eq:bias-coherence}. On a site in $S$, the diagonal term keeps the bit and the off-diagonal terms
flip it, while outside $S$ the operator is the identity. For every basis string $\bm z$ on the right,
the strings on the left that contribute are therefore $\bm z\oplus\bm t$ with $\bm t\le\bm a$ bitwise,
and \cref{eq:estimator-state-amplitude} gives
\begin{equation}
\label{eq:pathsum-basis-expansion}
\expval{Z_{\bm a}}
 =\sum_{\bm t\le\bm a}\sum_{\bm z} e^{i\Delta(\bm t,\bm z)}\prod_{k=1}^n h_k(t_k,z_k),
\end{equation}
with the phase difference $\Delta$ of \cref{eq:pathsum} and the local factors
\begin{equation}
\label{eq:pathsum-local-factor}
h_k(t,z)=\overline{\varphi_k(z\oplus t)}
   \bra{z\oplus t}B_k^{a_k}\ket z\,\varphi_k(z).
\end{equation}
For a kept bit, the diagonal matrix elements in \cref{eq:pathsum-B} give
\begin{equation}
\label{eq:pathsum-unchanged}
h_k(0,z)=
\begin{cases}
p_k(z), & k\notin S,\\
c_k(-1)^z p_k(z), & k\in S ,
\end{cases}
\end{equation}
and for a flipped bit, which lies in $S$, the off-diagonal ones give the same factor for both values
of $z$,
\begin{equation}
\label{eq:pathsum-flip}
\begin{aligned}
h_k(1,z)
 &=\overline{\varphi_k(1-z)}
   \big[2\varphi_k(1-z)\overline{\varphi_k(z)}\big]\varphi_k(z)\\
 &=2p_k(0)p_k(1)=\tfrac12|w_k|^2 .
\end{aligned}
\end{equation}

Every local factor is therefore the probability of $z_k$ under the conditional law
\begin{equation}
\label{eq:pathsum-conditional-law}
q(\bm z\mid\bm t)=2^{-|\bm t|}\prod_{k:\,t_k=0}p_k(z_k),
\end{equation}
in which the flipped bits are uniform, times the sign $(-1)^{z_k}$ and the weight $c_k$ for a kept
bit in $S$, or times the weight $|w_k|^2$ for a flipped bit. Collecting the weights in
\begin{equation}
\label{eq:pathsum-shift-weight}
\lambda(\bm t)=\prod_{k\in S:\,t_k=0}c_k\prod_{k:\,t_k=1}|w_k|^2
\end{equation}
and the signs in $(-1)^{(\bm a\oplus\bm t)\cdot\bm z}$, we obtain
\begin{equation}
\label{eq:pathsum-shifts}
\expval{Z_{\bm a}}
 =\sum_{\bm t\le\bm a}\lambda(\bm t)\sum_{\bm z}q(\bm z\mid\bm t)
   (-1)^{(\bm a\oplus\bm t)\cdot\bm z}e^{i\Delta(\bm t,\bm z)}.
\end{equation}
The inner sum is an average under $q(\bm z\mid\bm t)$. The outer sum becomes an average as well once
the weights are normalized by their sum,
\begin{equation}
\label{eq:pathsum-normalization}
K=\sum_{\bm t\le\bm a}\lambda(\bm t)=\prod_{k\in S}\kappa_k,
\quad \kappa_k=c_k+|w_k|^2,
\end{equation}
since drawing $\bm t$ with probability $\lambda(\bm t)/K$ amounts to flipping every bit in $S$
independently with probability $|w_k|^2/\kappa_k=(1-c_k^2)/\kappa_k$. As $\expval{Z_{\bm a}}$ is real,
taking the real part of \cref{eq:pathsum-shifts} then gives \cref{eq:pathsum}.

\thmPathsum*

\begin{proof}
By \cref{eq:pathsum}, a sample $K(-1)^{(\bm a\oplus\bm t)\cdot\bm z}\cos\Delta(\bm t,\bm z)$ has the
mean $\expval{Z_{\bm a}}$ and absolute value at most $K$. By Hoeffding's inequality, the mean $\hat E$
of $N$ independent samples satisfies
\begin{equation}
\label{eq:pathsum-hoeffding}
\Pr\!\left(|\hat E-\expval{Z_{\bm a}}|>\varepsilon\right)
\le 2\exp\!\left(-\frac{N\varepsilon^2}{2K^2}\right),
\end{equation}
which is at most $\delta$ for $N=\lceil 2K^2\varepsilon^{-2}\ln(2/\delta)\rceil$. Drawing the bits of a
sample and computing its sign takes $O(n)$ operations, and evaluating its two phases takes
$O(n|\mathcal G|)$, since every gate contributes the parity of at most $n$ bits to each phase. This
gives \cref{eq:pathsum-runtime}. Finally, $c_k(1-c_k)\le1/4$, so each of the $|\bm a|$ factors of $K$
is at most $5/4$.
\end{proof}

\subsection{Marginal probabilities}
\label{app:marginals}

\propMarginals*

\begin{proof}
Let $\ket{\chi_k}=F_{\alpha_k}\ket{b_k}$. Since $\ket\psi=F_{\bm\alpha}^\dagger\ket g$, the marginal is
$p_R(\bm b)=\bra{g}\Pi\ket{g}$ with $\Pi=\bigotimes_{k\in R}\ket{\chi_k}\!\bra{\chi_k}$. Inserting
$\braket{\bm z}{g}=e^{i\Phi(\bm z)}\prod_k\varphi_k(z_k)$ gives
\[
\begin{aligned}
p_R(\bm b)=\sum_{\bm z,\bm z'} e^{i(\Phi(\bm z)-\Phi(\bm z'))}\prod_{k\notin R}|\varphi_k(z_k)|^2 \prod_{k\in R}u_k(z'_k)\overline{u_k(z_k)},
\end{aligned}
\]
where the sum runs over the pairs of strings that agree outside $R$ and
$u_k(z)\coloneqq\overline{\varphi_k(z)}\braket{z}{\chi_k}$. If $b_k=0$, then
$\ket{\chi_k}=\ket{\varphi_k}$ and $u_k(z)=|\varphi_k(z)|^2$. If $b_k=1$, then
$u_k(0)+u_k(1)=\braket{\varphi_k}{\chi_k}=0$ and $|u_k(0)|=|\varphi_k(0)\varphi_k(1)|=|w_k|/2$,
since $F_{\alpha_k}$ is symmetric and $w_k=2\varphi_k(0)\overline{\varphi_k(1)}$, so that
$u_k(z'_k)\overline{u_k(z_k)}=\tfrac14|w_k|^2(-1)^{z_k+z'_k}$.

Let the bits of $\bm z$ and the bits $z'_k$, $k\in R$, be independent, uniform for the qubits
$k\in R$ with $b_k=1$ and distributed according to $p_k$ otherwise, and let
\begin{equation}
W_{R,\bm b}\coloneqq\prod_{k\in R:\,b_k=1}|w_k|^2\le1.
\end{equation}
The factors $p_k(z)=|\varphi_k(z)|^2$ and $\tfrac14$ are the probabilities of these bits, and the signs
multiply to $(-1)^{\bm b\cdot(\bm z\oplus\bm z')_R}$. Since $p_R(\bm b)$ is real, the exponential
may be replaced by the cosine, so $p_R(\bm b)$ is the mean of
\begin{equation}
\label{eq:marginal-estimator}
A_{R,\bm b}\coloneqq W_{R,\bm b}\,(-1)^{\bm b\cdot(\bm z\oplus\bm z')_R}\cos\big(\Phi(\bm z)-\Phi(\bm z')\big).
\end{equation}

Finally, $|A_{R,\bm b}|\le1$, and a sample takes time $O(n)$ to draw and $O(n|\mathcal G|)$ to
evaluate. By Hoeffding's inequality, the mean of $N=\lceil2\varepsilon^{-2}\ln(2/\delta)\rceil$
independent samples deviates from $p_R(\bm b)$ by more than $\varepsilon$ with probability at most
$2\exp(-N\varepsilon^2/2)\le\delta$.
\end{proof}

In particular, if all orders are $\pi/2$, every bit in $R$ is uniform and $W_{R,\bm b}=1$.
The proof applies to measurements in other local bases, for which $\ket{\chi_k}$ is the image of the measured basis state under $F_{\alpha_k}$, and to the qudit circuits of \cref{sec:qudit-generalization}, since $\ket{\chi_k}$ remains a unit vector and $\braket{\bm z}{g}$ a phase times a product. Drawing $z_k,z'_k$, $k\in R$, with the probabilities $|u_k(z)|/s_k$, where $s_k=\sum_z|u_k(z)|\le1$ by the Cauchy--Schwarz inequality, replaces $W_{R,\bm b}$ by $\prod_{k\in R}s_k^2$, and the sign times the cosine by the real part of $e^{i(\Phi(\bm z)-\Phi(\bm z'))}$ times the phases of $u_k(z'_k)\overline{u_k(z_k)}$, so that again $|A_{R,\bm b}|\le1$.

\section{\texorpdfstring{Polynomial-time additive estimation of MMD$^2$ with a Gaussian kernel}{Polynomial-time additive estimation of squared MMD with a Gaussian kernel}}
    \label{sec:polynomial-mmd}

    We show that if the marginal output probabilities
    of a quantum circuit admit bounded unbiased
    classical estimators, then the MMD$^2$ with a Gaussian kernel
    between its output distribution and any
    efficiently sampleable distribution can be
    estimated classically to inverse-polynomial
    additive accuracy.

    The central observation is that this MMD$^2$ can be
    expressed as an average of marginal collision
    probabilities. The hardest of these, the
    self-collision of the circuit, can be approximated
    efficiently by identifying its heavy contributions
    through a Kushilevitz--Mansour
    search~\cite{kushilevitz1993learning}. A multilevel Monte
    Carlo construction~\cite{giles2008multilevel}
    then reduces the elementary sampling complexity
    at constant failure probability from
    $O(n\varepsilon^{-5}\log\frac{n+1}{\varepsilon})$ to
    $O(n\varepsilon^{-3}\log\frac{n+1}{\varepsilon})$.

    \subsection{\texorpdfstring{MMD$^2$ and marginal collisions}{Squared MMD and marginal collisions}}

    Let $P$ and $Q$ be probability distributions on
    $\{0,1\}^n$, let $K$ be the Gaussian kernel of
    bandwidth $\sigma$ of \cref{sec:iqp-estimation}, and let
    $\mathrm{MMD}^2(P,Q)$ be given by
    \cref{eq:mmd-kernel}.
    Let $R\subseteq[n]$ contain each coordinate
    independently with probability
    $\lambda_\sigma=2\varrho=1-e^{-1/2\sigma^2}$, with
    $\varrho$ as in \cref{sec:iqp-estimation}, and denote this
    distribution over subsets by $\nu_\sigma$.

    Two strings $\bm x,\bm y\in\{0,1\}^n$ agree on $R$
    exactly when $R$ misses all $|\bm x\oplus\bm y|$
    coordinates in which they differ, so that
    \begin{equation}
        \mathbb{E}_{R\sim\nu_\sigma}
        \big[\mathbf{1}\{\bm{x}_R=\bm{y}_R\}\big]
        =(1-\lambda_\sigma)^{|\bm{x}\oplus\bm{y}|}
        =K(\bm{x}\oplus\bm{y}).
        \label{eq:mlmc-kernel-identity}
    \end{equation}
    For a distribution $A$ on $\{0,1\}^n$, let
    $A_R(\bm b)=\Pr_{\bm x\sim A}[\bm x_R=\bm b]$ be
    its marginal on $R$. For two distributions $A$
    and $B$, the marginal collision probability
    \begin{equation}
        C_R(A,B)
        =\sum_{\bm b\in\{0,1\}^{|R|}}A_R(\bm b)B_R(\bm b)
        =\mathbb E_{\bm x\sim A}\big[B_R(\bm x_R)\big]
        \label{eq:mlmc-marginal-collision}
    \end{equation}
    is the probability that independent
    $\bm x\sim A$ and $\bm x'\sim B$ agree on $R$.
    Each of the three terms of \cref{eq:mmd-kernel} is
    $\mathbb E[K(\bm x\oplus\bm x')]$ for such a pair,
    with $A,B\in\{P,Q\}$, and by
    \cref{eq:mlmc-kernel-identity} this expectation is
    $\mathbb E_{R\sim\nu_\sigma}[C_R(A,B)]$. Hence
    \begin{equation}
        \begin{aligned}
            \mathrm{MMD}^2(P,Q)
            &=\mathbb{E}_{R\sim\nu_\sigma}
            \bigl[C_R(P,P)+C_R(Q,Q)\\
            &\qquad\qquad\;-2\,C_R(P,Q)\bigr]\\
            &=\mathbb{E}_{R\sim\nu_\sigma}
            \bigl[\|P_R-Q_R\|_2^2\bigr].
        \end{aligned}
        \label{eq:mlmc-mmd-collisions}
    \end{equation}
    Estimating the MMD$^2$ thus reduces to
    estimating three averaged marginal collision
    probabilities. With $P$ the output distribution
    of the circuit and $Q$ the distribution of the
    samples, we call them the circuit
    self-collision $C_R(P,P)$, the sample
    self-collision $C_R(Q,Q)$, and the
    cross-collision $C_R(P,Q)$. The sample
    self-collision requires only samples from $Q$,
    the cross-collision additionally requires
    unbiased estimates of marginal probabilities
    of $P$, and the circuit self-collision can be
    approximated through a Kushilevitz--Mansour
    search.
    The latter is the main difficulty, and we write
    \begin{equation}
        \begin{aligned}
            \mathbb{E}_{R\sim\nu_\sigma}
            \bigl[C_R(P,P)\bigr]
            &=\mathbb{E}_{\bm x,\bm x'\sim P}
            \bigl[K(\bm x\oplus\bm x')\bigr]\\
            &=\mathbb{E}_{\bm a\sim w}
            \bigl[\hat P(\bm a)^2\bigr]
            \eqqcolon C_\sigma(P,P).
        \end{aligned}
    \end{equation}

    In the following, we assume that, for every
    $R\subseteq[n]$ and $\bm{b}\in\{0,1\}^{|R|}$, a
    random variable $A_{R,\bm{b}}$ with
    \begin{equation}
        \mathbb{E}[A_{R,\bm{b}}]=P_R(\bm{b}),
        \qquad
        |A_{R,\bm{b}}|\leq1,
        \label{eq:mlmc-bounded-marginal}
    \end{equation}
    can be sampled classically in time polynomial
    in $n$. We count its evaluations as elementary
    samples, which separates the sample complexity
    from the polynomial cost of each evaluation.

    For the sample self-collision and the
    cross-collision, let $R\sim\nu_\sigma$, and let
    $\bm{Y},\bm{Y}'$ be independent samples from
    $Q$. By
    \cref{eq:mlmc-marginal-collision,eq:mlmc-bounded-marginal},
    the indicator $\mathbf1\{\bm{Y}_R=\bm{Y}'_R\}$ and a
    single evaluation of $A_{R,\bm{Y}_R}$ have the
    means $\mathbb E_{R\sim\nu_\sigma}[C_R(Q,Q)]$ and
    $\mathbb E_{R\sim\nu_\sigma}[C_R(P,Q)]$, respectively.
    Hence
    \begin{equation}
        W=\mathbf1\{\bm{Y}_R=\bm{Y}'_R\}-2A_{R,\bm{Y}_R}
        \label{eq:mlmc-remaining-estimator}
    \end{equation}
    is an unbiased estimator of
    $\mathbb E_{R\sim\nu_\sigma}[C_R(Q,Q)-2\,C_R(P,Q)]$
    with values in $[-2,3]$. For
    $\varepsilon\in(0,1]$, Hoeffding's inequality
    shows that the mean $\widehat W$ of
    $O(\varepsilon^{-2})$ independent copies of $W$
    satisfies
    \begin{equation}
        \Pr\Big[\big|\widehat W-\mathbb E[W]\big|
        \leq\frac{\varepsilon}{2}\Big]
        \geq\frac{15}{16}.
        \label{eq:mlmc-remaining-success}
    \end{equation}
    It uses $O(\varepsilon^{-2})$ samples from $Q$
    and as many elementary samples.

    \subsection{Estimation of the circuit self-collision}

    For a fixed subset $R$, the circuit
    self-collision $C_R(P,P)=\|P_R\|_2^2$ is the
    collision probability of the marginal $P_R$.
    It is dominated by the
    heavy outcomes of $P_R$, which can be found
    efficiently by a variant of the
    Kushilevitz--Mansour
    algorithm~\cite{kushilevitz1993learning}, as
    in Ref.~\cite{schwarz2013simulating}. This
    algorithm, whose core idea goes back to
    Goldreich and Levin~\cite{goldreich1989hard},
    finds heavy Fourier coefficients by searching
    a binary tree of prefixes and pruning those of
    small weight. We call our variant, with prefix
    probabilities in place of Fourier weights, a
    Kushilevitz--Mansour search. Although the
    search is originally inspired by sparse-distribution
    reconstruction, it is used here only to
    approximate circuit self-collisions. The following
    lemma makes this quantitative for an arbitrary
    distribution whose prefix probabilities admit
    bounded unbiased estimators. For a distribution
    $p$ on $\{0,1\}^k$, we write
    $p(\bm b)=\Pr_{\bm x\sim p}[x_1\cdots x_j=\bm b]$
    for the probability of a prefix
    $\bm b\in\{0,1\}^j$, $j\leq k$.

    \begin{figure}[t]
        \centering
        \definecolor{pskeep}{HTML}{2C6DB2}
\definecolor{psheavy}{HTML}{DD8A1A}
\begin{tikzpicture}[
  x=1cm, y=1cm, font=\small, line cap=round,
  pnode/.style={draw, rounded corners=2pt, minimum width=0.95cm, inner sep=1.5pt,
                align=center, line width=0.5pt},
  kept/.style={pnode, fill=pskeep!12, draw=pskeep!80!black},
  heavy/.style={pnode, fill=psheavy!35, draw=psheavy!80!black, line width=0.8pt},
  pruned/.style={pnode, dashed, draw=black!45, text=black!50},
  edge/.style={line width=0.5pt, draw=black!70},
  pedge/.style={line width=0.5pt, dashed, draw=black!40},
]
  \node[kept]   (r)   at ( 0.0, 0.0) {$\varnothing$\\[-2pt]{\scriptsize$1$}};
  \node[kept]   (n0)  at (-2.0,-1.2) {$0$\\[-2pt]{\scriptsize$0.50$}};
  \node[kept]   (n1)  at ( 2.0,-1.2) {$1$\\[-2pt]{\scriptsize$0.50$}};
  \node[kept]   (n00) at (-3.0,-2.4) {$00$\\[-2pt]{\scriptsize$0.45$}};
  \node[pruned] (n01) at (-1.0,-2.4) {$01$\\[-2pt]{\scriptsize$0.05$}};
  \node[kept]   (n10) at ( 1.0,-2.4) {$10$\\[-2pt]{\scriptsize$0.42$}};
  \node[pruned] (n11) at ( 3.0,-2.4) {$11$\\[-2pt]{\scriptsize$0.08$}};
  \node[heavy]  (n000) at (-3.6,-3.6) {$000$\\[-2pt]{\scriptsize$0.40$}};
  \node[pruned] (n001) at (-2.4,-3.6) {$001$\\[-2pt]{\scriptsize$0.05$}};
  \node[heavy]  (n100) at ( 0.4,-3.6) {$100$\\[-2pt]{\scriptsize$0.30$}};
  \node[kept]   (n101) at ( 1.6,-3.6) {$101$\\[-2pt]{\scriptsize$0.12$}};

  \draw[edge]  (r)   -- (n0);
  \draw[edge]  (r)   -- (n1);
  \draw[edge]  (n0)  -- (n00);
  \draw[pedge] (n0)  -- (n01);
  \draw[edge]  (n1)  -- (n10);
  \draw[pedge] (n1)  -- (n11);
  \draw[edge]  (n00) -- (n000);
  \draw[pedge] (n00) -- (n001);
  \draw[edge]  (n10) -- (n100);
  \draw[edge]  (n10) -- (n101);

  \node[align=center] at (0,-4.75)
    {$\sum_{\bm b\in\mathcal L_3}p(\bm b)^2=0.40^2+0.30^2+0.12^2=0.2644$\\[1pt]
     $\|p\|_2^2=0.2716$};
\end{tikzpicture}
        \caption{Kushilevitz--Mansour search
        (\cref{alg:km-collision}) for a
        distribution $p$ on $\{0,1\}^3$ and
        $\gamma=0.2$, with exact instead of estimated
        prefix probabilities. Each node shows a prefix
        $\bm b$ and its probability $p(\bm b)$.
        Prefixes with $p(\bm b)\geq\gamma/2$ (solid) are
        extended by both bit values, and the others
        (dashed) are discarded together with their
        subtrees. The retained complete strings
        $\mathcal L_3=\{000,100,101\}$ contain the heavy
        outcomes $\mathcal H_\gamma=\{000,100\}$
        (orange), and the sum of their squared
        probabilities misses $\|p\|_2^2$ only by the
        contribution $0.0072\leq\gamma$ of the omitted
        light outcomes.}
        \label{fig:prefix-search}
    \end{figure}

    \begin{lemma}[Collision probability estimator]
        \label{lem:mlmc-collision-estimator}
        Let $p$ be a distribution on $\{0,1\}^k$ such
        that, for every prefix $\bm b\in\{0,1\}^j$ with
        $j\leq k$, a random variable with mean
        $p(\bm b)$ and absolute value at most one can
        be sampled. Then, for every $h\in(0,1]$, there
        exists a classical randomized estimator
        $H_h\in[0,1]$ of the collision probability
        $\|p\|_2^2=\sum_{\bm b\in\{0,1\}^k}p(\bm b)^2$
        satisfying
        \begin{equation}
            \mathbb E\big[(H_h-\|p\|_2^2)^2\big]
            \leq h^2.
        \end{equation}
        It uses $O(k/h)$ prefix-probability estimates
        and $O(kh^{-3}\log\frac{k+1}{h})$ samples of
        these random variables.
    \end{lemma}

    As discussed earlier, we use the following variant of the Kushilevitz--Mansour algorithm as a subroutine:

    \begin{algorithm}[Kushilevitz--Mansour estimate of $\|p\|_2^2$]
        \label{alg:km-collision}
        \emph{Input:} the length $k\geq1$, the
        bounded estimators of the prefix
        probabilities of $p$, and the accuracy
        $h\in(0,1]$.
        \begin{enumerate}[label=\arabic*.,ref=\arabic*,leftmargin=*]
            \item \emph{Parameters.} Set
            $\gamma=h/4$,
            $W=\lceil8/(3\gamma)\rceil$ and
            $N=\lceil128\gamma^{-2}\ln(2kW/\gamma^2)\rceil$.
            Let $\mathcal L_0=\{\varnothing\}$ contain
            the empty prefix.
            \item \emph{Search.} For $j=1,\dots,k$:
            \begin{enumerate}[label=(\alph*),ref=\arabic{enumi}(\alph*),leftmargin=*]
                \item \emph{Estimate.} For every
                $\bm b\in\mathcal L_{j-1}$, estimate
                $p(\bm b0)$ and $p(\bm b1)$ by the
                means $\widehat p(\bm b0)$ and
                $\widehat p(\bm b1)$ of $N$ samples
                each, clipped to $[0,1]$.
                \item \emph{Prune.} Let $\mathcal L_j$
                be the set of these extensions whose
                estimate is at least $\gamma/2$.
                \item \emph{Stop.} If
                $|\mathcal L_j|>W$, return $H_h=0$.
            \end{enumerate}
            \item \emph{Output.} Return
            $H_h=\min\{1,\sum_{\bm b\in\mathcal L_k}\widehat p(\bm b)^2\}$.
        \end{enumerate}
    \end{algorithm}

    We now prove \cref{lem:mlmc-collision-estimator}.

    \begin{proof}
        If $k=0$, then $\|p\|_2^2=1$ and we set
        $H_h=1$, so let $k\geq1$. For $\gamma=h/4$,
        the heavy outcomes
        $\mathcal H_\gamma\coloneqq\{\bm b\in\{0,1\}^k:p(\bm b)\geq\gamma\}$
        carry most of $\|p\|_2^2$, since the
        light ones contribute at most
        \begin{equation}
            \sum_{\bm b\notin\mathcal H_\gamma}p(\bm b)^2
            \leq\gamma\sum_{\bm b\notin\mathcal H_\gamma}p(\bm b)
            \leq\gamma.
            \label{eq:mlmc-light-collision}
        \end{equation}

        \Cref{alg:km-collision} searches for them as in
        \cref{fig:prefix-search} and outputs
        $H_h\in[0,1]$. Depth $j$ estimates the two
        extensions of each prefix in
        $\mathcal L_{j-1}$, and
        $|\mathcal L_{j-1}|\leq W$ by the stop rule,
        so the algorithm makes at most
        $2kW=O(k/h)$ estimates and uses
        $2kWN=O(kh^{-3}\log\frac{k+1}{h})$ samples.
        Each estimate uses fresh samples, so by
        Hoeffding's inequality it is accurate to
        $\eta=\gamma/8$ except with probability
        $\rho/(2kW)$, where $\rho=h^2/8$, given the
        earlier estimates. By the union bound over
        at most $2kW$ estimates, all of them are
        accurate with probability at least $1-\rho$.

        Suppose that all estimates are accurate. A
        retained prefix has an estimate of at least
        $\gamma/2$, hence a probability of at least
        $\gamma/2-\eta=3\gamma/8$. Since
        $\sum_{\bm b\in\{0,1\}^j}p(\bm b)=1$, at most
        $8/(3\gamma)\leq W$ prefixes are retained at
        each depth $j$, and the stop rule is never
        triggered. Every prefix of a
        heavy outcome $\bm b\in\mathcal H_\gamma$ has
        probability at least $\gamma$, hence an
        estimate of at least $\gamma-\eta\geq\gamma/2$,
        so $\mathcal H_\gamma\subseteq\mathcal L_k$, and by
        \cref{eq:mlmc-light-collision} the omitted
        outcomes contribute at most $\gamma$ to
        $\|p\|_2^2$. For a retained outcome,
        \begin{equation}
            |\widehat p(\bm b)^2-p(\bm b)^2|
            =|\widehat p(\bm b)-p(\bm b)|\,
            |\widehat p(\bm b)+p(\bm b)|
            \leq\eta\,(2p(\bm b)+\eta).
        \end{equation}
        Summing over the at most $W$ retained
        outcomes, whose probabilities sum to at most
        one, gives at most
        $2\eta+W\eta^2\leq\gamma/4+\gamma/24+\gamma^2/64<\gamma$,
        since $W\leq8/(3\gamma)+1$ and
        $\gamma\leq1/4$.
        Since $\|p\|_2^2\leq1$, clipping the sum
        at one does not increase the error, and
        \begin{equation}
            |H_h-\|p\|_2^2|\leq2\gamma=\frac h2.
        \end{equation}
        With probability at most $\rho$, some estimate
        is inaccurate, and the error is at most one,
        since both quantities lie in $[0,1]$. Hence
        \begin{equation}
            \mathbb{E}\big[(H_h-\|p\|_2^2)^2\big]
            \leq\frac{h^2}{4}+\rho
            =\frac{3h^2}{8}.
            \qedhere
        \end{equation}
    \end{proof}

    We can apply \cref{lem:mlmc-collision-estimator} to
    $p=P_R$, for which
    $\|p\|_2^2=C_R(P,P)$, with $k=|R|$ and the
    coordinates of $R$ in a fixed order. The prefix probabilities of
    $P_R$ are marginals of $P$ on subsets of $R$, so
    \cref{eq:mlmc-bounded-marginal} provides their
    bounded estimators. Importantly, the search is
    thus applied to the marginal $P_R$, not to the
    full distribution $P$. Running the estimator
    with fresh randomness for every $R$ gives
    $H_h(R)\in[0,1]$ with
    \begin{equation}
        \mathbb E\big[(H_h(R)-C_R(P,P))^2\,\big|\,R\big]
        \leq h^2,
        \label{eq:mlmc-collision-mse}
    \end{equation}
    using $O(|R|h^{-3}\log\frac{|R|+1}{h})$
    elementary samples.

    \subsection{Multilevel circuit self-collision estimation}

    Averaging $O(\varepsilon^{-2})$ estimates
    $H_h(R)$ with $h=O(\varepsilon)$ over independent
    subsets already gives an estimate of the
    MMD$^2$ to additive error $\varepsilon$ in
    polynomial time, from
    $O(n\lambda_\sigma\varepsilon^{-5}\log\frac{n+1}{\varepsilon})$
    elementary samples in expectation. We can do
    better, since this estimates every sampled
    collision probability to the final accuracy. A
    multilevel estimator instead combines many
    coarse estimates with a few fine
    ones~\cite{giles2008multilevel}. For
    $\ell\geq0$, let $H_\ell(R)=H_{h_\ell}(R)$ with
    $h_\ell=2^{-\ell}$, so that, by
    \cref{eq:mlmc-collision-mse},
    \begin{equation}
        \mathbb{E}\big[(H_\ell(R)-C_R(P,P))^2\,\big|\,R\big]
        \leq2^{-2\ell},
        \label{eq:mlmc-level-mse}
    \end{equation}
    and define the corrections $\Delta_0(R)=H_0(R)$
    and
    \begin{equation}
        \Delta_\ell(R)=H_\ell(R)-H_{\ell-1}(R),
        \qquad\ell\geq1,
        \label{eq:mlmc-level-correction}
    \end{equation}
    where both estimates use the same subset $R$ and
    independent internal randomness. Their
    expectations telescope,
    $\sum_{\ell=0}^{L}\mathbb E[\Delta_\ell(R)]=\mathbb E[H_L(R)]$,
    and by \cref{eq:mlmc-level-mse} and the
    Cauchy--Schwarz inequality,
    \begin{equation}
        \big|\mathbb E[H_L(R)]-C_\sigma(P,P)\big|
        \leq2^{-L}.
        \label{eq:mlmc-bias}
    \end{equation}
    Both estimates in a correction approximate the
    same value, so its second moment decays: by
    \cref{eq:mlmc-level-mse},
    $\mathbb E[\Delta_\ell(R)^2]\leq2(2^{-2\ell}+2^{-2(\ell-1)})=10\cdot2^{-2\ell}$
    for $\ell\geq1$, and since $H_0(R)\in[0,1]$, the
    same bound holds for $\ell=0$. By
    \cref{lem:mlmc-collision-estimator} and
    $\mathbb E|R|=n\lambda_\sigma$, a correction costs
    \begin{equation}
        \mathcal C_\ell
        =O\big(n\lambda_\sigma2^{3\ell}\log((n+1)2^\ell)\big)
        \label{eq:mlmc-level-cost}
    \end{equation}
    elementary samples in expectation.

    For an accuracy $\varepsilon\in(0,1]$, we choose
    $L=\lceil\log_2(8/\varepsilon)\rceil$, so that
    the bias \cref{eq:mlmc-bias} is at most
    $\varepsilon/8$ and $2^L<16/\varepsilon$. At each
    level, we draw
    $N_\ell=\lceil K\varepsilon^{-5/2}2^{-5\ell/2}\rceil$
    independent realizations $\Delta_{\ell,j}$, each
    with a fresh subset, where $K$ is a sufficiently
    large numerical constant. The estimator
    \begin{equation}
        \widehat C_\sigma(P,P)
        =\sum_{\ell=0}^{L}\frac1{N_\ell}
        \sum_{j=1}^{N_\ell}\Delta_{\ell,j}
        \label{eq:mlmc-self-collision-estimator}
    \end{equation}
    has the mean $\mathbb E[H_L(R)]$ and the variance
    \begin{equation}
        \sum_{\ell=0}^{L}
        \frac{\operatorname{Var}(\Delta_\ell)}{N_\ell}
        \leq\frac{10\,\varepsilon^{5/2}}{K}
        \sum_{\ell=0}^{L}2^{\ell/2}
        =O\Big(\frac{\varepsilon^2}{K}\Big).
        \label{eq:mlmc-total-variance}
    \end{equation}
    Since $N_\ell2^{3\ell}\leq K\varepsilon^{-5/2}2^{\ell/2}+2^{3\ell}$
    and $\log((n+1)2^\ell)=O(\log\frac{n+1}{\varepsilon})$
    for $\ell\leq L$, its expected cost is
    \begin{equation}
        \sum_{\ell=0}^{L}N_\ell\mathcal C_\ell
        =O\Big(
            n\lambda_\sigma\varepsilon^{-3}
            \log\frac{n+1}{\varepsilon}
        \Big).
        \label{eq:mlmc-self-collision-final}
    \end{equation}

    This estimator gives the main result of this
    appendix.
    \begin{theorem}[Estimating MMD$^2$ with a Gaussian kernel]
        \label{thm:mlmc-gaussian-mmd}
        Let $P$ and $Q$ be distributions on
        $\{0,1\}^n$ such that the estimators
        $A_{R,\bm b}$ of
        \cref{eq:mlmc-bounded-marginal} and
        independent samples from $Q$ can be generated
        in polynomial time. Then, for every
        Gaussian bandwidth
        $\sigma>0$, additive accuracy
        $\varepsilon\in(0,1]$, and failure probability
        $\delta\in(0,1)$, there exists a classical
        randomized algorithm returning an estimate
        $\widehat{\mathcal M}$ such that
        \begin{equation}
            \Pr\Big[
                \big|\widehat{\mathcal M}-\mathrm{MMD}^2(P,Q)\big|
                \leq\varepsilon
            \Big]
            \geq1-\delta,
            \label{eq:mlmc-guarantee}
        \end{equation}
        with expected elementary sampling
        complexity
        \begin{equation}
            O\Big(\Big(
                n\lambda_\sigma
                \varepsilon^{-3}
                \log\frac{n+1}{\varepsilon}
                +
                \varepsilon^{-2}
            \Big)\log\frac2\delta\Big),
            \label{eq:mlmc-main-complexity}
        \end{equation}
        with $\lambda_\sigma=1-e^{-1/(2\sigma^2)}$.
        In particular, the worst-case
        elementary sampling complexity is
        $O(n\varepsilon^{-3}\log\frac{n+1}{\varepsilon}\log\frac2\delta)$,
        and no approximate-sparsity
        assumption on either distribution
        is required.
    \end{theorem}

    \begin{proof}
        The estimator
        \cref{eq:mlmc-self-collision-estimator} has a
        bias of at most $\varepsilon/8$, so by
        \cref{eq:mlmc-total-variance} and Chebyshev's
        inequality, a sufficiently large $K$ gives
        $|\widehat C_\sigma(P,P)-C_\sigma(P,P)|\leq\varepsilon/2$
        with probability at least $15/16$. With an
        independent $\widehat W$ as in
        \cref{eq:mlmc-remaining-success},
        \cref{eq:mlmc-mmd-collisions} and the union
        bound show that
        $\widehat{\mathcal M}=\widehat C_\sigma(P,P)+\widehat W$
        is $\varepsilon$-accurate with probability at
        least $7/8$, and the median of
        $O(\log(2/\delta))$ independent repetitions
        satisfies \cref{eq:mlmc-guarantee}.

        By \cref{eq:mlmc-self-collision-final},
        $\widehat C_\sigma(P,P)$ uses
        $O(n\lambda_\sigma\varepsilon^{-3}\log\frac{n+1}{\varepsilon})$
        elementary samples in expectation,
        $\widehat W$ uses $O(\varepsilon^{-2})$, and
        the repetitions multiply the total by
        $O(\log(2/\delta))$. Since $|R|\leq n$, the
        same bound with $\lambda_\sigma$ replaced by one
        holds in the worst case.
    \end{proof}

    \subsection{Fractional IQP circuits}
    \label{app:proof-mmd-fr}
    For fractional IQP circuits, \cref{thm:mlmc-gaussian-mmd} gives the result stated in \cref{sec:mmd-marginals}.

\thmMmdFr*

\begin{proof}
The random variables $A_{R,\bm b}$ of \cref{prop:marginals} are the bounded marginal estimators that \cref{thm:mlmc-gaussian-mmd} of \cref{sec:polynomial-mmd} requires, and each is sampled in time
$O(n|\mathcal G|)$.
\Cref{thm:mlmc-gaussian-mmd} gives the estimate from at most $O(n\varepsilon^{-3}\log\frac{n+1}{\varepsilon}\log\frac2\delta)$ of them and $O(\varepsilon^{-2}\log\frac2\delta)$ independent samples of $q$.
The remaining operations, including the comparison of samples of $q$ on $R$, take time $O(n)$ for every estimate in \cref{alg:km-collision} and for every subset $R$, of which there are $O(\varepsilon^{-5/2}\log\frac2\delta)$, so they do not change the total.
\end{proof}

\bibliography{references}

\end{document}